\documentclass[12pt]{article}
\usepackage{a4wide,epsfig,psfrag,amsmath,amssymb, cite,scalefnt}
\usepackage{jheppub}
\usepackage{fancyvrb}
\usepackage[dvipsnames]{xcolor}
\usepackage{amsmath,comment,braket}
\usepackage{placeins}
\usepackage{breqn}
\usepackage{slashed}
\usepackage{comment}
\usepackage{subcaption}
\usepackage{dsfont}
\usepackage{float}
\usepackage{multicol,multirow}

\allowdisplaybreaks

\graphicspath{ {figs/} }

\newcommand{\as}{\frac{\alpha_s}{4\pi}}
\newcommand{\eq}[1]{Eq.~(\ref{#1})}

\newcommand{\lM}{L}

\allowdisplaybreaks

\begin{document}

\preprint{P3H-26-100, TTP26-045}

\title{
  $|\Delta F| = 1$ current-current weak Hamiltonian at next-to-next-to-next-to-leading accuracy
}

\author[a,b]{Robert Mason,}
\author[a]{Francesco Moretti,}
\author[a]{Ulrich Nierste,}
\author[a]{Matthias Steinhauser}

\emailAdd{robert.mason@kit.edu,
francesco.moretti@kit.edu,
ulrich.nierste@kit.edu,
matthias.steinhauser@kit.edu}

\affiliation[a]{Institut f{\"u}r Theoretische Teilchenphysik, Karlsruhe Institute of Technology (KIT),  Wolfgang-Gaede Stra\ss{}e 1, 76131 Karlsruhe, Germany}
\affiliation[b]{Institut f{\"u}r Astroteilchenphysik, Karlsruhe Institute of Technology (KIT), Hermann-von-Helmholtz-Platz 1, 76344 Eggenstein-Leopoldshafen, Germany}

\abstract{
We calculate the initial condition for the Wilson coefficients of the current-current operators  
in the weak $|\Delta F|=1$ Hamiltonian at next-to-next-to-next-to-leading order (N$^3$LO) of QCD,
where $F$ denotes beauty, charm, or strangeness. To this end, we compute three-loop corrections to 
the diagrams describing $W$-mediated quark decays. Together with the recently calculated four-loop 
anomalous dimension matrix, our results determine the Wilson coefficients at the low scales needed for    
phenomenological studies of weak $b$-flavoured hadron decays.
We present results
for  
three commonly used operator bases.
}

\maketitle








\section{Introduction}
Dedicated experimental facilities like LHCb and Belle II, as well as the
multi-purpose experiments ATLAS and CMS, study weak decays of
$b$-flavoured hadrons with increasing precision~\cite{HFLAV:2024ctg}. In
a parallel effort, theorists have improved the precision of their
predictions by extending perturbative calculations to
next-to-next-to-leading order (NNLO) of QCD. Most of the studied
observables involve the weak non-leptonic $|\Delta B|=1$ Hamiltonian as
a common element, the individual predictions all involve universal
NNLO Wilson coefficients~\cite{Gorbahn:2004my} in combinations with the
individual, process-dependent QCD corrections calculated at the same
order. Such NNLO corrections have addressed exclusive non-leptonic
decays in the framework of QCD factorisation
\cite{Beneke:2009ek,Bell:2010mg,Bell:2015koa,Huber:2016xod,Bell:2020qus,
  Huber:2020pqb}, inclusive non-leptonic decay rates entering various
lifetime predictions
\cite{Gerlach:2022wgb,Reeck:2024iwk,Egner:2024azu,Egner:2024lay,Gerlach:2025tcx,Nierste:2025muk,Moretti:2026waq}
as well as radiative~\cite{Czakon:2015exa,Misiak:2015xwa,Czaja:2026kop}
and rare leptonic decays
\cite{Bobeth:1999mk,Asatrian:2001de,Asatryan:2001zw,Asatryan:2002iy,Ghinculov:2002pe,Asatrian:2002va,Ghinculov:2003qd,Greub:2008cy,deBoer:2017way}.
Moreover, the analytic results for the initial condition for the QCD-corrected Wilson coefficients,
determined at the scale $\mu_{W}$ at which $W$-boson and top quark are integrated out,
are  the same for all $|\Delta F|=1$ Hamiltonian, with $F$
denoting any of the quantum numbers $B$, $C$, or $S$ for beauty, charm,
or strangeness, respectively. However, in these applications the Wilson coefficients enter 
physical observables at different low-energy
renormalisation scales and when the scale crosses the masses of charm and bottom quark, 
the number of active flavours changes and matching corrections must be included.
Calculations of recent years have shown that precise
predictions for charmed hadron lifetimes are indeed possible despite the
smallness of the charm quark mass~\cite{King:2021xqp} but require an
NNLO prediction to bring theory and experiment into good agreement
\cite{Moretti:2026waq}. The progress in the predictions of beauty and
charm lifetimes was further fueled by better predictions of hadronic
matrix elements with QCD sum rules~\cite{Kirk:2017juj,Black:2024bus} and
lattice QCD
\cite{Davies:2019gnp,Dowdall:2013tga,Lin:2022fun,Black:2026rbz} with the
latter profiting from new computations employing gradient-flow methods
\cite{Black:2026dzp}. The NNLO $|\Delta S|=1$ Hamiltonian was needed for
the corresponding predictions of the CP-violating measures $\epsilon_K$
\cite{Brod:2010mj,Brod:2011ty,Brod:2019rzc} and
$\epsilon_K^\prime$~\cite{Cerda-Sevilla:2016yzo}, the mass
difference $\Delta M_K$ in the neutral kaon system
\cite{Brod:2011ty} and the rare decays
$K^+\to\pi^+\nu\bar\nu $~\cite{Buras:2005gr,Buras:2006gb}
and $K_L \to \mu^+ \mu^- $~\cite{Gorbahn:2006bm}. The experimental error
of 
$\Delta M_K$~\cite{ParticleDataGroup:2024cfk} and the uncertainty of the lattice-QCD
result for the relevant hadronic matrix element~\cite{Carrasco:2015pra} are smaller than 
the perturbative uncertainty of the NNLO prediction~\cite{Brod:2011ty}. 

In summary, a plethora of flavour observables  will profit from
taking perturbative QCD to the next level, the next-to-next-to-next-to-leading (N$^3$LO) order of QCD. The numerically most relevant
contributions to the $|\Delta F|=1$ Hamiltonian stem from the Wilson
coefficients of the current-current operators found from tree-level $W$
exchange between two quark lines. Specifying $F=B$ from now on,
the corresponding piece of the Hamiltonian reads
\begin{eqnarray}
  H^{|\Delta B|=1} &=& \frac{4G_F}{\sqrt{2}}  
       V_{q_3 q_2}^\ast V_{q_1b} \, \sum_{i=1}^2 C_i Q_i 
      + \mbox{h.c.}\,,
      \label{eq::HamDB1} 
\end{eqnarray}
with
\begin{eqnarray}
  Q_1 = \; \bar{q}_1 \gamma^\mu T^a P_L b\,
    \bar{q}_3 \gamma_\mu T^a P_L q_2 , \qquad\qquad
  Q_2 =\; 
    \bar{q}_1 \gamma^\mu P_L b\,
    \bar{q}_3 \gamma_\mu P_L q_2 \label{eq:q1}\,
\end{eqnarray}
in the so-called CMM basis~\cite{Chetyrkin:1997gb} and 
\begin{eqnarray}
  & Q_1^\prime =\;
    \bar{q}_1^i \gamma^\mu P_L b^j\,
    \bar{q}_3^j \gamma_\mu P_L q_2^i,  \qquad\qquad
   Q_2^\prime = Q_2 \label{eq:q2}\,, 
\end{eqnarray}  
with colour indices $i,j$ in the traditional basis of Gilman and Wise~\cite{Gilman:1979bc}. 
In cases where the colour indices within one of the currents are contracted as in \eq{eq:q1}, they are omitted. The third basis considered by us is the \emph{diagonal basis} in which the anomalous dimension matrix is diagonal to all orders. It is obtained from $(Q_1^\prime,Q_2^\prime)$ through 
\begin{eqnarray}
  Q_+ \equiv \; \frac{Q_2^\prime+Q^\prime_1}{2}, \qquad\qquad
  Q_- \equiv \; 
    \frac{Q_2^\prime-Q^\prime_1}{2},
    \label{eq::qp-qm-basis}
\end{eqnarray}
and appropriate choices of the evanescent operators needed to renormalise the physical operators.
$C_1$  and $C_2$ are the
perturbatively calculable Wilson coefficients containing the
short-distance physics associated with heavy virtual particles such as
$W$ boson and top quark. 
$ H^{|\Delta B|=1}$ describes the transition $b\to q_1 \bar q_2 q_3$
with $q_{1,2}=u$ or $c$ and $q_3=d$ or $s$. If $q_1\neq q_2$,
$ H^{|\Delta B|=1}$ in Eq.~\eqref{eq::HamDB1} is complete, while for $q_1=q_2$
$ H^{|\Delta B|=1}$ must be amended by penguin operators. In the latter
case $ H^{|\Delta B|=1}$ has a richer phenomenology as it can induce
all kinds of $b\to q_3$ transitions including the above-mentioned
radiative and rare semileptonic decays. However, even for $q_1=q_2$ the
current-current operators are usually most important, because $C_1$
and $C_2$ are significantly larger than the penguin coefficients. Thus
it is natural to start the N$^3$LO endeavour with these two
coefficients.  

A first step in this direction has been recently made by Brod, Stamou,
and Steudtner~\cite{Brod:2026yxw} by computing the $2\times 2$ anomalous
dimension matrix $\gamma$ to N$^3$LO, meaning fourth order in the strong
coupling constant $\alpha_s$. For this, they had to determine the
ultraviolet (UV) divergences of the four-loop diagrams found by dressing
$Q_1$ and $Q_2$ with gluons and quark lines. $\gamma$ permits the
calculation of the evolution matrix which relates the values of
$C_{1,2}$ at a given renormalisation scale $\mu_0$ to those at any other scale $\mu$. In a phenomenological application $\mu_0=\mu_{W}$ is
the scale at which $W$ and top are removed from the theory (\lq\lq
integrated out\rq\rq) and the initial values $C_{1,2}(\mu_{W})$ are
found by matching the Standard-Model (SM) $b\to q_1 \bar q_2 q_3$
amplitude to its counterpart in the effective theory described by
$ H^{|\Delta B|=1}$. $\mu$ is the low scale of the studied
process, e.g.\ in a $B$ meson decay one has $\mu={\cal O} (m_b)$.  A
consistent use of the N$^3$LO anomalous dimension matrix, however, needs
the calculation of $C_{1,2}(\mu_{W})$ at the same order, which
requires the calculation of the finite parts of three-loop diagrams with
the $W$-mediated $b\to q_1 \bar q_2 q_3$ transition. This calculation is the subject of this
paper. Since some diagrams involve top-quark loops, one faces two-scale
loop integrals.

The paper is organized as follows. In the next section, we present
the complete effective Hamiltonian, which includes all evanescent
operators up to the third generation. Technical details of our
calculation are discussed in Section~\ref{sec::techn}, and the results
for the matching coefficients are provided in
Section~\ref{sec::results}. Furthermore, we derive the
renormalisation group evolution of the matching
coefficients from the high scale to the low scale. We summarize our
findings in Section~\ref{sec::concl}.
In the appendix, we present the remaining parts of the analytic results of the Wilson coefficients, which are not presented in the main part of the manuscript, for the three considered bases.



\section{\label{sec::eff}$|\Delta B|=1$ Effective Hamiltonian}

As introduced in the previous Section, in this work we consider the contributions to the weak Hamiltonian from current-current operators only. In the context of dimensional regularisation, the Hamiltonian in Eq.~\eqref{eq::HamDB1} must be extended to account for evanescent operators. These vanish in $d=4$ dimensions but are needed to renormalise the UV divergences of the physical operators. 
Evanescent operators receive counterterms proportional to physical operators such that their 
renormalised matrix elements vanish in the limit $d\to4$ \cite{Buras:1989xd}.
However, this condition does not fix terms of $\mathcal{O}(\epsilon)$ and higher in their definition, which are instead arbitrary and constitute a source of renormalisation-scheme dependence \cite{Herrlich:1994kh}.
Thus the coefficients of the various powers of $\epsilon$ can be chosen to restore suitable properties, such as some desired behaviour under Fierz transformation, which is a genuine four-dimensional operation.
We refer the reader to~\cite{Buras:1989xd,Herrlich:1994kh,Egner:2024azu} for detailed discussions on the topic.
In our work, we employ the scheme defined in~\cite{Egner:2024azu} and define the evanescent operators in the traditional basis according to
\begin{align}
    &E^{\prime\;(1)}_1=(\bar{q}_1^i\gamma^{\mu_1\mu_2\mu_3}P_L b^j)(\bar q_3^j \gamma_{\mu_1\mu_2\mu_3}P_L q_2^i)-(16-4\epsilon +{\cal A}_2 {\epsilon^2}+{\cal C}_1 {\epsilon^3})Q^\prime_1\nonumber,\\
    &E^{\prime\;(1)}_2=(\bar{q}_1^i\gamma^{\mu_1\mu_2\mu_3}P_L b^i)(\bar q_3^j \gamma_{\mu_1\mu_2\mu_3}P_L q_2^j)-(16-4\epsilon +{\cal A}_2{\epsilon^2}+{\cal C}_2 {\epsilon^3})Q^\prime_2\nonumber,\\
    &E^{\prime\;(2)}_1=(\bar{q}_1^i\gamma^{\mu_1\mu_2\mu_3\mu_4\mu_5}P_L b^j)(\bar q_3^j \gamma_{\mu_1\mu_2\mu_3\mu_4\mu_5}P_L q_2^i)-(256-224\epsilon +{\cal B}_1 {\epsilon^2}+{\cal C}_3 {\epsilon^3})Q^\prime_1\nonumber,\\
    &E^{\prime\;(2)}_2=(\bar{q}_1^i\gamma^{\mu_1\mu_2\mu_3\mu_4\mu_5}P_L b^i)(\bar q_3^j \gamma_{\mu_1\mu_2\mu_3\mu_4\mu_5}P_L q_2^j)-(256-224\epsilon +{\cal B}_2{\epsilon^2}+{\cal C}_4 {\epsilon^3})Q^\prime_2\nonumber,\\
    &E^{\prime\;(3)}_1=(\bar{q}_1^i\gamma^{\mu_1\mu_2\mu_3\mu_4\mu_5\mu_6\mu_7}P_L b^j)(\bar q_3^j \gamma_{\mu_1\mu_2\mu_3\mu_4\mu_5\mu_6\mu_7}P_L q_2^i)
    \nonumber\\&\mbox{}\hspace*{17em}
    -(4096-7680\epsilon +{\cal B}_3 {\epsilon^2}+{\cal C}_5 {\epsilon^3})Q^\prime_1\nonumber,\\
    &E^{\prime\;(3)}_2=(\bar{q}_1^i\gamma^{\mu_1\mu_2\mu_3\mu_4\mu_5\mu_6\mu_7}P_L b^i)(\bar q_3^j \gamma_{\mu_1\mu_2\mu_3\mu_4\mu_5\mu_6\mu_7}P_L q_2^j)
    \nonumber\\&\mbox{}\hspace*{17em}
    -(4096-7680\epsilon +{\cal B}_4{\epsilon^2}+{\cal C}_6 {\epsilon^3})Q^\prime_2,
    \label{eq:ev-db1}
\end{align}
where $\gamma^{\mu_1\cdots\mu_n}$ is a shorthand notation for $\gamma^{\mu_1}\cdots \gamma^{\mu_n}$. 
The coefficients ${\cal A}_2$, ${\cal B}_{1}$ and ${\cal B}_2$ read~\cite{Egner:2024azu}
\begin{equation}
    {\cal A}_2=-4,\qquad {\cal B}_1=-\frac{45936}{115},\qquad {\cal B}_2=-\frac{115056}{115}.
\end{equation}
For the computation of $C_1$ and $C_2$ we use the $Z$ factors from Ref.~\cite{Egner:2024azu} where
${\cal B}_3={\cal B}_4=0$ was chosen, which we adopt in our calculation.
The remaining coefficients determine the renormalisation-scheme dependence of the Wilson coefficients at N$^3$LO and are left symbolic in our results. 
In Section~\ref{subs::Change_Of_Basis} we propose a simple scheme choice that restores Fierz invariance at N$^3$LO and thus extends the considerations of Ref.~\cite{Egner:2024azu}.

As mentioned before, in this paper we consider the so-called CMM basis as well. Here, the evanescent operators take the simpler expressions~\cite{Gorbahn:2004my} 
\begin{align}
    &E^{(1)}_1=(\bar{q}_1\gamma^{\mu_1\mu_2\mu_3}T^a P_L b)(\bar q_3 \gamma_{\mu_1\mu_2\mu_3}T^a P_L q_2)-16\;Q_1\nonumber,\\
    &E^{(1)}_2=(\bar{q}_1\gamma^{\mu_1\mu_2\mu_3}P_L b)(\bar q_3 \gamma_{\mu_1\mu_2\mu_3}P_L q_2)-16\;Q_2\nonumber,\\
    &E^{(2)}_1=(\bar{q}_1\gamma^{\mu_1\mu_2\mu_3\mu_4\mu_5}T^a P_L b)(\bar q_3 \gamma_{\mu_1\mu_2\mu_3\mu_4\mu_5}T^a P_L q_2)-256\;Q_1-20\;E_1^{(1)}\nonumber,\\
    &E^{(2)}_2=(\bar{q}_1\gamma^{\mu_1\mu_2\mu_3\mu_4\mu_5}P_L b)(\bar q_3\gamma_{\mu_1\mu_2\mu_3\mu_4\mu_5}P_L q_2)-256\;Q_2-20\;E_2^{(1)}\nonumber,\\
    &E^{(3)}_1=(\bar{q}_1\gamma^{\mu_1\mu_2\mu_3\mu_4\mu_5\mu_6\mu_7}T^a P_L b)(\bar q_3 \gamma_{\mu_1\mu_2\mu_3\mu_4\mu_5\mu_6\mu_7}T^a P_L q_2)-4096\;Q_1-336\;E_1^{(1)}\nonumber,\\
    &E^{(3)}_2=(\bar{q}_1\gamma^{\mu_1\mu_2\mu_3\mu_4\mu_5\mu_6\mu_7}P_L b)(\bar q_3\gamma_{\mu_1\mu_2\mu_3\mu_4\mu_5\mu_6\mu_7}P_L q_2)-4096\;Q_2-336\;E_2^{(1)}.
    \label{eq:ev-db1-CMM}
\end{align}

\section{\label{sec::techn}Technicalities}

\begin{figure}[t]
\centering
\begin{subfigure}{.3\textwidth}
        \centering
        \includegraphics[width=1.0\textwidth]{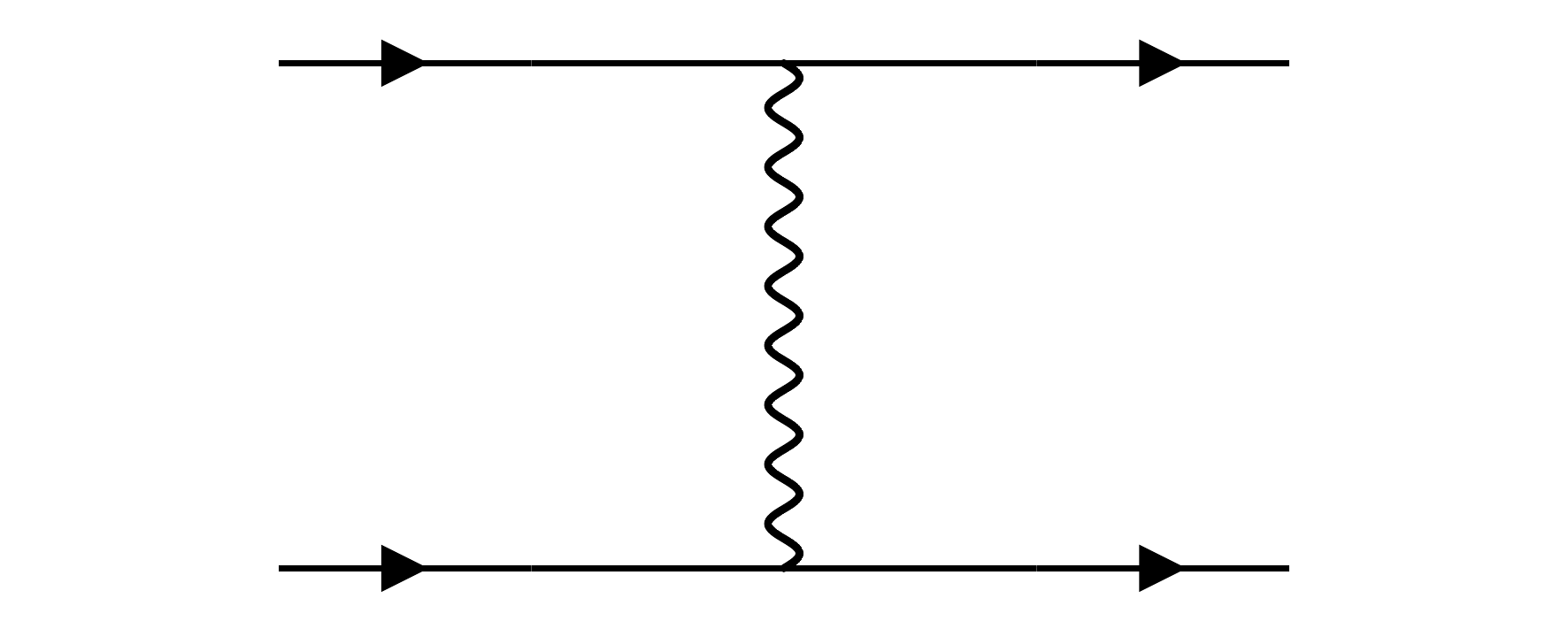} 
        \caption{}\label{fig:FD0L1}
    \end{subfigure}
\begin{subfigure}{.3\textwidth}
        \centering
        \includegraphics[width=1.0\textwidth]{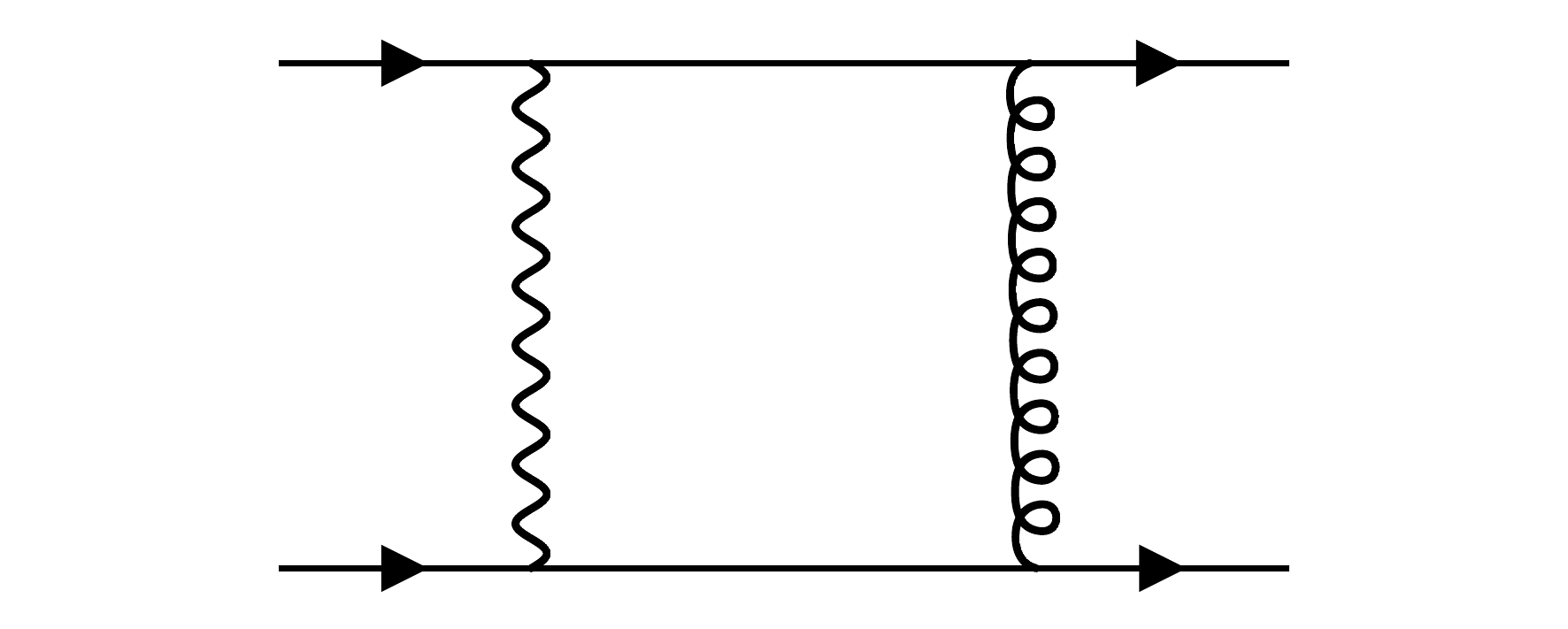} 
        \caption{}\label{fig:FD1L1}
    \end{subfigure}
    \begin{subfigure}{.3\textwidth}
        \centering
        \includegraphics[width=1.0\textwidth]{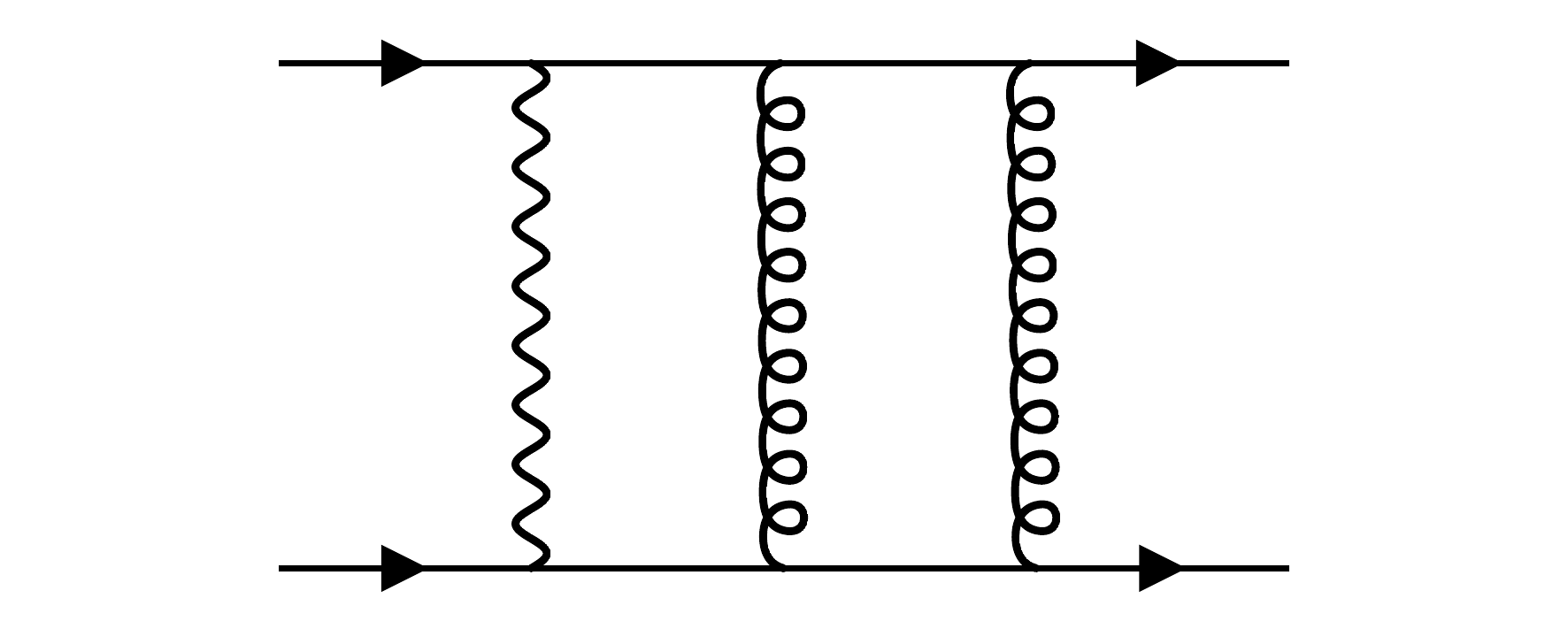} 
        \caption{}\label{fig:FD2L1}
    \end{subfigure}
    \begin{subfigure}{.3\textwidth}
        \centering
        \includegraphics[width=1.0\textwidth]{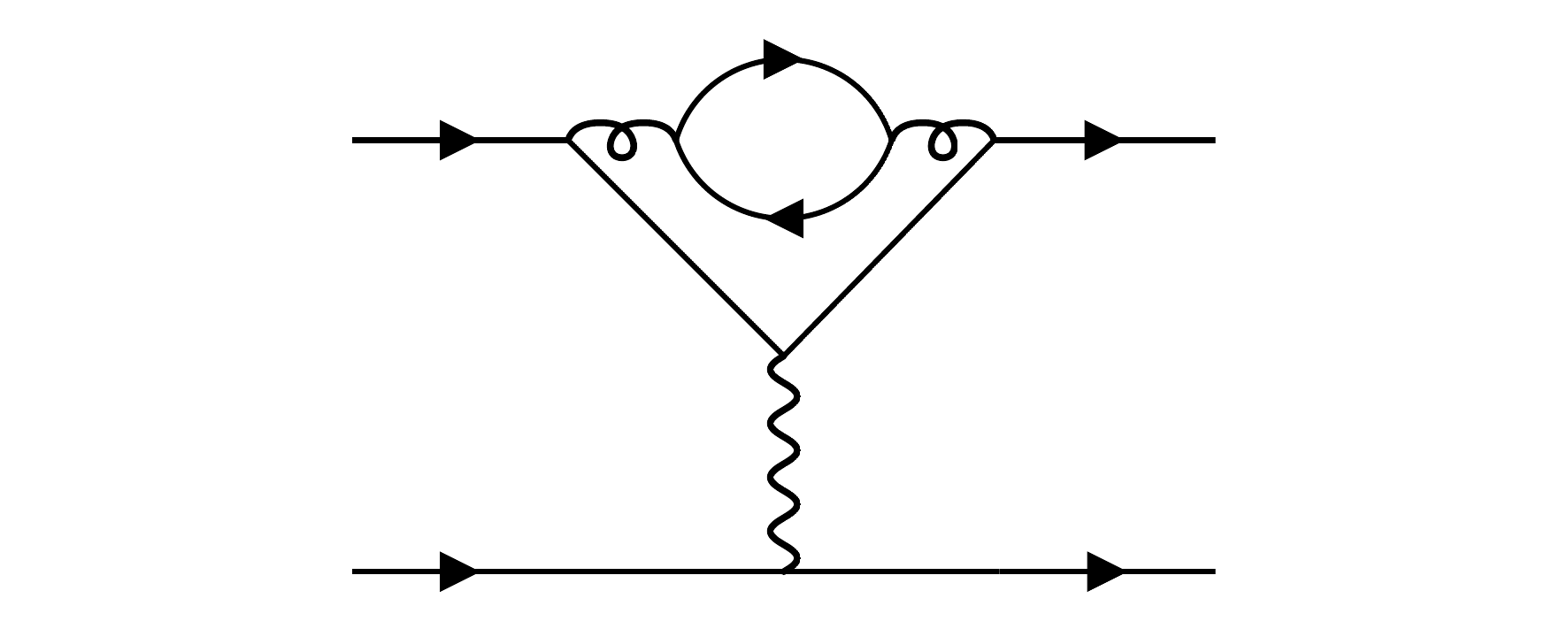}
    \caption{}\label{fig:FD2L2}
    \end{subfigure}
\begin{subfigure}{.3\textwidth}
        \centering
        \includegraphics[width=1.0\textwidth]{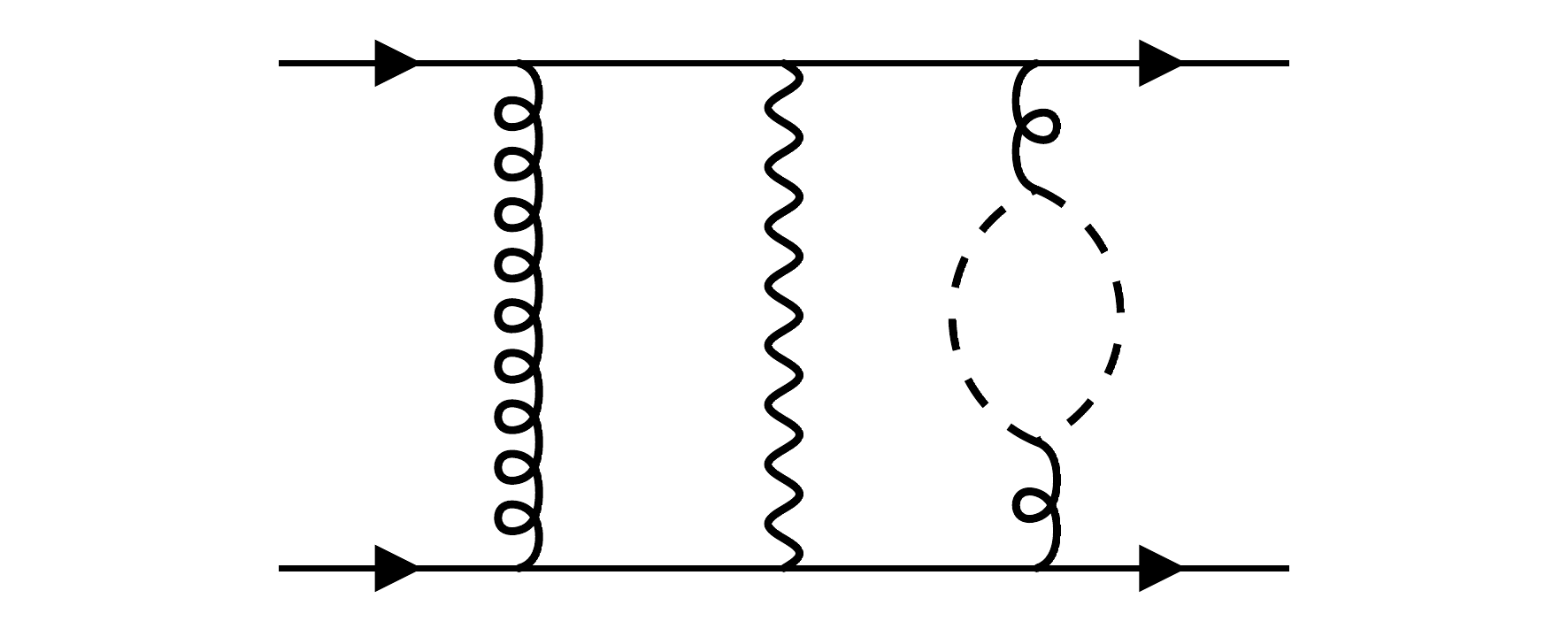} 
        \caption{}\label{fig:FD1}
    \end{subfigure}
    \begin{subfigure}{.3\textwidth}
        \centering
        \includegraphics[width=1.0\textwidth]{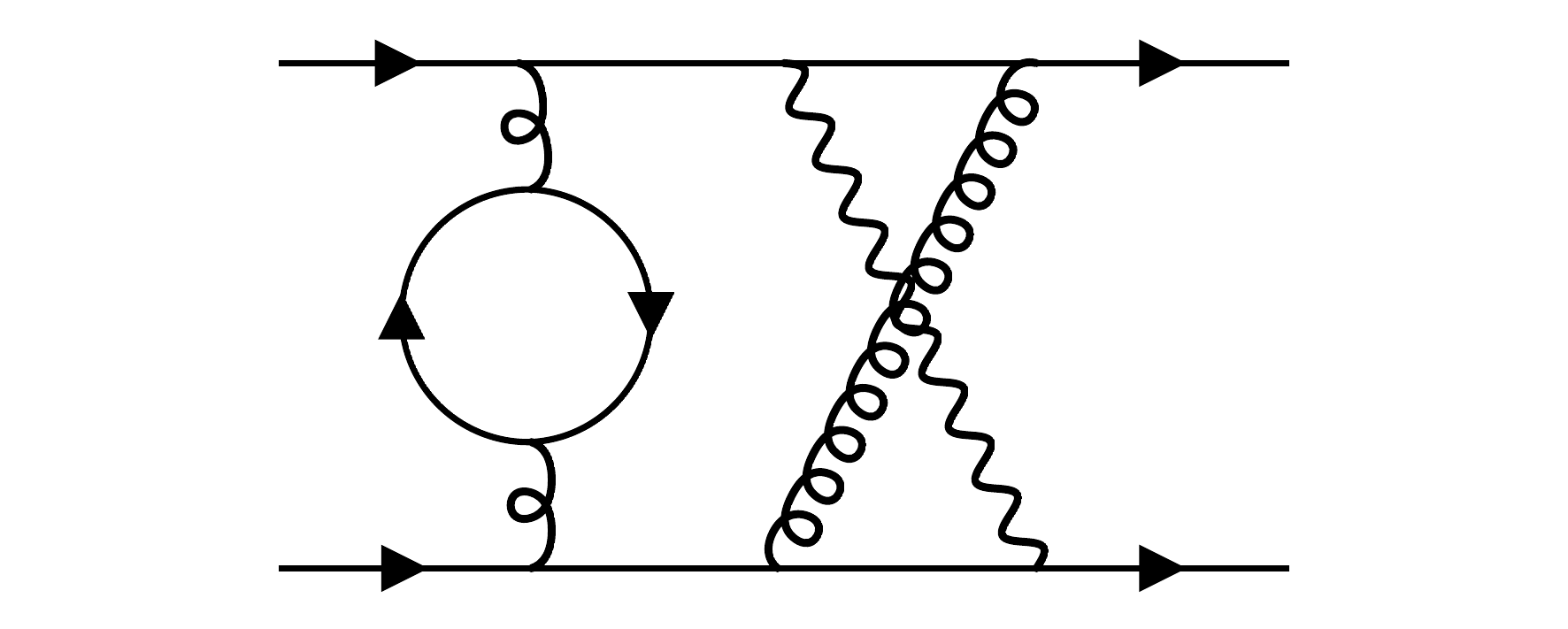} 
        \caption{}\label{fig:FD2}
    \end{subfigure}
    \begin{subfigure}{.3\textwidth}
        \centering
        \includegraphics[width=1.0\textwidth]{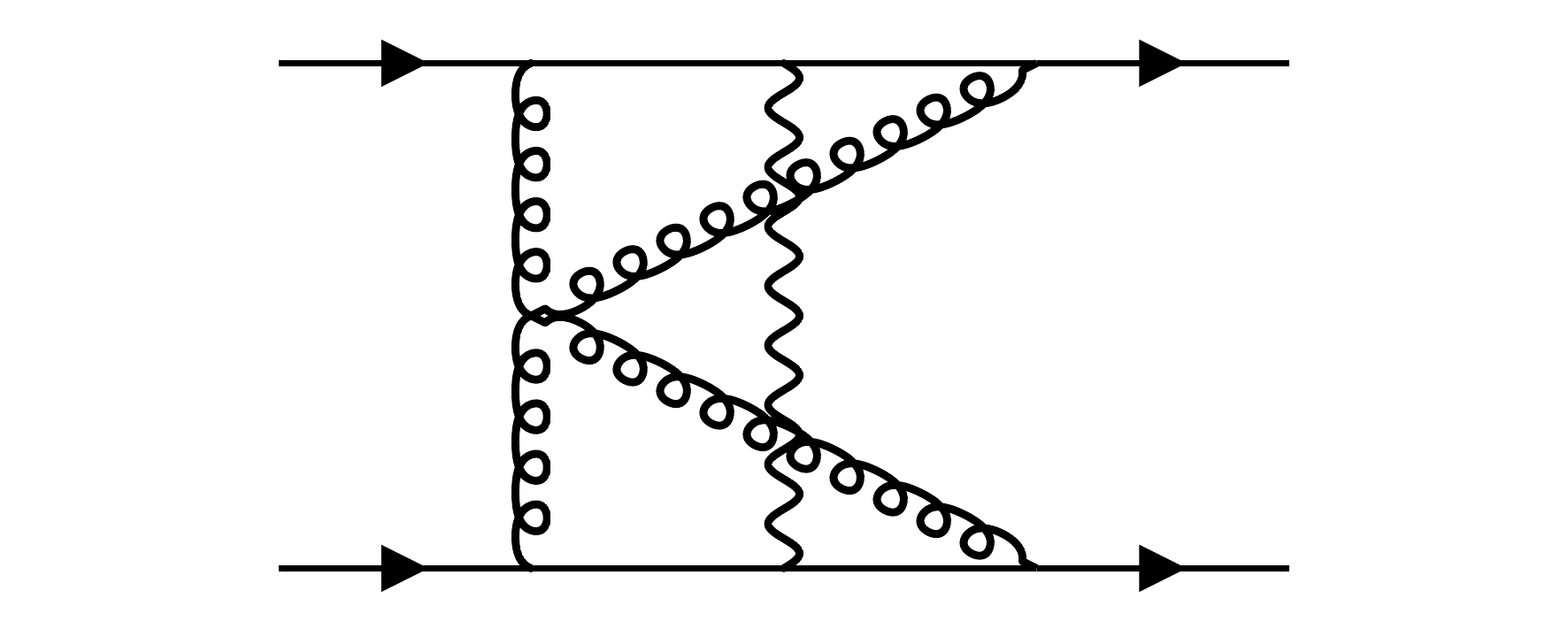}
    \caption{}\label{fig:FD3}
    \end{subfigure}
    \begin{subfigure}{.3\textwidth}
        \centering
        \includegraphics[width=1.0\textwidth]{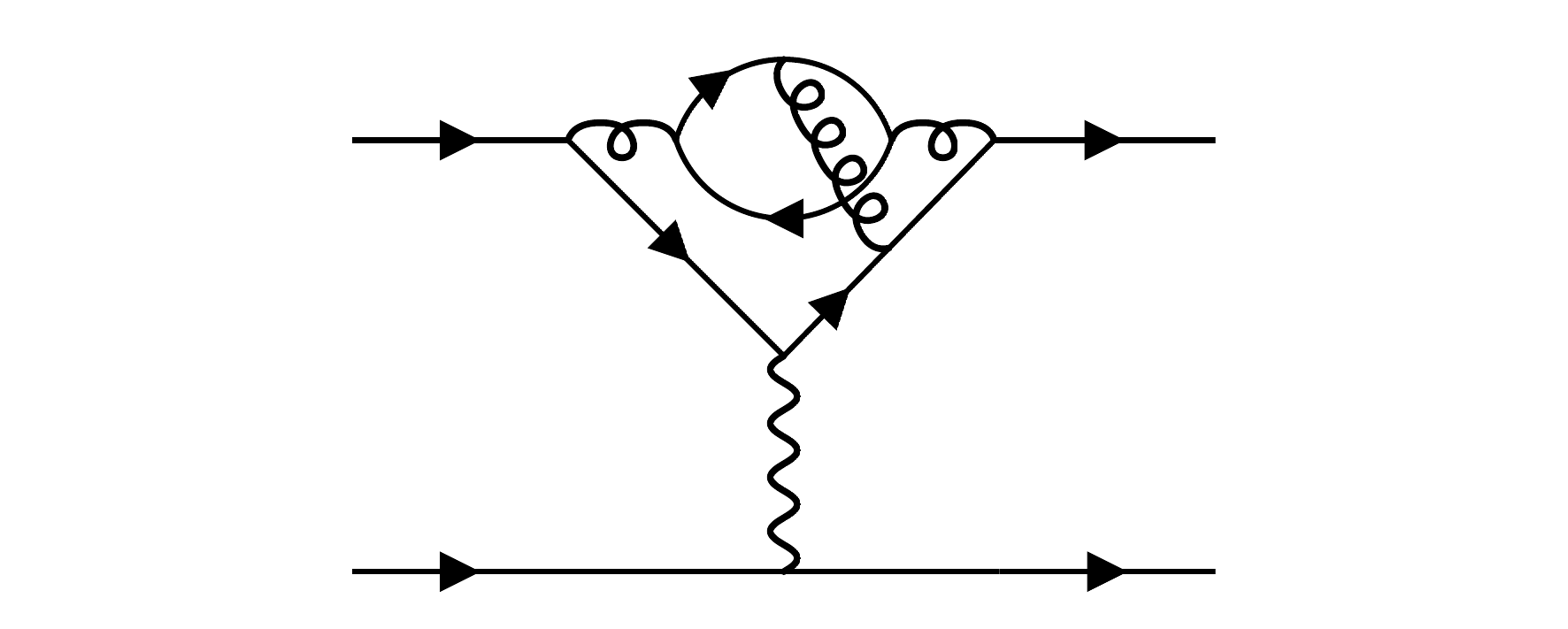}
    \caption{}\label{fig:FD4}
    \end{subfigure}
    \begin{subfigure}{.3\textwidth}
        \centering
        \includegraphics[width=1.0\textwidth]{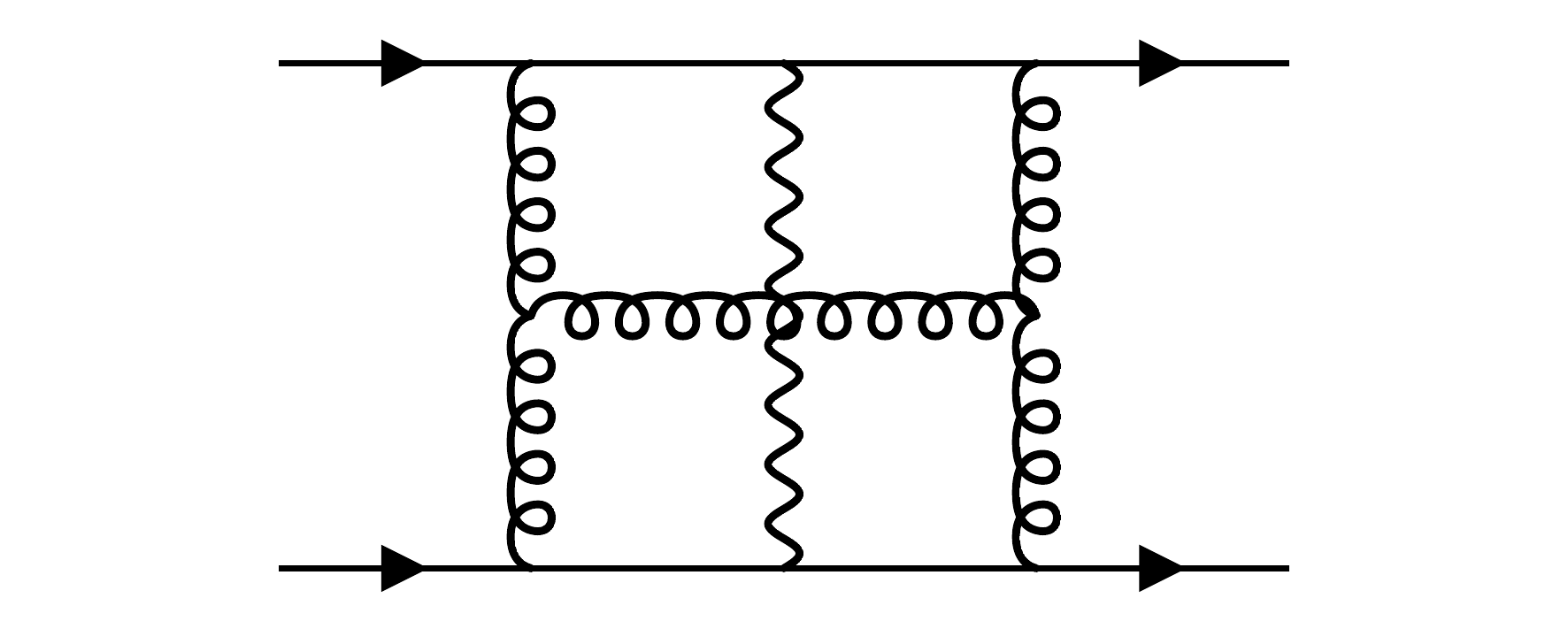}
    \caption{}\label{fig:FD5}
    \end{subfigure}
    \begin{subfigure}{.3\textwidth}
        \centering
        \includegraphics[width=1.0\textwidth]{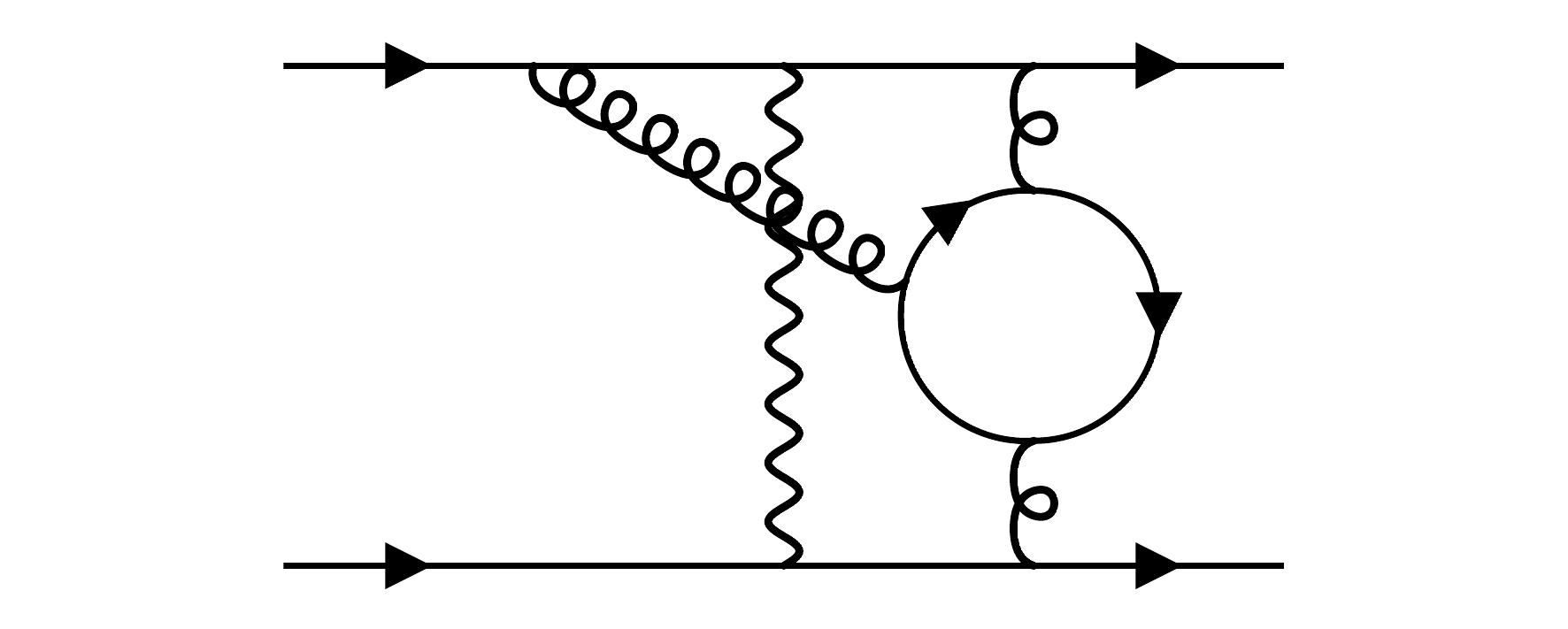}
    \caption{}\label{fig:FD6}
    \end{subfigure}
    \begin{subfigure}{.3\textwidth}
        \centering
        \includegraphics[width=1.0\textwidth]{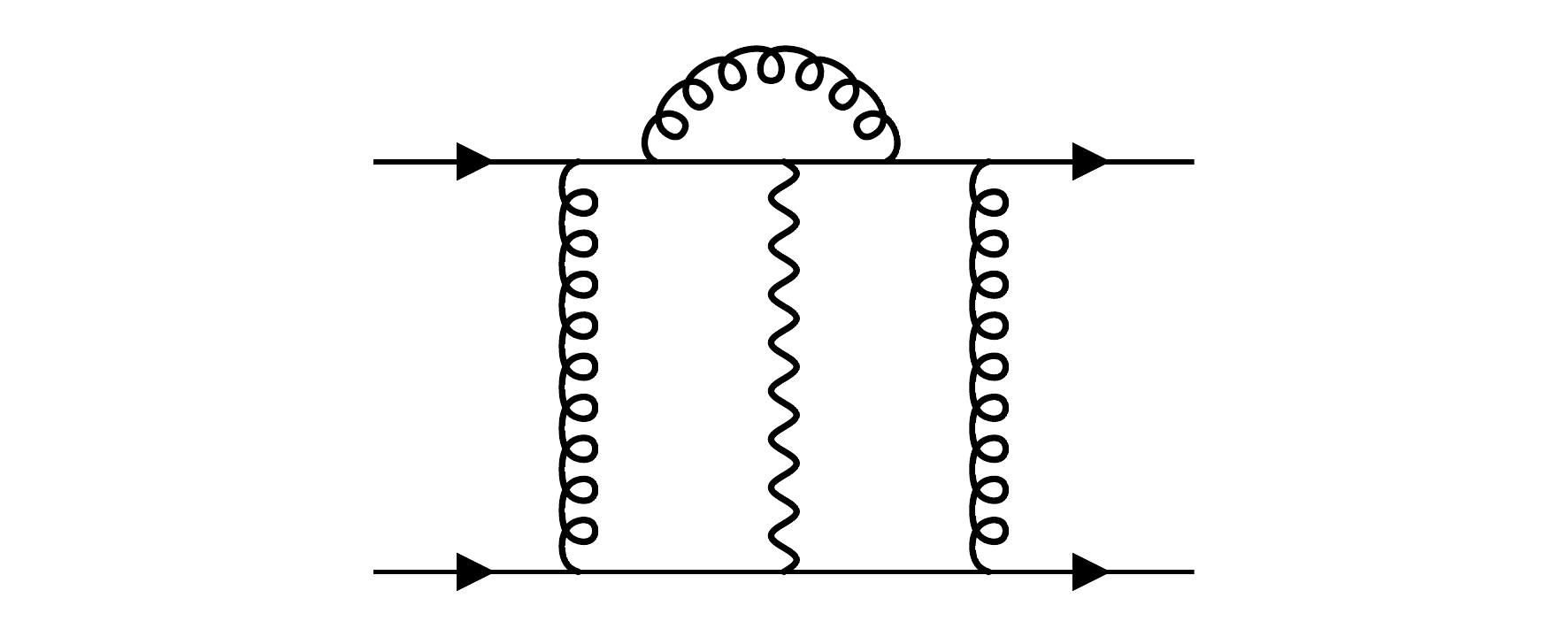}
    \caption{}\label{fig:FD7}
    \end{subfigure}
    \begin{subfigure}{.3\textwidth}
        \centering
        \includegraphics[width=1.0\textwidth]{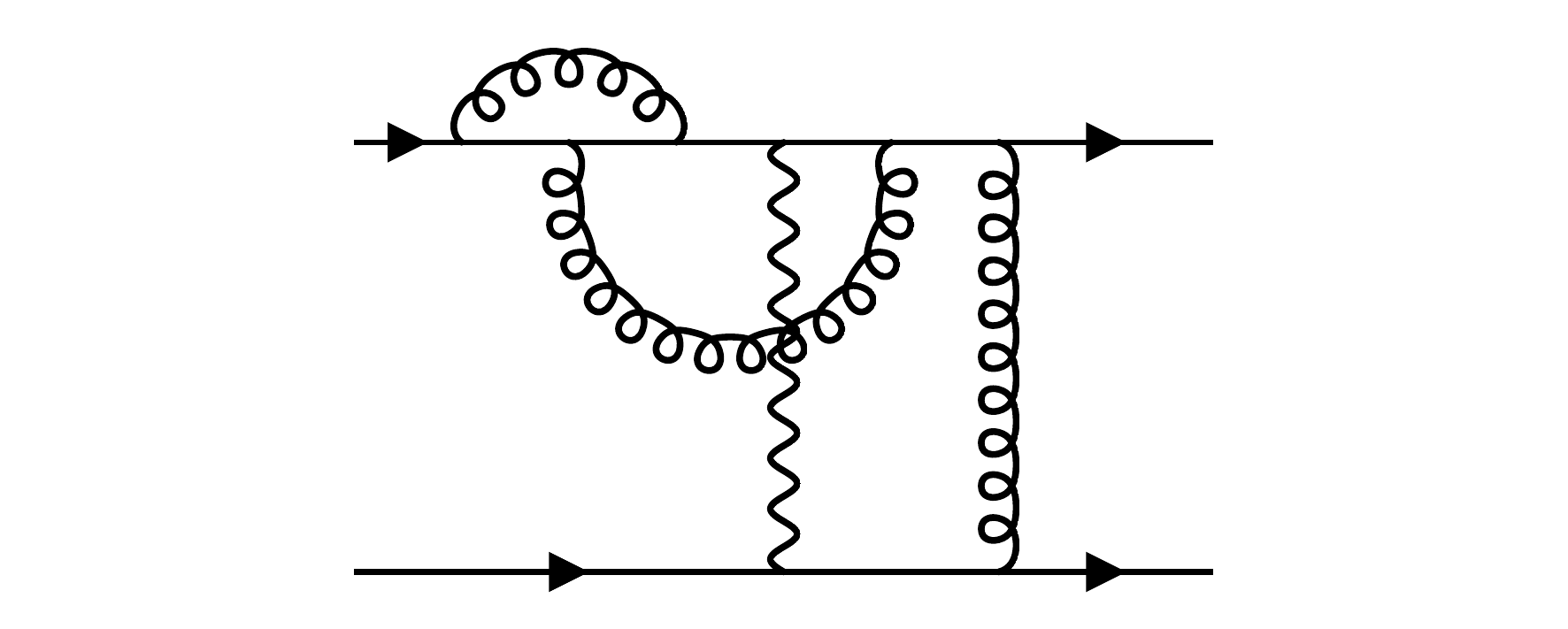}
    \caption{}\label{fig:FD8}
    \end{subfigure}
    \caption{Sample Feynman diagrams contributing to current-current Standard Model processes at tree-level (\ref{fig:FD0L1}), $\mathcal{O}(\alpha_s)$ (\ref{fig:FD1L1}), $\mathcal{O}(\alpha_s^2)$ (\ref{fig:FD2L1}, \ref{fig:FD2L2}) and $\mathcal{O}(\alpha_s^3)$ (\ref{fig:FD1}-\ref{fig:FD8}). Dashed, solid, wavy and curly lines correspond to ghost, fermion, W-boson and gluon propagators, respectively. Diagrams generated with FeynGame~\cite{Harlander:2020cyh,Bundgen:2025utt}. }
    \label{fig::diags}
\end{figure}

The results for the Wilson coefficients are obtained via a matching
procedure, in which we require the equality (up to terms suppressed by
$1/m_W^2$) of the Green's functions calculated within the effective
theory (see Section~\ref {sec::eff}) and those calculated within the
full Standard Model. For the calculation of $C_1$ and $C_2$, it is
convenient to consider four-point functions involving two external
quarks and two external antiquarks, with all four flavours being
distinct. Since the Wilson coefficients are independent of the chosen
kinematics, we are free to make a convenient choice and set all
external momenta to zero, so that all loop integrals simplify to vacuum integrals. 
Consequently, within the framework of the effective theory, all loop
diagrams are equal to zero when dimensional regularization is
applied to both UV and infrared divergences. In the context of the full theory, however, vacuum integrals
up to three loops must be calculated. 
Since we have no closed loops involving $\gamma_5$, we employ anti-commuting $\gamma_5$ in all our calculations.
Example Feynman diagrams are
shown in Fig.~\ref{fig::diags}.

All Feynman diagrams contain the $W$ boson; some also
involve the top quark. All other particles are massless. To simplify
the calculation, we perform a Taylor expansion of all top-quark
propagators around the mass of the $W$ boson. As a result, we only
need to compute vacuum integrals that depend on a single mass scale.
This expansion in terms of $m_t-m_W$ has already proven effective in
other (similar) applications (see, e.g., Ref.~\cite{Misiak:2004ew}). We will
calculate 9~expansion terms. In
Section~\ref{sec::results}, we demonstrate that this yields an
accuracy in the per-mille range of the calculated N$^3$LO correction for physical values of $m_W$ and
$m_t$.

To calculate the Feynman diagrams, we employ a well-established
procedure. It relies on several software packages that work in close
coordination to minimize manual effort. The amplitudes are generated
using \texttt{qgraf}~\cite{Nogueira:1991ex}.  We have 6, 133 and 4166 diagrams at one-, two and three loops, respectively.  The output
is then processed by \texttt{tapir}~\cite{Gerlach:2022qnc} to produce
input data for
\texttt{exp}~\cite{Seidensticker:1999bb,Harlander:1998cmq,exp_git},
which in turn generates \texttt{FORM}~\cite{Davies:2026cci} code for
the individual diagrams. In the next step, we use our in-house program
\texttt{calc}, written primarily in \texttt{FORM}, to process these
diagrams. Specifically, we perform an expansion in terms of the mass
difference $m_t-m_W$
and apply projectors to obtain the scalar functions multiplying
the tree-level matrix elements of the various operators (see, e.g.,
Section~2 of Ref.~\cite{Reeck:2024iwk}).  This leads to expressions
for $C_1$ and $C_2$, as well as for the corresponding evanescent
Wilson coefficients. Furthermore, we compute the traces over the
$\gamma$-matrices using \texttt{FORM}.

At this stage, it becomes
necessary to evaluate vacuum integrals with one, two, and three loops;
this can be done efficiently using
\texttt{MATAD}~\cite{Steinhauser:2000ry}. \texttt{MATAD} contains
solutions of the integration-by-parts equations together with explicit
expressions for the master integrals, and implements an efficient
expansion in $\epsilon$. It is, therefore, highly suitable for the
problem at hand.
As a result of the calculation, we obtain the bare amplitude within the full Standard Model up to three loops.

In the next step, we must perform the renormalisation. In the full
theory, we carry out the renormalisation for QCD with $n_f=6$
flavours. We adopt the $\overline{\rm MS}$ scheme for the strong
coupling constant as well as for the top-quark mass,\footnote{In the supplementary file~\cite{progdata} we provide the expressions for the top-quark mass in the pole scheme, obtained via a scheme transformation on the final result.} which requires $Z$~factors at the
two-loop order. We do not renormalise the gauge parameter, as it only
appears in the bare expressions at the three-loop order.

We omit the light-quark contributions to the wave-function renormalisation of the external quarks, as
these massless contributions cancel out against the corresponding terms
in the effective theory during the matching procedure.  Contributions
involving closed top-quark loops appear only in the full theory. These
are accounted for by using the (bare) decoupling constant $\zeta_2^0$,
which was calculated up to three-loop order in
Ref.~\cite{Chetyrkin:1997un}.

The final expression still contains $1/\epsilon$ poles, which cancel
each other out during the matching step. It is parameterized in
terms of $\alpha_s$ with six active flavors. Therefore, as a final
step, we must convert $\alpha_s^{(6)}$ into $\alpha_s^{(5)}$. For
this, we use the corresponding two-loop decoupling relation, while
also accounting for higher-order terms in
$\epsilon$~\cite{Grozin:2007fh}.

On the effective-theory side we work in $n_l=5$-flavour QCD. 
We renormalise $\alpha_s$ again in the $\overline{\rm MS}$
scheme. The counterterms resulting from operator mixing are
conveniently accounted for by renormalising the Wilson coefficients of
the physical operators $C_1$ and $C_2$, as well as those of the
evanescent operators introduced in Section~\ref{sec::eff}. The results for all $Z$~factors are available in the literature:
for the traditional basis, they can be found in
Ref.~\cite{Egner:2024azu}, and for the CMM basis, in
Ref.~\cite{Gorbahn:2004my,Egner:2025}.

Since this part of the renormalisation is less common than the
standard multiplicative renormalisation, we describe it in somewhat
greater detail. In doing so, we follow the notation used in
Ref.~\cite{Egner:2024azu} and introduce a $6\times6$ renormalisation
matrix for both the traditional basis and the CMM basis:
\begin{eqnarray}
  \left(Z_{ij}\right) &=&
  \left(
  \begin{array}{cc}
  Z_{QQ} & Z_{QE} \\
  Z_{EQ} & Z_{EE}
  \end{array}
  \right)
  \,.
  \label{eq::Zij}
\end{eqnarray}
It contains the entries of the 
operators $\{O_1, O_2, E_1^{(1)}, E_2^{(1)}, E_1^{(2)}, E_2^{(2)}\}$
in the given order.
The unrenormalised Wilson coefficients are then related to the
renormalised ones via the relation
\begin{eqnarray}
        C_i^0 &=& C_j Z_{ji}
        \,.
\end{eqnarray}
Using the notation of Eq.~(\ref{eq::Zij}) we can also write
\begin{eqnarray}
   C_Q^0 &=& C_Q Z_{QQ} + C_E Z_{EQ}\,,\nonumber\\
   C_E^0 &=& C_Q Z_{QE} + C_E Z_{EE}\,.
   \label{eq::CQCE}
\end{eqnarray}
It should be noted that we must renormalise the Wilson coefficients of
the evanescent operators, since we perform the matching in $d \neq 4$
dimensions, and the matrix elements of the evanescent operators
therefore do not vanish at tree level. Furthermore, as can be seen from
Eq.~(\ref{eq::CQCE}), the renormalised matching coefficients $C_E$ multiply
the matrix elements of physical operators.

Recall that at tree-level only physical matching coefficients occur
and the evanescent operators of $n^{\rm th}$ order for the first time
and $n$-loop order. Consequently, we require $Z_{QQ}$ up to three-loop
order as well as the $2\times2$
blocks of $Z_{QE}$ and $Z_{EQ}$ associated with the first-generation
evanescent operators to two-loop order.  For the remaining four entries
of $Z_{QE}$ and $Z_{EQ}$, the one-loop approximation is
sufficient. The same applies to the upper left $2\times 2$ block of
$Z_{EE}$. The remaining twelve entries of $Z_{EE}$ are not needed
for our calculation. The same statement holds for entries relevant for the
third-generation evanescent operators, which would be present in an
$8\times 8$ renormalisation matrix, as these appear for the first time
at three loops.  
The renormalisation constants which enter into our calculation in the traditional basis
are taken from the Appendix~A.1 of Ref.~\cite{Egner:2024azu}
and in the CMM basis from Appendix~C.5 of Ref.~\cite{Egner:2025}.

We perform the calculation for a general QCD gauge parameter $\xi$ and
verify that it cancels out in the final results for the matching
coefficients. It should be noted that a $\xi$-dependence persists in
the bare expressions. This dependence cancels out once
the decoupling relations for the external light-quark fields are
applied; the corresponding decoupling constant depends on $\xi$ starting
at the three-loop order~\cite{Chetyrkin:1997un}.

\section{\label{sec::results}Matching coefficients to N$^3$LO}

\subsection{Matching coefficients at the high scale}

For the perturbative expansion of the Wilson coefficients, we introduce
\begin{eqnarray}
        C_i &=& C_i^{(0)} 
               + \frac{\alpha_s}{4\pi} C_i^{(1)}
               + \left(\frac{\alpha_s}{4\pi}\right)^2 C_i^{(2)}
               + \left(\frac{\alpha_s}{4\pi}\right)^3 C_i^{(3)}
               + \mathcal{O}(\alpha_s^4)\,,\quad i=1,2\;,
\end{eqnarray}
with $\alpha_s\equiv \alpha_s(\mu_W)$,
where $\mu_W$ is the scale at which all 
particles with masses at the electroweak scale are integrated out.
An analogous formula also holds 
for $C_1^\prime$ and $C_2^\prime$ in the traditional basis.
The new contributions calculated in this work
are $C_1^{(3)}$, $C_2^{(3)}$, $C_1^{\prime,(3)}$ and $C_2^{\prime,(3)}$.
For the sake of completeness, we present the 
one- and two-loop results below. In the CMM basis 
the results are as follows:
\begin{align}
C_1^{(0)} &= 0\,,\nonumber\\
C_2^{(0)} &= 1\,,\nonumber\\
C_1^{(1)}
&= 15 + 6L,\nonumber\\
C_2^{(1)}
&= 0\,,\nonumber
\\[6pt]
C_1^{(2)}
&= \frac{3629}{24}
 + \frac{225}{2}L
 + 27L^2
 + 9\pi^2-T(x_t)
 + n_l\left(
   -\frac{145}{18}
   -\frac{20}{3}L
   -2L^2
   -\frac{2\pi^2}{3}
 \right)\,,\nonumber
\\[6pt]
C_2^{(2)}
&= \frac{127}{18}
 + \frac{46}{3}L
 + 4L^2
 + \frac{4\pi^2}{3}\,,
\end{align}
with $x_t=({\overline{m}_t(\mu_W)}/{M_W})^2$, 
where $\overline{m}_t$ is the top quark mass in the $\overline{\rm MS}$ scheme, $L=\log\left(\frac{\mu_W^2}{M_W^2}\right)$ and
\begin{equation}
T(x)=-(16x+8)\sqrt{4x-1}\,\mathrm{Cl}_2\left(2\arcsin\frac{1}{2\sqrt{x}}\right)
+\left(16x+\frac{20}{3}\right)\log x+32x+\frac{112}{9}\nonumber,
\end{equation}
where $\mathrm{Cl}_2$ is the Clausen function. We recall that $n_l=5$ denotes the number of light quarks.

In the traditional basis, the results are given by 
\begin{align}
C_1^{\prime(0)} &= 0\,,\nonumber\\
C_2^{\prime(0)} &= 1\,,\nonumber\\
C_1^{\prime(1)}
&= \frac{11}{2} + 3L\,,\nonumber\\
C_2^{\prime(1)}
&= -\frac{11}{6} - L\,,\nonumber
\\[6pt]
C_1^{\prime(2)}
&= \frac{14565}{368}
 + \frac{9\pi^2}{2}
 + \frac{205}{4}L
 + \frac{27}{2}L^2
 -\frac{T(x_t)}{2}
 + n_l\left(
   -\frac{55}{12}
   -\frac{\pi^2}{3}
   -\frac{10}{3}L
   -L^2
 \right)\,,\nonumber
\\[6pt]
C_2^{\prime(2)}
&= -\frac{1409251}{16560}
 - \frac{\pi^2}{6}
 - \frac{85}{12}L
 - \frac{1}{2}L^2
 +\frac{T(x_t)}{6}
 + n_l\left(
   \frac{55}{36}
   + \frac{\pi^2}{9}
   + \frac{10}{9}L
   + \frac{1}{3}L^2
 \right).
\end{align}

We compute the three-loop expression in an expansion in
\begin{eqnarray}
        \delta &=& 1 - \frac{m_W}{\overline{m}_t}\,.
\end{eqnarray}
Therefore, we parametrize the three-loop coefficients as follows:
\begin{eqnarray}
        C_i^{(3)} &=& \sum_{k\ge0} C_i^{(3),k} \delta^k
        \label{eq::C_delta}
\end{eqnarray}
and analogously for $C_i^{\prime(3)}$. In the following
we present explicit results for all three-loop coefficients
both in the traditional and in the CMM basis.
Computer-readable expressions can be downloaded from~\cite{progdata}.
In the supplementary files we also present results that are parametrized in terms of the top quark pole mass.

Our results for $C_i^{(3),k}$ read in the CMM basis:
\begin{align*}
C_1^{(3),0} ={}&
 n_t^2 \left( \frac{7004}{81} - 1224\,S_2 + 192\,\zeta_3 \right) 
 \\[2pt]
&+ n_t n_l \left( -\frac{10808}{27} - \frac{296}{27}\,\pi^2 + 72\,S_2
                 + 16\,T_1^\epsilon - \frac{32}{3}\,\zeta_3 \right) \\[2pt]
&+ n_t \left( -8\,B_4 - 60\,D_4 + 4\,D_5 + \frac{152}{3}\,S_2^\epsilon \right. 
\left. + \frac{415431}{70}\,S_2 - 208\,T_1^\epsilon + \frac{7541}{9}\,\zeta_3 \right. \\[2pt]
&\qquad\left. - \frac{1369}{180}\,\pi^4 - \frac{276179}{3780}\,\pi^2
              + \frac{2033539}{3780} \right) 
+ n_l^2 \left( \frac{361}{243} + \frac{40}{27}\,\pi^2 + \frac{16}{9}\,\zeta_3 \right) \\[2pt]
&+ n_l \left( -\frac{178289}{324} - 59\,\pi^2 - \frac{4}{9}\,\pi^4
              - \frac{412}{9}\,\zeta_3 \right) \\[2pt]
&+ n_t\,\bigl( 132 - 16\,n_l \bigr)\,E_3 
+ \frac{184403}{27} + \frac{2809}{6}\,\pi^2 - \frac{56}{15}\,\pi^4
  - \frac{21940}{9}\,\zeta_3 \\[2pt]
&+ \lM \Big[ n_t n_l\Big( \frac{1600}{27} - 216\,S_2 \Big)
         + n_t\Big( 4968\,S_2 - \frac{11936}{9} \Big) \\
&\qquad + n_l^2\Big( \frac{200}{27} + \frac{8}{9}\,\pi^2 \Big)
         + n_l\Big( -\frac{4313}{9} - \frac{76}{3}\,\pi^2 - 80\,\zeta_3 \Big) \\[2pt]
&\qquad + \frac{17243}{4} + 188\,\pi^2 - 672\,\zeta_3 \Big] \\[2pt]
&+ \lM^2 \left[ + \frac{40}{9}\,n_l^2 - 177\,n_l + \frac{2809}{2} \right] 
+ \lM^3 \left[ \frac{8}{9}\,n_l^2 - \frac{76}{3}\,n_l + 188 \right]\,,
\end{align*}
\begin{align*}
C_2^{(3),0} ={}&
 n_t \left( \frac{32}{3}\,S_2^\epsilon + \frac{15048}{35}\,S_2
            - 16\,T_1^\epsilon + 56\,\zeta_3 \right. 
\left. - \frac{19}{45}\,\pi^4 - \frac{31811}{945}\,\pi^2
            - \frac{763517}{2835} \right) \\[2pt]
&+ n_l \left( -\frac{194}{9} - \frac{112}{27}\,\pi^2
              + \frac{32}{3}\,\zeta_3 \right) 
+ \frac{48841}{108} + \frac{614}{9}\,\pi^2 - \frac{28}{45}\,\pi^4
  - \frac{764}{3}\,\zeta_3 \\[2pt]
&+ \lM \Big[ n_t\Big( 216\,S_2 - \frac{1600}{27} \Big)
         + n_l\Big( -\frac{586}{27} - \frac{8}{3}\,\pi^2 \Big) 
+ \frac{2269}{6} + \frac{124}{3}\,\pi^2 - 112\,\zeta_3 \Big] \\[2pt]
&+ \lM^2 \left[ -\frac{112}{9}\,n_l + \frac{614}{3} \right] 
+ \lM^3 \left[ -\frac{8}{3}\,n_l + \frac{124}{3} \right]\,,
\end{align*}
where $n_t=1$ denotes the contribution from the diagrams with a closed top quark loop. Furthermore, we have~\cite{Steinhauser:2000ry}
\begin{align}
D_5 &= 6\zeta_3 - \frac{469}{27}\zeta_4 + \frac{8}{3}\left[\mathrm{Cl}_2\left(\frac{\pi}{3}\right)\right]^2 - 16 \sum_{m>n>0} \frac{(-1)^m \cos(2\pi n/3)}{m^3 n} \nonumber \\
    &\approx -8.2168598175087380629133983386010858249695 \, , \nonumber \\
D_4 &= 6\zeta_3 - \frac{77}{12}\zeta_4 - 6\left[\mathrm{Cl}_2\left(\frac{\pi}{3}\right)\right]^2 \, , \nonumber \\
B_4 &= -4\zeta_2 \log^2 2 + \frac{2}{3}\log^4 2 - \frac{13}{2}\zeta_4 + 16\mathrm{Li}_4\left(\frac{1}{2}\right) \, , \nonumber \\
E_3 &= -\frac{139}{3} - \frac{\pi\sqrt{3}\log^2 3}{8} - \frac{17\pi^3\sqrt{3}}{72} - \frac{21}{2}\zeta_2 + \frac{1}{3}\zeta_3 \nonumber \\
    &\quad + 10\sqrt{3}\mathrm{Cl}_2\left(\frac{\pi}{3}\right) - 6\sqrt{3}\mathrm{Im}\left[\mathrm{Li}_3\left(\frac{e^{-i\pi/6}}{\sqrt{3}}\right)\right] \, , \nonumber \\
S_2 &= \frac{4}{9\sqrt{3}}\mathrm{Cl}_2\left(\frac{\pi}{3}\right) \, , \nonumber \\
S_2^\epsilon &= -\frac{763}{32} - \frac{9\pi\sqrt{3}\log^2 3}{16} - \frac{35\pi^3\sqrt{3}}{48} + \frac{195}{16}\zeta_2 - \frac{15}{4}\zeta_3 + \frac{57}{16}\zeta_4 \nonumber \\
    &\quad + \frac{45\sqrt{3}}{2}\mathrm{Cl}_2\left(\frac{\pi}{3}\right) - 27\sqrt{3}\mathrm{Im}\left[\mathrm{Li}_3\left(\frac{e^{-i\pi/6}}{\sqrt{3}}\right)\right] \, , \nonumber \\
T_1^\epsilon &= -\frac{45}{2} - \frac{\pi\sqrt{3}\log^2 3}{8} - \frac{35\pi^3\sqrt{3}}{216} - \frac{9}{2}\zeta_2 + \zeta_3 
\nonumber\\&\quad
+ 6\sqrt{3}\mathrm{Cl}_2\left(\frac{\pi}{3}\right) - 6\sqrt{3}\mathrm{Im}\left[\mathrm{Li}_3\left(\frac{e^{-i\pi/6}}{\sqrt{3}}\right)\right] \,.
\end{align}

In the traditional basis we have:
\begin{align*}
C_1^{\prime(3),0} ={}&
 n_t^2\Big(\frac{3502}{81}-612S_2+96\zeta_3\Big) \\[2pt]
&+n_t n_l\Big(-\frac{5404}{27}-\frac{148}{27}\pi^2+36S_2
                 +8T_1^\epsilon-\frac{16}{3}\zeta_3-8E_3\Big) \\[2pt]
&+n_t\Big(-4B_4-30D_4+2D_5+66E_3+\frac{76}{3}S_2^\epsilon
                 +\frac{396531}{140}S_2-104T_1^\epsilon \\[2pt]
&\qquad\quad+\frac{7541}{18}\zeta_3-\frac{1369}{360}\pi^4
                 -\frac{276179}{7560}\pi^2+\frac{2313539}{7560}\Big) \\[2pt]
&+n_l^2\Big(\frac{541}{486}+\frac{20}{27}\pi^2+\frac{8}{9}\zeta_3\Big)
 +n_l\Big(-\frac{112334525}{342792}-\frac{521}{18}\pi^2
                 -\frac{2}{9}\pi^4+\frac{494}{23}\zeta_3\Big) \\[2pt]
&+\frac{1248081551117}{266806440}+\frac{2687}{12}\pi^2
                 -\frac{28}{15}\pi^4-\frac{225472472}{96669}\zeta_3 \\[2pt]
&+\lM\Big[n_t n_l\Big(\frac{800}{27}-108S_2\Big)
            +n_t\Big(2484S_2-\frac{5968}{9}\Big)
            +n_l^2\Big(\frac{100}{27}+\frac{4}{9}\pi^2\Big) \\[2pt]
&\qquad\quad+n_l\Big(-\frac{2119}{9}-\frac{38}{3}\pi^2-40\zeta_3\Big)
            +\frac{5057347}{2760}+94\pi^2-336\zeta_3\Big] \\[2pt]
&+\lM^2\Big[\frac{20}{9}n_l^2-\frac{521}{6}n_l+\frac{2687}{4}\Big]
 +\lM^3\Big[\frac{4}{9}n_l^2-\frac{38}{3}n_l+94\Big]\,.
\end{align*}

\begin{align*}
C_2^{\prime(3),0} ={}&
 n_t^2\Big(-\frac{3502}{243}+204S_2-32\zeta_3\Big) \\[2pt]
&+n_t n_l\Big(\frac{5404}{81}+\frac{148}{81}\pi^2-12S_2
                -\frac{8}{3}T_1^\epsilon+\frac{16}{9}\zeta_3+\frac{8}{3}E_3\Big) \\[2pt]
&+n_t\Big(\frac{4}{3}B_4+10D_4-\frac{2}{3}D_5-22E_3
                +\frac{20}{9}S_2^\epsilon-\frac{18429}{28}S_2
                +\frac{56}{3}T_1^\epsilon \\[2pt]
&\qquad\quad-\frac{4517}{54}\zeta_3+\frac{913}{1080}\pi^4
                -\frac{97457}{4536}\pi^2-\frac{1505135}{4536}\Big) \\[2pt]
&+n_l^2\Big(-\frac{541}{1458}-\frac{20}{81}\pi^2-\frac{8}{27}\zeta_3\Big)
 +n_l\Big(-\frac{380051039}{5141880}+\frac{329}{54}\pi^2
                +\frac{2}{27}\pi^4+\frac{35386}{345}\zeta_3\Big) \\[2pt]
&+\frac{132262657083869}{45623901240}-\frac{173}{12}\pi^2
                -\frac{74649354028}{27550665}\zeta_3 \\[2pt]
&+\lM\Big[n_t n_l\Big(-\frac{800}{81}+36S_2\Big)
            +n_t\Big(-612S_2+\frac{1456}{9}\Big)
            +n_l^2\Big(-\frac{100}{81}-\frac{4}{27}\pi^2\Big) \\[2pt]
&\qquad\quad+n_l\Big(\frac{551}{9}+\frac{14}{9}\pi^2+\frac{40}{3}\zeta_3\Big)
            -\frac{45523}{120}+10\pi^2\Big] \\[2pt]
&+\lM^2\Big[-\frac{20}{27}n_l^2+\frac{329}{18}n_l-\frac{173}{4}\Big]
 +\lM^3\Big[-\frac{4}{27}n_l^2+\frac{14}{9}n_l+10\Big]\,.
\end{align*}

In the following, we show that the expansion in $\delta$ yields a
precise result for the Wilson coefficients at the physical point.
For this purpose, we choose $m_W=80.3625$~GeV and $\overline{m}_t(160\;{\rm GeV})=162.518$~GeV~\cite{ParticleDataGroup:2026mpi}.

\begin{figure}[t]
    \centering
    \begin{tabular}{c}
    \includegraphics[width=.8\textwidth]{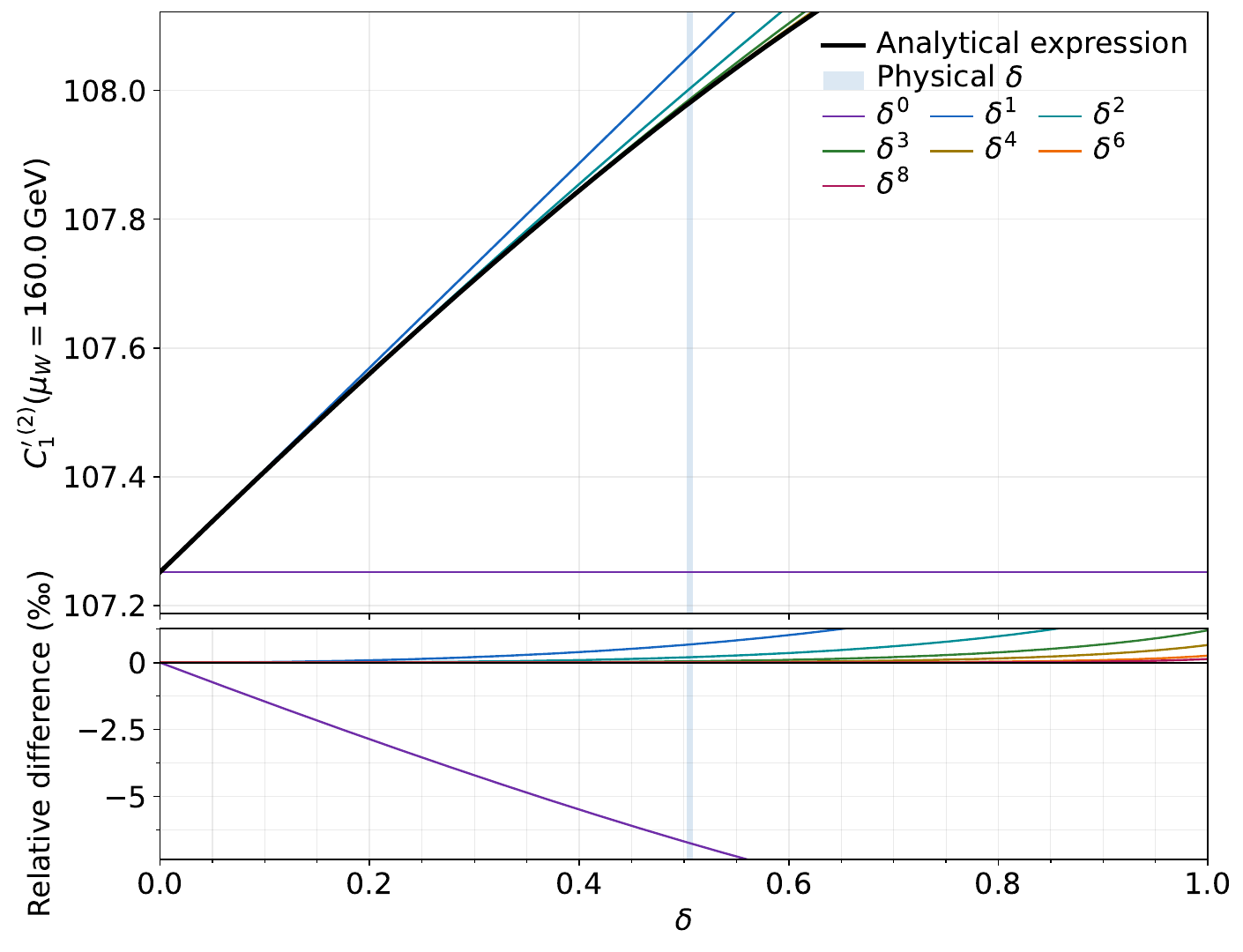} 
    \end{tabular}
    \caption{Two-loop results for $C^\prime_1$ in the traditional basis. The coloured curves in the upper panel include successively higher orders in $\delta$, as indicated in the legend. The exact result is shown as a black line. In the lower panel we show the relative difference with respect to the exact result. The blue vertical lines correspond to the physical value of $\delta^{\rm ph}=0.5055$~\cite{ParticleDataGroup:2026mpi}. }
    \label{fig::C_2loops}
\end{figure}

\begin{figure}[t]
    \centering
    \begin{tabular}{c}    
    \includegraphics[width=0.72\textwidth]{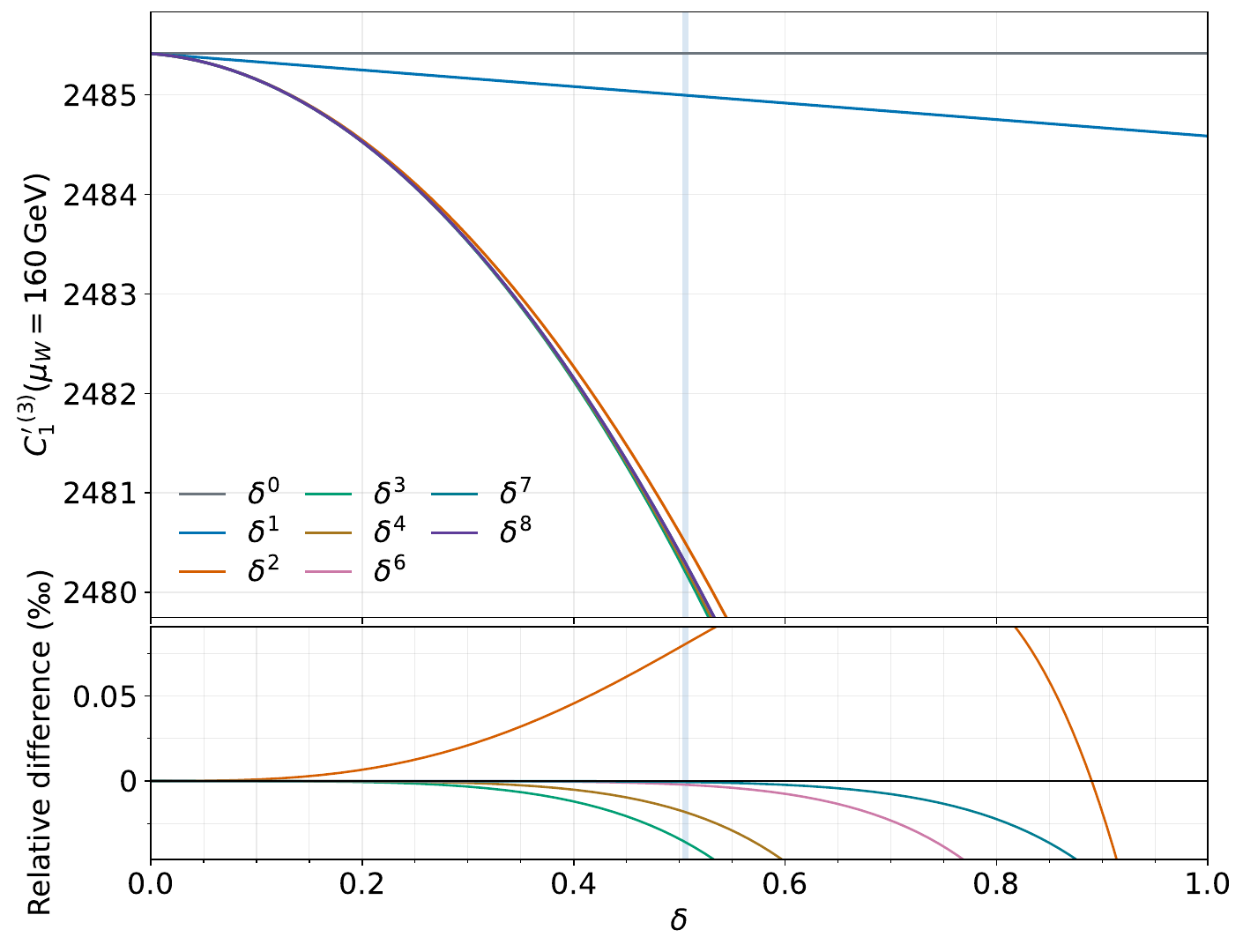}\\[-.5em]
    \includegraphics[width=0.72\textwidth]{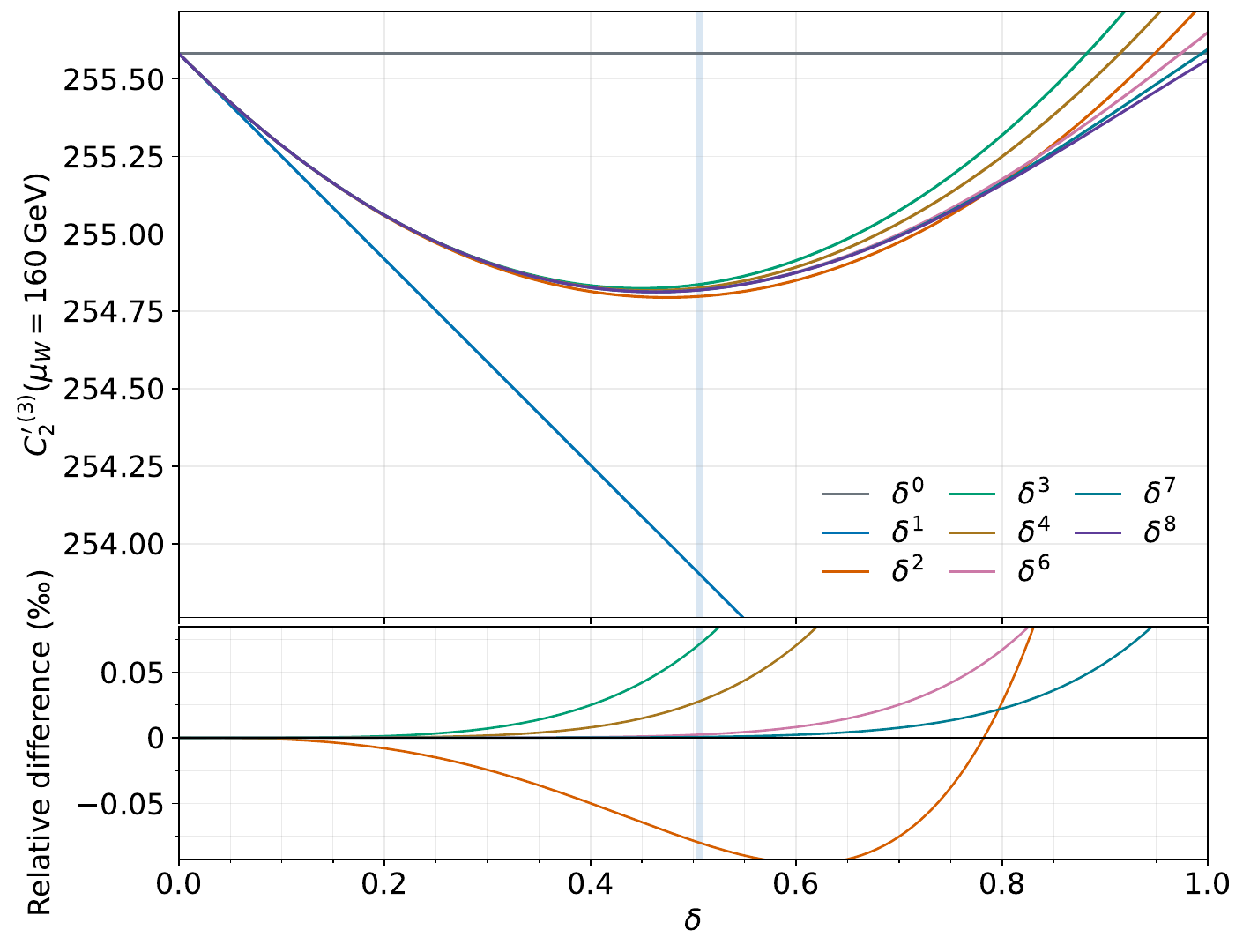}
    \end{tabular}
    \caption{Three-loop results for $C_1^\prime$ and $C_2^\prime$ in the traditional basis. The coloured curves in the upper panel include successively higher orders in $\delta$, as indicated in the legend. In the lower panel we show the relative difference with respect to the best approximation, i.e. up to $\delta^8$. For clarity purposes, we omit the $\delta^0$ and $\delta^1$ curves. The blue vertical lines correspond to the physical value of $\delta^{\rm ph}=0.5055$~\cite{ParticleDataGroup:2026mpi}.}
    \label{fig::C_3loops_trad}
\end{figure}


In Fig.~\ref{fig::C_2loops} we compare the expanded two-loop results
for $C_1^\prime$ in the traditional basis (coloured lines) to the exact
results (black lines). In the lower panel the relative difference to
the exact result is shown. One observes that the curve which
corresponds to $m_W=m_t$ shows a deviation of about $-0.6\%$ at the
physical point. After including more expansion terms in $\delta$, the
deviation decreases; once terms up to $\delta^8$ are included, the exact result is approximated with a precision of $10^{-5}$\%. Similar results are obtained for $C_2^{\prime(2)}$ and for the Wilson coefficients in the CMM basis.

Figure~\ref{fig::C_3loops_trad} shows the corresponding results for the three-loop results $C_1^{\prime (3)}$
and $C_2^{\prime (3)}$.
We again
observe a rapid convergence at the physical point when including
higher
order $\delta$ terms. In the lower panels we show the relative
deviation with respect to 
the best available approximation.
We observe that for physical values of $m_W$ and $m_t$
the approximations including expansion terms up to $\delta^2$ already show a deviation below $0.1\%$ with respect to the best approximations obtained including terms up to $\delta^8$. This deviation goes below $0.001\%$ when terms up to $\delta^7$ are included, which is a measure of the accuracy of our approximation.  Analogous results are obtained in the CMM basis.  We refrain from showing them explicitly.

\subsection{\label{subs::RGE}RGE solution at N$^3$LO}

The Wilson coefficients evolve, starting from their initial conditions at the electroweak scale $C_i(\mu_W)$ down to an arbitrary low scale $\mu$, according to their renormalisation group equation (RGE). In a mass-independent renormalisation scheme, such as the $\overline{\rm MS}$ scheme, it is given by
\begin{equation}
    \mu\frac{d}{d\mu}\Vec{C}(\mu) = \gamma^{T}\Vec{C}(\mu),\label{eq:rge}
\end{equation}
where $\gamma$ denotes the anomalous dimension matrix (ADM) corresponding to the operator vector $\Vec{Q}=(Q_1,Q_2)^T$. The ADM can be written as an expansion in powers of the strong coupling constant as
\begin{equation}
    \gamma=\as\gamma^{(0)}+\left(\as\right)^2\gamma^{(1)}+\left(\as\right)^3\gamma^{(2)}+\left(\as\right)^4\gamma^{(3)}+\mathcal{O}\left(\alpha_s^5\right).
\end{equation}
The first three terms are known in the literature both in the CMM~\cite{Gambino:2003zm} and the traditional basis~\cite{Egner:2024azu}. Recently, in Ref.~\cite{Brod:2026yxw} the four-loop anomalous dimension $\gamma^{(3)}$ has been computed in the diagonal basis of \eq{eq::qp-qm-basis} in which
the off-diagonal entries for $\gamma$ vanish. The authors
of Ref.~\cite{Brod:2026yxw} present a basis transformation at N$^3$LO and determine the anomalous dimension in the CMM basis. In this work, we make use of this
transformation
and extend the considerations of Ref.~\cite{Brod:2026yxw} to the basis transformation from the diagonal to the traditional basis introduced above, see also Section~\ref{subs::Change_Of_Basis}.

We write the general solution of Eq.~\eqref{eq:rge} in the form
\begin{equation}
    \Vec{C}(\mu)=\mathcal{U}(\mu,\mu_W)\Vec{C}(\mu_W)\,,
\end{equation}
with the evolution kernel
\begin{equation}
    \mathcal{U}(\mu,\mu_W)=K(\mu)\mathcal{U}^{(0)}(\mu,\mu_W)K^{-1}(\mu_W)\,.
    \label{eq::Uhat}
\end{equation}
In this equation, $\mathcal{U}^{(0)}$
contains the contribution from
the leading order (LO) term $\gamma^{(0)}$, while higher-order contributions are encoded in the operator $K$.
Up to N$^3$LO, we have
\begin{align}
    \mathcal{U}^{(0)}(\mu,\mu_W)&=\exp \left[\frac{\gamma^{(0)\;T}}{2\beta_0} \ln{\frac{\alpha_s(\mu_W)}{\alpha_s(\mu)}}\right],\nonumber\\
    K(\mu)&=1+\frac{\alpha_s(\mu)}{4\pi} J^{(1)}+\left(\frac{\alpha_s(\mu)}{4\pi}\right)^2 J^{(2)}+\left(\frac{\alpha_s(\mu)}{4\pi}\right)^3 J^{(3)},\nonumber\\
    K^{-1}(\mu_W)&=1-\frac{\alpha_s(\mu_W)}{4\pi} J^{(1)}+\left(\frac{\alpha_s(\mu_W)}{4\pi}\right)^2\left[\left(J^{(1)}\right)^2-J^{(2)}\right]\nonumber\\
    &+\left(\frac{\alpha_s(\mu_W)}{4\pi}\right)^3\left[-\left(J^{(1)}\right)^3+\{J^{(2)},J^{(1)}\}-J^{(3)}\right]\,,\label{eq::u0-k-kinv}
\end{align}
where the $J^{(i)}$ satisfy
\begin{align}
&J^{(1)}
+\frac{1}{2\beta_0}
 \bigl[\gamma^{(0)\;T},J^{(1)}\bigr]
&=&\,\,\,\,\frac{\beta_1}{2\beta_0^2}\,\gamma^{(0)\;T}
-\frac{\gamma^{(1)\;T}}{2\beta_0}\,,\nonumber\\
&2J^{(2)}
+\frac{1}{2\beta_0}
 \bigl[\gamma^{(0)\;T},J^{(2)}\bigr]
&=&\,\,\,\,\frac{\beta_2}{2\beta_0^2}\,\gamma^{(0)\;T}
-\frac{\gamma^{(2)\;T}}{2\beta_0}
-\frac{\gamma^{(1)\;T}J^{(1)}}{2\beta_0}\nonumber\\
&&&
+\frac{\beta_1}{\beta_0}
 \left(
 \frac{J^{(1)}\gamma^{(0)\;T}}{2\beta_0}
 -J^{(1)}
 \right)\,,\nonumber\\
&3J^{(3)}
+\frac{1}{2\beta_0}
 \bigl[\gamma^{(0)\;T},J^{(3)}\bigr]
&=&\,\,\,\,\frac{\beta_3}{2\beta_0^2}\,\gamma^{(0)\;T}
-\frac{\gamma^{(3)\;T}}{2\beta_0}
-\frac{
 \gamma^{(2)\;T}J^{(1)}
 +\gamma^{(1)\;T}J^{(2)}
}{2\beta_0}\nonumber\\
&&&+\frac{\beta_2}{\beta_0}
 \left(
 \frac{J^{(1)}\gamma^{(0)\;T}}{2\beta_0}
 -J^{(1)}
 \right)
+\frac{\beta_1}{\beta_0}
 \left(
 \frac{J^{(2)}\gamma^{(0)\;T}}{2\beta_0}
 -2J^{(2)}
 \right)\,.\label{eq:J3}
\end{align}
$\beta_i$ are the coefficients of the QCD $\beta$ function which is defined through
\begin{equation}
    \label{eq::qcd-beta-function}
    \beta(\alpha_s)=\mu\frac{d}{d\mu}\frac{\alpha_s}{4\pi}=-2\left(\frac{\alpha_s}{4\pi}\right)^2\sum_{n=0}\beta_n \left(\frac{\alpha_s}{4\pi}\right)^n,
\end{equation}
with 
\begin{align}
\beta_0 &= 11 - \frac{2}{3} n_l, \nonumber\\
\beta_1 &= 102 - \frac{38}{3} n_l, \nonumber\\
\beta_2 &= \frac{2857}{2}
           - \frac{5033}{18} n_l
           + \frac{325}{54} n_l^2, \nonumber\\
\beta_3 &= \frac{149753}{6} + 3564                  \zeta_3
           - \left(\frac{1078361}{162}
            + \frac{6508}{27} \zeta_3\right) n_l \nonumber\\
        &\quad + \left(\frac{50065}{162}
                      + \frac{6472}{81} \zeta_3\right) n_l^2
           + \frac{1093}{729} n_l^3\,.\label{eq::qcd-betas}
\end{align}
The expressions in Eqs.~\eqref{eq:J3} follow 
after inserting the ansatz given in
Eq.~\eqref{eq::u0-k-kinv} into the
differential equation
\begin{equation}
    \label{eq:RGE-K}
    \beta(\alpha_s(\mu))\left(\frac{\rm d}{{\rm d}\alpha_s} K(\mu)-\frac{K(\mu)\gamma^{(0)\;T}}{2\beta_0\alpha_s(\mu)}\right)=\gamma^T  K(\mu)\,,
\end{equation}
which is obtained by requiring that
$\mathcal{U}(\mu,\mu_W)$ in Eq.~(\ref{eq::Uhat}) fulfills $\mu\frac{d}{d\mu} \mathcal{U}(\mu,\mu_W) = \gamma^T \mathcal{U}(\mu,\mu_W)$.


For illustration purposes, we explicitly provide the evolution kernel at leading order and numerical results for the matrices $J^{(1)}$, $J^{(2)}$ and $J^{(3)}$ in both the CMM and the traditional basis. The complete analytic expressions for the 
$J^{(i)}$ are made available in computer-readable form in the ancillary files to this work~\cite{progdata}.

In the CMM basis we find
for $\mathcal{U}^{(0)}$
\begin{equation}\label{eq::U0-explicit_CMM}
 \mathcal{U}^{(0)}(\mu,\mu_W)=
 \left(
\begin{array}{cc}
 \frac{2\eta ^{-4/\beta_0}}{3}+\frac{\eta ^{2/\beta_0}}{3} & -\eta ^{-4/\beta_0}+\eta ^{2/\beta_0} \\
 -\frac{2\eta ^{-4/\beta_0}}{9}+\frac{2\eta ^{2/\beta_0}}{9} & \frac{\eta ^{-4/\beta_0}}{3}+\frac{2\eta ^{2/\beta_0}}{3} \\
\end{array}
\right),
\end{equation}
where 
$\eta=\alpha_s(\mu_W)/\alpha_s(\mu)$
and the $J^{(i)}$ are given by 
\begin{equation}\label{eq::J1-explicit_CMM}
 J^{(1)}=
 \left(
\begin{array}{cc}
\frac{3339-30\;n_l+32\;n_l^2}{6(33-2\;n_l)^2}
&\quad
\frac{19035-2514\;n_l+40\;n_l^2}{2(33-2\;n_l)^2}
\\[6pt]
\frac{19035-2514\;n_l+40\;n_l^2}{9(33-2\;n_l)^2}
&\quad
\frac{14}{33-2\;n_l}
\end{array}
\right),
\end{equation}

\begin{align}
J^{(2)}_{11}
&=
\frac{1}{(33-2\;n_l)^4}
\Big(
12120762.4200
-3579054.4699\;n_l
\nonumber\\
&\quad
+266015.1506\;n_l^2
+6861.6498\;n_l^3
-1124.6751\;n_l^4
+26.6667\;n_l^5
\Big),\nonumber
\\[6pt]
J^{(2)}_{12}
&=
\frac{1}{(33-2\;n_l)^4}
\Big(
54072042.4803
-7295685.9522\;n_l
\nonumber\\
&\quad
+204966.8733\;n_l^2
-11627.6428\;n_l^3
+1431.3587\;n_l^4
-40.0000\;n_l^5
\Big),\nonumber
\\[6pt]
J^{(2)}_{21}
&=
\frac{1}{(33-2\;n_l)^4}
\Big(
5106304.4401
+128858.4551\;n_l
\nonumber\\
&\quad
-104967.8059\;n_l^2
+2528.0794\;n_l^3
+264.7464\;n_l^4
-8.8889\;n_l^5
\Big),\nonumber
\\[6pt]
J^{(2)}_{22}
&=
\frac{1}{(33-2\;n_l)^4}
\Big(
3434601.3300
-615499.2873\;n_l
\nonumber\\
&\quad
+1895.4417\;n_l^2
+3981.7689\;n_l^3
-107.5556\;n_l^4
\Big).\label{eq::J2-explicit_CMM}
\end{align}

\begin{align}
J^{(3)}_{11}
&=
\frac{1}{(33-2\;n_l)^6}
\Big(
-407450685690.8569
+158056534302.3256\;n_l
\nonumber\\
&\quad
-26407773037.2220\;n_l^2
+2328504198.1622\;n_l^3
-108329650.8171\;n_l^4
\nonumber\\
&\quad
+2459472.2599\;n_l^5
-33699.1643\;n_l^6
+1123.8312\;n_l^7
-25.0459\;n_l^8
\Big),
\nonumber\\[6pt]
J^{(3)}_{12}
&=
\frac{1}{(33-2\;n_l)^6}
\Big(
584554485494.5280
-284284501948.7257\;n_l
\nonumber\\
&\quad
+57223813596.5695\;n_l^2
-5859164095.2721\;n_l^3
+300782605.2336\;n_l^4
\nonumber\\
&\quad
-5600786.8452\;n_l^5
-99158.5159\;n_l^6
+ 4703.6743\;n_l^7
-31.5289\;n_l^8
\Big),
\nonumber\\[6pt]
J^{(3)}_{21}
&=
\frac{1}{(33-2\;n_l)^6}
\Big(
101437240130.5423
-60435876362.7647\;n_l
\nonumber\\
&\quad
+13720904998.8378\;n_l^2
-1515996090.4689\;n_l^3
+83474371.1923\;n_l^4
\nonumber\\
&\quad
-1851856.2045\;n_l^5
-12526.4440\;n_l^6
+1011.6197\;n_l^7
-7.0064\;n_l^8
\Big),
\nonumber\\[6pt]
J^{(3)}_{22}
&=
\frac{1}{(33-2\;n_l)^6}
\Big(
161899952974.4492
-68104774135.3616\;n_l
\nonumber\\
&\quad
+12277770059.0756\;n_l^2
-1283758797.5913\;n_l^3
+84392445.4892\;n_l^4
\nonumber\\
&\quad
-3316538.3736\;n_l^5
+67162.4702\;n_l^6
-498.5679\;n_l^7
\Big).\label{eq::J3-explicit_CMM}
\end{align}

In the traditional basis our results 
are given by
\begin{equation}\label{eq::U0-Trad-explicit}
 \mathcal{U}^{(0)}(\mu,\mu_W)=
 \left(
\begin{array}{cc}
 \frac{\eta ^{-4/\beta_0}}{2}+\frac{\eta ^{2/\beta_0}}{2} & \frac{\eta ^{2/\beta_0}}{2}-\frac{\eta ^{-4/\beta_0}}{2} \\
 \frac{\eta ^{2/\beta_0}}{2}-\frac{\eta ^{-4/\beta_0}}{2} & \frac{\eta ^{-4/\beta_0}}{2}+\frac{\eta ^{2/\beta_0}}{2} \\
\end{array}
\right),
\end{equation}
and
\begin{equation}\label{eq::J1-Trad-explicit_CMM}
J^{(1)}=
\left(
\begin{array}{cc}
\frac{-8\;n_l^2+1122\;n_l-4779}{12(2\;n_l-33)^2} & \quad\frac{24\;n_l^2-4374\;n_l+30969}{12(2\;n_l-33)^2}\\[6pt]
\frac{24\;n_l^2-4374\;n_l+30969}{12(2\;n_l-33)^2} & \quad\frac{-8\;n_l^2+1122\;n_l-4779}{12(2\;n_l-33)^2}
\end{array}
\right),
\end{equation}

\begin{align}
J^{(2)}_{11}=J^{(2)}_{22}
&=
\frac{1}{(33-2\;n_l)^4}
\Big(
-80106941.7196
+18976946.1671\;n_l
\nonumber\\
&\qquad
-1730108.9126\;n_l^2
+76394.3238\;n_l^3
-1515.1550\;n_l^4
+9.6296\;n_l^5
\Big),\nonumber
\\[6pt]
J^{(2)}_{12}=J^{(2)}_{21}
&=
\frac{1}{(33-2\;n_l)^4}
\Big(
-10506567.2164
+4827364.0891\;n_l
\nonumber\\
&\qquad
-551888.4329\;n_l^2
+11122.9612\;n_l^3
+859.2736\;n_l^4
-28.8889\;n_l^5
\Big),\label{eq::J2-Trad-explicit_CMM}
\end{align}

\begin{align}
J^{(3)}_{11}=J^{(3)}_{22}
&=
\frac{1}{(33-2\;n_l)^6}
\Big(
274604530448.5221
-163282370308.8928 \;n_l
\nonumber\\
&\quad
+37720464724.5208 \;n_l^2
-4672322613.3171\;n_l^3
+342946304.4550\;n_l^4
\nonumber\\
&\quad
-14894036.8643\;n_l^5
+350241.7290\;n_l^6
-3346.2279\;n_l^7
-2.6464\;n_l^8
\Big),\nonumber
\\[6pt]
J^{(3)}_{12}=J^{(3)}_{21}
&=
\frac{1}{(33-2\;n_l)^6}
\Big(
573831212253.6836
- 253112495904.7551\;n_l
\nonumber\\
&\quad
+ 48429618979.6443\;n_l^2
- 4970387249.5212\;n_l^3
+280421932.0813\;n_l^4
\nonumber\\
&\quad
- 8068500.1770\;n_l^5
+89707.8777\;n_l^6
-94.0461\;n_l^7
+7.9392\;n_l^8
\Big).\label{eq::J3-Trad-explicit_CMM}
\end{align}

\subsection{\label{subs::Change_Of_Basis}Change of basis and $\gamma^{(3)}$ in the traditional basis}

As stated above, the four-loop contribution to the anomalous dimension $\gamma^{(3)}$ for the current-current operators has been derived recently~\cite{Brod:2026yxw}. This calculation has been carried out in the 
diagonal basis defined in \eq{eq::qp-qm-basis}.
The complete basis of effective operators, including the evanescent operators, is detailed in 
Refs.~\cite{Buras:1989xd,Ciuchini:1993vr}, \cite{Buras:2005gr} and \cite{Brod:2026yxw} at NLO, NNLO and N$^3$LO, respectively.

Following the notation of Refs.~\cite{Brod:2010mj,Buras:2006gb,Gorbahn:2003zz,Gambino:2003zm,Gorbahn:2004my,Egner:2024azu} we define the basis rotation from the diagonal basis to a generic basis with physical operators $\Tilde{Q}=(\Tilde{Q}_1,\Tilde{Q}_2)^{\rm T}$ and evanescent operators $\Tilde{E}=(\Tilde{E}^{(1)}_1,\Tilde{E}^{(1)}_2,\Tilde{E}^{(2)}_1,\Tilde{E}^{(2)}_2,\Tilde{E}^{(3)}_1,\Tilde{E}^{(3)}_2,\Tilde{E}^{(4)}_1,\Tilde{E}^{(4)}_2)^{\rm T}$ as
\begin{eqnarray}
    \label{eq::basis transformation}
    \left(\begin{array}{c}
      \Tilde{Q}\\
       \Tilde{E} 
    \end{array}\right)
    =
    A\;B
    \left(
    \begin{array}{c}
         Q\\
         E
    \end{array}
    \right),
\end{eqnarray}
where
\begin{eqnarray}
\label{eq::A-B-definition}
    A=\left(
    \begin{array}{cc}
      R_{2\times2}   & 0 \\
       0  & M_{8\times8}
    \end{array}
    \right),\qquad B=
    \left(
    \begin{array}{cc}
       \mathds{1}_{2\times2}  & 0 \\
        \epsilon U_{8\times2}+\epsilon^2 V_{8\times2}+\epsilon^3 W_{8\times2} & \qquad\mathds{1}_{8\times8}
    \end{array}
    \right).    
\end{eqnarray}
From Eq.~\eqref{eq::basis transformation}
one obtains the relation between the renormalisation constants in the two bases
which is given by
\begin{eqnarray}
    \label{eq::transformation-Z-matrix}
    \tilde{Z}=(AB)Z(B^{-1} A^{-1})\,.
\end{eqnarray}
The presence of the matrices $U$, $V$ and $W$ introduces finite terms in the entries of the renormalisation matrix in the transformed basis corresponding to a finite mixing among physical operators. As a consequence of this, the obtained $\tilde{Z}$ matrix cannot be interpreted as a proper $\overline{\rm MS}$ quantity, which is rather obtained by an additional finite renormalisation 
\begin{eqnarray}
    \label{eq::finite-renormalisation-Z-matrix}
    \tilde{Z}_{\overline{\rm MS}}=\left(\mathds{1}+\frac{\alpha_s}{4\pi}\tilde r_{1}+\left(\frac{\alpha_s}{4\pi}\right)^2 \tilde r_2 + \left(\frac{\alpha_s}{4\pi}\right)^3 \tilde r_3\right)^{-1}\tilde{Z},
\end{eqnarray}
where the finite scheme-changing matrices are given by
\begin{align}
    &\tilde{r}_1 =\tilde{Z}_{QQ}^{(1,0)}= -R\;Z^{(1,1)}_{QE}U R^{-1}\,,\nonumber\\
    &\tilde{r}_2 = \tilde{Z}_{QQ}^{(2,0)}= -R\left(Z^{(2,1)}_{QE} U + Z^{(2,2)}_{QE} V - Z^{(1,1)}_{QE} V Z^{(1,1)}_{QQ}\right)R^{-1}\,,\nonumber\\
    &\tilde{r}_3=\tilde{Z}_{QQ}^{(3,0)}=-R\left(Z^{(3,1)}_{QE}U+ Z^{(3,2)}_{QE}V + Z^{(3,3)}_{QE}W - Z^{(2,1)}_{QE}V Z^{(1,1)}_{QQ}-Z^{(2,2)}_{QE}W Z^{(1,1)}_{QQ}\right.\nonumber\\
    &\qquad\qquad+ Z^{(1,1)}_{QE} V Z^{(2,2)}_{QE}U - Z^{(1,1)}_{QE} W Z^{(2,2)}_{QQ} - Z^{(1,1)}_{QE} V Z^{(2,1)}_{QQ}\nonumber\\
    &\left.\qquad\qquad+ Z^{(1,1)}_{QE} V Z^{(1,1)}_{QE} Z^{(1,0)}_{EQ}- Z^{(1,1)}_{QE} V Z^{(1,1)}_{QE} Z^{(1,1)}_{EE} U +Z^{(1,1)}_{QE} W Z^{(1,1)}_{QQ} Z^{(1,1)}_{QQ}\right)R^{-1}\,.\nonumber\\
    \label{eq::r3}
\end{align}
Here we use Eq.~\eqref{eq::Zij} and
\begin{eqnarray}
Z_{ij}=\delta_{ij}+\sum_{n=0}^{\infty}\sum_{m=0}^k\left(\frac{\alpha_s}{4\pi}\right)^n\frac{1}{\epsilon^m}Z_{ij}^{(n,m)}.
\end{eqnarray}
As can be understood from Eqs.~\eqref{eq::transformation-Z-matrix} and \eqref{eq::finite-renormalisation-Z-matrix}, this finite renormalisation affects all the entries corresponding to the mixing of a physical operator into either a physical or an evanescent operator, i.e. the submatrices $Z_{QQ}$ and $Z_{QE}$.\footnote{It should be stressed, however, that the expression in Eq.~\eqref{eq::finite-renormalisation-Z-matrix} correctly reproduces the physical 2$\times$2 block of the renormalisation matrix $\tilde{Z}_{\overline{\rm MS}}$ only. To obtain the full matrix, one needs to account for an additional finite renormalisation involving the mixing among evanescent operators, i.e. $\tilde{Z}_{EE}^{(n,0)}$.}

The matrices in Eq.~\eqref{eq::r3} define the transformation of the anomalous dimension between the two basis, which takes the form~\cite{Brod:2026yxw}
\begin{align}\label{eq::adm-transforation}
\tilde{\gamma}^{(0)} &= R\gamma^{(0)}R^{-1} \,, \nonumber \\
\tilde{\gamma}^{(1)} &= R\gamma^{(1)}R^{-1}
                - \left[ \tilde{Z}_{QQ}^{(1,0)},\tilde{\gamma}^{(0)} \right]
                - 2 \beta_0 \tilde{Z}_{QQ}^{(1,0)} \,, \nonumber\\
\begin{split}
\tilde{\gamma}^{(2)} &= R\gamma^{(2)}R^{-1}
                - \left[ \tilde{Z}_{QQ}^{(2,0)},\tilde{\gamma}^{(0)} \right]
                - \left[ \tilde{Z}_{QQ}^{(1,0)},\tilde{\gamma}^{(1)} \right]
                + \left[ \tilde{Z}_{QQ}^{(1,0)},\tilde{\gamma}^{(0)} \right] \tilde{Z}_{QQ}^{(1,0)} \nonumber\\
&\quad          - 4 \beta_0 \tilde{Z}_{QQ}^{(2,0)}
                - 2 \beta_1 \tilde{Z}_{QQ}^{(1,0)}
                + 2 \beta_0 \left( \tilde{Z}_{QQ}^{(1,0)} \right)^2 \,,
\end{split}\\
\tilde{\gamma}^{(3)} &= R\gamma^{(3)}R^{-1}
                - \left[ \tilde{Z}_{QQ}^{(3,0)},\tilde{\gamma}^{(0)} \right]
                - \left[ \tilde{Z}_{QQ}^{(2,0)},\tilde{\gamma}^{(1)} \right]
                - \left[ \tilde{Z}_{QQ}^{(1,0)},\tilde{\gamma}^{(2)} \right]\nonumber \\
&\quad          + \left[ \tilde{Z}_{QQ}^{(2,0)},\tilde{\gamma}^{(0)} \right] \tilde{Z}_{QQ}^{(1,0)}
                + \left[ \tilde{Z}_{QQ}^{(1,0)},\tilde{\gamma}^{(1)} \right] \tilde{Z}_{QQ}^{(1,0)} \nonumber\\
&\quad          + \left[ \tilde{Z}_{QQ}^{(1,0)},\tilde{\gamma}^{(0)} \right]
                  \bigg[ \tilde{Z}_{QQ}^{(2,0)} - \Big(\tilde{Z}_{QQ}^{(1,0)}\Big)^2 \bigg]
                - 6 \beta_0 \tilde{Z}_{QQ}^{(3,0)}
                - 4 \beta_1 \tilde{Z}_{QQ}^{(2,0)}
                - 2 \beta_2 \tilde{Z}_{QQ}^{(1,0)} \nonumber\\
&\quad          + 4 \beta_0 \tilde{Z}_{QQ}^{(2,0)} \tilde{Z}_{QQ}^{(1,0)}
                + 2 \beta_0 \tilde{Z}_{QQ}^{(1,0)} \tilde{Z}_{QQ}^{(2,0)}
                - 2 \beta_0 \left( \tilde{Z}_{QQ}^{(1,0)} \right)^3
                + 2 \beta_1 \left( \tilde{Z}_{QQ}^{(1,0)} \right)^2 \,.
\end{align}

So far, all the transformation rules introduced are completely generic. To obtain the anomalous dimension in a particular basis, we need to specify the matrices in Eq.~\eqref{eq::basis transformation}. For instance, the operators in the CMM basis are obtained upon choosing
\begin{eqnarray}
    &R=\left(
    \begin{array}{cc}
    \frac{1}{3} & -\frac{2}{3} \\
    1 & 1
    \end{array}
    \right), \qquad 
    M=\left(
    \begin{array}{cccccccc}
    1 & 0 & 0 & 0 & 0 & 0 & 0 & 0 \\
    0 & 1 & 0 & 0 & 0 & 0 & 0 & 0 \\
    -20 & 0 & 1 & 0 & 0 & 0 & 0 & 0 \\
    0 & -20 & 0 & 1 & 0 & 0 & 0 & 0 \\
    -336 & 0 & 0 & 0 & 1 & 0 & 0 & 0 \\
    0 & -336 & 0 & 0 & 0 & 1 & 0 & 0 \\
    0 & 0 & 0 & 0 & 0 & 0 & 1 & 0 \\
    0 & 0 & 0 & 0 & 0 & 0 & 0 & 1
    \end{array}
\right),\nonumber\\[1cm]
&U=
\left(
\begin{array}{cc}
-\frac{4}{3} & \frac{8}{3} \\
-4 & -4 \\
-\frac{224}{3} & \frac{448}{3} \\
-224 & -224 \\
-\frac{404096}{135}-\frac{5888\;n_l}{45} & \frac{808192}{135}+\frac{11776\; n_l}{45} \\
-\frac{42112}{9}+\frac{4352\; n_l}{3} & -\frac{42112}{9}+\frac{4352 \;n_l}{3} \\
0 & 0 \\
0 & 0
\end{array}
\right),\nonumber\\
[1cm]
&V=\left(
\begin{array}{cc}
-\frac{4}{3} & \frac{8}{3} \\
-4 & -4 \\
-\frac{1904}{25} & \frac{3808}{25} \\
-\frac{10032}{25} & -\frac{10032}{25} \\
\frac{2692488832}{26175}+\frac{12305408\; n_l}{3141} &
-\frac{5384977664}{26175}-\frac{24610816\; n_l}{3141} \\
\frac{5106291712}{8725}+\frac{132105472\; n_l}{5235} &
\frac{5106291712}{8725}+\frac{132105472\; n_l}{5235} \\
0 & 0 \\
0 & 0
\end{array}
\right),\label{eq::explicit-rotation-matrix-CMM}
\end{eqnarray}
while the $W$ matrix is not needed, as in both bases the fourth-generation evanescent operators contain no $\mathcal{O}(\epsilon)$ terms.
Using Eq.~\eqref{eq::explicit-rotation-matrix-CMM}, we can reproduce the result
for the anomalous dimension up to four loops in the CMM basis given in Ref.~\cite{Brod:2026yxw}.

A novel result of this work is the derivation of the four-loop anomalous dimension $\gamma^{\prime\;(3)}$ in the traditional basis from the one given in~\cite{Brod:2026yxw}. 
Following Ref.~\cite{Egner:2024azu}, we perform this rotation with the definition of the evanescent operators given in Eq.~\eqref{eq:ev-db1} with generic coefficients ${\cal B}_3$, ${\cal B}_4$ and ${\cal C}_i$ with $i=1,\ldots,6$.
We then require that the transformed matrix is symmetric and that $\gamma^{\prime \;(3)}_{11}=\gamma^{\prime\;(3)}_{22}$. As shown in~\cite{Buras:1989xd}, satisfying this condition can restore Fierz symmetry in perturbation theory, order by order. 

The general basis transformation is described by the set of matrices
\begin{eqnarray}
    &R=\left(
    \begin{array}{cc}
1 & -1 \\
1 & 1
\end{array}
    \right),\qquad M=\left(
    \begin{array}{cccccccc}
2 & \frac{1}{3} & 0 & 0 & 0 & 0 & 0 & 0 \\
0 & 1 & 0 & 0 & 0 & 0 & 0 & 0 \\
0 & 0 & 2 & \frac{1}{3} & 0 & 0 & 0 & 0 \\
0 & 0 & 0 & 1 & 0 & 0 & 0 & 0 \\
0 & 0 & 0 & 0 & 2 & \frac{1}{3} & 0 & 0 \\
0 & 0 & 0 & 0 & 0 & 1 & 0 & 0 \\
0 & 0 & 0 & 0 & 0 & 0 & 2 & \frac{1}{3} \\
0 & 0 & 0 & 0 & 0 & 0 & 0 & 1
\end{array}
\right),\nonumber\\[1cm]
&U=\left(
\begin{array}{cc}
0 & 0 \\
0 & 0 \\
0 & 0 \\
0 & 0 \\
-\frac{58496}{135}-\frac{5888\;n_l}{45} &
\frac{116992}{135}+\frac{11776\;n_l}{45} \\
\frac{27008}{9}+\frac{4352\;n_l}{3} &
\frac{27008}{9}+\frac{4352\;n_l}{3} \\
-\frac{a}{2}+\frac{b}{6} &
\frac{a}{2}+\frac{b}{6} \\
-b & -b
\end{array}
\right),\nonumber\\[1cm]
&V=\left(
\begin{array}{cc}
0 & 0 \\
0 & 0 \\
-\frac{24832}{575} & -\frac{123136}{575} \\
\frac{344544}{575} & \frac{344544}{575} \\
\frac{2692488832}{26175}+\frac{12305408\;n_l}{3141}-\frac{\mathcal{B}_3}{2}+\frac{\mathcal{B}_4}{6} &
-\frac{5384977664}{26175}-\frac{24610816\;n_l}{3141}+\frac{\mathcal{B}_3}{2}+\frac{\mathcal{B}_4}{6} \\
\frac{5106291712}{8725}+\frac{132105472\;n_l}{5235}-\mathcal{B}_4 &
\frac{5106291712}{8725}+\frac{132105472\;n_l}{5235}-\mathcal{B}_4 \\
-\frac{c}{2}+\frac{d}{6} &
\frac{c}{2}+\frac{d}{6} \\
-d & -d
\end{array}
\right),\nonumber\\[1cm]
&W=\left(
\begin{array}{cc}
-\frac{\mathcal{C}_1}{2}+\frac{\mathcal{C}_2}{6} &
\frac{\mathcal{C}_1}{2}+\frac{\mathcal{C}_2}{6} \\
-\mathcal{C}_2 & -\mathcal{C}_2 \\
-\frac{\mathcal{C}_3}{2}+\frac{\mathcal{C}_4}{6} &
\frac{\mathcal{C}_3}{2}+\frac{\mathcal{C}_4}{6} \\
-\mathcal{C}_4 & -\mathcal{C}_4 \\
-\frac{\mathcal{C}_5}{2}+\frac{\mathcal{C}_6}{6} &
\frac{\mathcal{C}_5}{2}+\frac{\mathcal{C}_6}{6} \\
-\mathcal{C}_6 & -\mathcal{C}_6 \\
-\frac{e}{2}+\frac{f}{6} &
\frac{e}{2}+\frac{f}{6} \\
-f & -f
\end{array}
\right)\,.\label{eq::explicit-rotation-matrix-traditional}
\end{eqnarray}
Here, we have introduced the fourth-generation evanescent operators in the traditional basis as
\begin{align}
E_1^{\prime\;(4)}=&(\bar q_1^i \gamma^{\mu_1\cdots\mu_9} P_L b^j)
(\bar q_3^j \gamma_{\mu_1\cdots\mu_9} P_L q_2^i)
-\left(65536+a\epsilon+c\epsilon^2+e\epsilon^3\right)Q'_1,\nonumber
\\
E_2^{\prime\;(4)}=&
(\bar q_1^i \gamma^{\mu_1\cdots\mu_9} P_L b^i)
(\bar q_3^j \gamma_{\mu_1\cdots\mu_9} P_L q_2^j)
-\left(65536+b\epsilon+d\epsilon^2+f\epsilon^3\right)Q'_2.\label{eq::fourth-gen-ev-trad}
\end{align}
These do not appear in our matching calculation, but are needed to perform the basis transformation consistently. As expected, their precise definition (i.e. the values of the coefficients $a,\ldots,f$) does not affect the rotated anomalous dimension.

After performing the basis transformation with the matrices in Eq.~(\ref{eq::explicit-rotation-matrix-traditional})
we obtain $\gamma^{\prime(3)}$
which depends on the 
coefficients ${\cal B}_i$ and ${\cal C}_i$. 
After imposing $\gamma_{11}=\gamma_{22}$ and $\gamma_{12}=\gamma_{21}$ we obtain the following solution:
\begin{align}
\mathcal{C}_1 &= 0,\nonumber \\
\mathcal{C}_2 &= 0,\nonumber \\
\mathcal{C}_3 &= -\frac{2463072}{2645}+\frac{58752\zeta_3}{115},\nonumber \\
\mathcal{C}_4 &= -\frac{9697632}{2645}+\frac{196992\zeta_3}{115}, \nonumber\\
\mathcal{C}_5 &= \frac{2900607454688}{70407255}
-\frac{19325227008\zeta_3}{1020395}+ \frac{33969}{35492}\mathcal{B}_3 - \frac{6435}{17746}\mathcal{B}_4
,\nonumber \\
\mathcal{C}_6 &= -\frac{8777880062752}{70407255}
+\frac{142502387712\zeta_3}{1020395}-\frac{27675}{17746}\mathcal{B}_3 + \frac{14889}{35492}\mathcal{B}_4
\;.\label{eq::simple-choice-evanescent}
\end{align}
A particular simple choice is ${\cal B}_3 = {\cal B}_4 = 0$ (as was done in Ref.~\cite{Egner:2024azu}) 
for which the coefficients of the four-loop anomalous dimension, $\gamma^{\prime(3)}$,
take the form
\begin{align}
\gamma^{\prime(3)}_{11}=\gamma^{\prime(3)}_{22}=&
-\frac{12788452403456219}{60831868320}
+\frac{2}{27}n_l^3(17-16\zeta_3)
+\frac{30212436813713 \zeta_3}{165303990}
\nonumber\\
&+n_l^2\left(-\frac{372010777}{642735}
+\frac{8\pi^4}{27}
+\frac{105664\zeta_3}{345}\right)
+\frac{104350\zeta_5}{81}\nonumber\\
&+n_l\left(\frac{237848730942059}{11405975310}
-\frac{44\pi^4}{9}
-\frac{412326951644 \zeta_3}{27550665}
-1000\zeta_5\right),
\nonumber\\
\gamma^{\prime(3)}_{12}=\gamma^{\prime(3)}_{21}=&
-\frac{157587525875711}{1067225760}
+\frac{616\pi^4}{5}
+\frac{6940687577\zeta_3}{64446}
-\frac{185290\zeta_5}{9}\nonumber\\
&+\frac{2}{9}n_l^3(-17+16\zeta_3)
+n_l^2\left(-\frac{13549171}{42849}
-\frac{8\pi^4}{9}
+\frac{6208\zeta_3}{23}\right)
\nonumber\\
&
+n_l\left(\frac{851903079949}{66701610}
+\frac{36\pi^4}{5}
-\frac{1315011164\zeta_3}{96669}
+\frac{44920\zeta_5}{9}\right).
\label{eq::explicit-adm-trad}
\end{align}
For completeness, we present in Appendix~\ref{app::gamma}
the anomalous dimension matrices in the diagonal and the CMM bases; computer-readable 
expressions can be downloaded from the website~\cite{progdata}.

A comment is in order concerning the traditional and diagonal bases. In the traditional basis, one can easily diagonalise the anomalous dimension matrix 
by employing \eq{eq::qp-qm-basis} entailing $C_{\pm}^{\rm tb}=C_2^\prime\pm C_1^\prime$ with $C_{1,2}^\prime$ being the coefficients of 
$Q_{1,2}^\prime$ of \eq{eq:q2} and \lq\lq tb\rq\rq\ indicating the such rotated traditional basis. 
Beyond NLO one finds $C_{\pm}^{\rm tb}\neq C_{\pm}$, because the corresponding anomalous dimensions $\gamma_\pm^{\rm tb}$ and $\gamma_\pm$ 
are defined in different schemes. This scheme dependence stems from the feature that the 
evanescent operators in Eq.~\eqref{eq:ev-db1}, rotated into the $(Q_+,Q_-)$ basis, are different from  
the corresponding expression for the diagonal basis in Eq.~(A.2) of Ref.~\cite{Buras:2006gb}. Refs.~\cite{Buras:2006gb,Brod:2010mj,Brod:2026yxw}
define the evanescent operators with the colour structures of the CMM basis, involving $T^a$ matrices in the quark bilinears. Converting e.g.\ $E_{3,4}^q$ of Ref.~\cite{Buras:2006gb} to $E_{1,2}^{\prime (2)}$ leads to expressions in which e.g.\ also $Q_2^\prime$ enters  $E_1^{\prime (2)}$, contrary to our definition in \eq{eq:ev-db1}. This feature impedes the use of Fierz transformations to avoid traces with $\gamma_5$, which was motivating the choice of  \eq{eq:ev-db1} adopted in Refs.~\cite{Egner:2024azu,Moretti:2026waq}. While for both choices the operators $Q_+$ and $Q_-$ do not mix, the definition of  \eq{eq:ev-db1} has the 
advantage that a Fierz transformation simply exchanges the two evanescent operators (up to an irrelevant permutation of the quark flavours). 
This permits choices of the parameters 
${\cal A}_1,\ldots,{\cal C}_6$ as in Ref.~\cite{Egner:2024azu} and \eq{eq::simple-choice-evanescent} with the property that both the bare and renormalised 
matrix elements of $Q_{1,2}$ are equal to those of the operators found from $Q_{1,2}$ via a four-dimensional Fierz transformation 
(\lq\lq Fierz symmetry\rq\rq).  Of course, the scheme dependence from 
$\gamma_{\pm}^{\rm tb}\neq \gamma_{\pm}$ cancels in physical observables.

Next we turn to the results 
for the Wilson coefficients
in the diagonal basis. The NLO result of Ref.~\cite{Buras:1989xd} and 
NNLO result for the initial condition of the Wilson coefficients can be found in Eq.~(25) of Ref.~\cite{Buras:2006gb}.
The anomalous dimensions $\gamma_{\pm}$ corresponding to these orders can be found in Eq.~(29) of this reference.
We can compute the Wilson coefficients in the diagonal basis
up to N$^3$LO by using the Wilson coefficients in the traditional basis and applying the basis transformation~\cite{Egner:2024azu,Brod:2026yxw}
\begin{equation}
    \label{eq::rotation-wilson-coefficient}
    \Vec{C}_\pm = \Vec{C^\prime}\left[\mathds{1}+\frac{\alpha_s}{4\pi}\tilde r_{1}+\left(\frac{\alpha_s}{4\pi}\right)^2 \tilde r_2 + \left(\frac{\alpha_s}{4\pi}\right)^3 \tilde r_3\right]^{-1}R,
\end{equation}
where the matrix $R$ is given in Eq.~\eqref{eq::explicit-rotation-matrix-traditional} and the explicit finite mixing matrices are given in the ancillary files to this work~\cite{progdata}.
Our result reads
\begin{align}
C_+^{(3),0} ={}& - \frac{538626750179}{15265260} + \frac{419}{2}\,\pi^2 - \frac{28}{15}\,\pi^4 - \frac{402296}{729}\,\zeta_3 \nonumber \\[2pt]
&+ n_l \left( - \frac{41864753689}{25442100} - \frac{617}{27}\,\pi^2 - \frac{4}{27}\,\pi^4 + \frac{9628}{243}\,\zeta_3 \right) \nonumber \\[2pt]
&+ n_l^2 \left( \frac{541}{729} + \frac{40}{81}\,\pi^2 + \frac{16}{27}\,\zeta_3 \right) 
+ n_t^2 \left( \frac{7004}{243} - 408\,S_2 + 64\,\zeta_3 \right) \nonumber \\[2pt]
&+ n_t n_l \left( - \frac{10808}{81} - \frac{296}{81}\,\pi^2 + 24\,S_2  + \frac{16}{3}\,T_1^\epsilon - \frac{32}{9}\,\zeta_3 \right) \nonumber \\[2pt]
&+ n_t \left( - \frac{8}{3}\,B_4 - 20\,D_4 + \frac{4}{3}\,D_5  + \frac{248}{9}\,S_2^\epsilon + \frac{152193}{70}\,S_2 - \frac{256}{3}\,T_1^\epsilon \right. \nonumber \\[2pt]
&\qquad\;\;\left. + \frac{9053}{27}\,\zeta_3 - \frac{1597}{540}\,\pi^4 - \frac{657911}{11340}\,\pi^2  - \frac{292529}{11340} \right) \nonumber \\[2pt]
&+ n_t\,\bigl( 44 - \frac{16}{3}\,n_l \bigr)\,E_3 + \lM \Big[ \frac{470453}{300} + 104\,\pi^2 - 336\,\zeta_3  \nonumber \\[2pt]
&\qquad + n_l^2 \left( \frac{200}{81} + \frac{8}{27}\,\pi^2 \right)+ n_l \left( - \frac{1568}{9} - \frac{100}{9}\,\pi^2 - \frac{80}{3}\,\zeta_3 \right) \nonumber \\[2pt]
&\qquad + n_t n_l \left( \frac{1600}{81} - 72\,S_2 \right)  + n_t \left( 1872\,S_2 - \frac{1504}{3} \right) \Big] \nonumber \\[2pt]
&+ \lM^2 \Big[ \frac{1257}{2} - \frac{617}{9}\,n_l + \frac{40}{27}\,n_l^2 \Big] + \lM^3 \Big[ 104 - \frac{100}{9}\,n_l + \frac{8}{27}\,n_l^2 \Big]\,, \label{eq:cpres}
\end{align}

\begin{align}
C_-^{(3),0} ={}& - \frac{291637976911}{76326300} - \frac{715}{3}\,\pi^2 + \frac{28}{15}\,\pi^4 + \frac{426676}{729}\,\zeta_3 \nonumber \\[2pt]
&+ n_l \left( \frac{4309458013}{12721050} + \frac{946}{27}\,\pi^2 + \frac{8}{27}\,\pi^4 + \frac{4840}{243}\,\zeta_3 \right) \nonumber \\[2pt]
&+ n_l^2 \left( - \frac{1082}{729} - \frac{80}{81}\,\pi^2 - \frac{32}{27}\,\zeta_3 \right) \nonumber \\[2pt]
&+ n_t^2 \left( - \frac{14008}{243} + 816\,S_2 - 128\,\zeta_3 \right) \nonumber \\[2pt]
&+ n_t n_l \left( \frac{21616}{81} + \frac{592}{81}\,\pi^2 - 48\,S_2  - \frac{32}{3}\,T_1^\epsilon + \frac{64}{9}\,\zeta_3 \right) \nonumber \\[2pt]
&+ n_t \left( \frac{16}{3}\,B_4 + 40\,D_4 - \frac{8}{3}\,D_5  - \frac{208}{9}\,S_2^\epsilon - \frac{122169}{35}\,S_2 + \frac{368}{3}\,T_1^\epsilon \right. \nonumber \\[2pt]
&\qquad\;\;\left. - \frac{13570}{27}\,\zeta_3 + \frac{251}{54}\,\pi^4 + \frac{85313}{5670}\,\pi^2 - \frac{3616573}{5670} \right) \nonumber \\[2pt]
&+ n_t\,\bigl( - 88 + \frac{32}{3}\,n_l \bigr)\,E_3 + \lM \Big[ - \frac{172469}{75} - 84\,\pi^2 + 336\,\zeta_3 \nonumber \\[2pt]
&\qquad + n_l \left( \frac{890}{3} + \frac{128}{9}\,\pi^2 + \frac{160}{3}\,\zeta_3 \right)  + n_l^2 \left( - \frac{400}{81} - \frac{16}{27}\,\pi^2 \right) \nonumber \\[2pt]
&\qquad + n_t n_l \left( - \frac{3200}{81} + 144\,S_2 \right) + n_t \left( - 3096\,S_2 + \frac{7424}{9} \right) \Big] \nonumber \\[2pt]
&+ \lM^2 \Big[ - 715 + \frac{946}{9}\,n_l - \frac{80}{27}\,n_l^2 \Big] + \lM^3 \Big[ - 84 + \frac{128}{9}\,n_l - \frac{16}{27}\,n_l^2 \Big]\,.\label{eq:cmres}
\end{align}

We performed this rotation while keeping the definition of the evanescent operators in the traditional basis generic, i.e., without using Eq.~\eqref{eq::simple-choice-evanescent}. The scheme dependence enters both the Wilson coefficients $C^\prime_{1,2}$ and the finite renormalisation matrices $\tilde{r}_i$. Its cancellation in the final expressions for $C_\pm$ represents an important check of the transformation. 
Additionally, we performed the transformation from the diagonal basis to the CMM basis, confirming the results obtained from our direct calculation.

\subsection{Scheme and scale independence}

The Wilson coefficients explicitly depend on the matching scale and on the renormalisation scheme, which is determined, in particular, by the definition of the evanescent operators. Yet these dependences are unphysical and must cancel, order by order in perturbation theory.   

As a consistency check of our results, we consider the renormalisation-group-invariant (RGI) quantity 
\begin{equation}
    \label{eq::rgi-wc}
    \Vec{C}^{\rm RGI}= \left[\mathcal{U}^{(0)}(\mu_W)\right]^{-1} K^{-1}(\mu_W)\Vec{C}\;,
\end{equation}
where the LO expression $\left[\mathcal{U}^{(0)}(\mu_W)\right]^{-1}$ is determined from
\begin{equation}
    \mathcal{U}^{(0)}(\mu,\mu_W)=\mathcal{U}^{(0)}(\mu)  \left[\mathcal{U}^{(0)}(\mu_W)\right]^{-1}.
\end{equation}

Keeping the definition of the evanescent operators general, we explicitly verify that the final result is independent of the arbitrary coefficients $\mathcal{C}_1,\ldots,\mathcal{C}_6$ entering their definition; see Eq.~\eqref{eq:ev-db1}. Furthermore, we check that the RGI Wilson coefficients~\eqref{eq::rgi-wc} are independent of the choice of matching scale $\mu_W$ up to terms beyond the perturbative accuracy of our calculation, namely,
\begin{equation*}
    \mu_W\frac{d}{d\mu_W}\Vec{C}^{\rm RGI}=0 + \mathcal{O}\left(\alpha_s^4\right).
\end{equation*}

For the diagonal basis the evolution matrix 
$\mathcal{U}(\mu,\mu_W)$ takes a simple form, because all commutators in 
\eq{eq:J3} vanish, so that the coefficients $J_{\pm}^{(k)}$ governing the evolution of $C_{\pm}$ can be immediately determined from these equations in terms of the anomalous dimensions $\gamma_{\pm}^{(k)}$. Equation~(29) of Ref.~\cite{Buras:2006gb} summarises the previously known LO \cite{Gilman:1979bc} and NLO \cite{Buras:1989xd}
results as well as the NNLO expression $\gamma_{\pm}^{(2)}$ obtained in that reference by a basis transformation from 
Ref.~\cite{Gorbahn:2004my}.
With  $\gamma_{\pm}^{(3)}$ of Eqs.~(24) and~(25) of Ref.~\cite{Brod:2026yxw}, noted in Eqs.~(\ref{eq:gap}) and (\ref{eq:gam}), and $J_{\pm}^{(3)}$ from \eq{eq:J3}
one determines  the evolution factors $\mathcal{U}_{\pm}$ in \eq{eq::Uhat} to N$^3$LO. 
Together with $C_{\pm}^{(3),0}(\mu_W)$ from Eqs.~(\ref{eq:cpres}) and (\ref{eq:cmres}) as well as the lower-order 
initial conditions in Eq.~(25) of Ref.~\cite{Buras:2006gb}
this yields $C_{\pm}(\mu) = \mathcal{U}_{\pm} (\mu,\mu_W) C_{\pm}(\mu_W) $ at any scale $\mu$ in 
five-flavour QCD.

For $C_{\pm}^{\rm tb}$ the corresponding anomalous dimensions $\gamma_{\pm}^{\rm tb}$ are simply found by applying the four-dimensional transformation 
described by $R$ in \eq{eq::explicit-rotation-matrix-traditional}, which simultaneously diagonalises $\gamma^{\prime (k)}$ to all orders $k=0,\ldots, 3$.

\subsection{Numerical results} \label{subsec::Numresults}

In this Subsection we present numerical results for the Wilson
coefficients $C_1$ and $C_2$ at the low scale for various values of
$\mu$. Our input parameters are~\cite{ParticleDataGroup:2026mpi}
\begin{eqnarray}
  m_Z &=& 91.1879~\mbox{GeV}\,,\nonumber \\
  m_W &=& 80.3625~\mbox{GeV}\,,\nonumber \\
  m_t &=& 172.1~\mbox{GeV}\,, \nonumber \\
  \alpha_s^{(5)}(m_Z) &=& 0.1180\,,
\end{eqnarray}
where $m_t$ is the top quark pole mass. Using the four-loop
relation to the $\overline{\rm MS}$ top quark mass
as implemented in \texttt{RunDec}~\cite{Herren:2017osy} we obtain
for the $\overline{\rm MS}$ top quark mass
$\overline{m}_t(160~\mbox{GeV})=162.518$~GeV.
For the high scale we choose $\mu_W=160$~GeV
which is close to $2 m_W$ and $\overline{m}_t(\overline{m}_t)$.
Our results for $C_1(\mu)$ and $C_2(\mu)$ 
can be found in Tabs.~\ref{tab::C1C2_trad},~\ref{tab::C1C2_CMM} and~\ref{tab::C1C2_diag}
for the traditional, CMM and diagonal basis, respectively.

\begin{table}[t]
\centering
{
   \begin{tabular}{|c|c|c|c|c|c|c|}
   \hline 
    \multicolumn{2}{|c|}{$\mu~\text{(GeV)}$} 
    & 2.5 & 4.2 & 4.5 & 4.8 & 9 \\
    \hline
    \multirow{3}{*}{$C^\prime_1 (\mu)$} 
    & LO & $-0.4019$ & $-0.3154$ & $-0.3054$ & $-0.2963$ & $-0.2187$ \\
    & NLO & $-0.2689$ & $-0.1955$ & $-0.1870$ & $-0.1791$ & $-0.1119$ \\
    & NNLO & $-0.2447$ & $-0.1781$ & $-0.1702$ & $-0.1629$ & $-0.0992$ \\
    & N$^3$LO & $-0.2419$ & $-0.1760$ & $-0.1681$ & $-0.1608$ & $-0.0975$ \\
 \hline
    \multirow{3}{*}{$C^\prime_2 (\mu)$} 
    & LO & $1.1936$ & $1.1434$ & $1.1378$ & $1.1328$ & $1.0921$ \\
    & NLO & $1.1207$ & $1.0819$ & $1.0776$ & $1.0737$ & $1.0422$ \\
    & NNLO & $1.0801$ & $1.0541$ & $1.0510$ & $1.0482$ & $1.0244$ \\
    & N$^3$LO & $1.0798$ & $1.0540$ & $1.0510$ & $1.0482$ & $1.0245$ \\
 \hline
\end{tabular} 
}
\caption{\label{tab::C1C2_trad}
  Numerical results for $C^\prime_1(\mu)$ and $C^\prime_2(\mu)$ in the traditional
  basis for different choices of $\mu$.
  }
\end{table}

\begin{table}[t]
\centering
{
   \begin{tabular}{|c|c|c|c|c|c|c|}
   \hline 
    \multicolumn{2}{|c|}{$\mu~\text{(GeV)}$} 
    & 2.5 & 4.2 & 4.5 & 4.8 & 9 \\
    \hline
    \multirow{3}{*}{$C_1 (\mu)$} 
    & LO & $-0.8038$ & $-0.6308$ & $-0.6108$ & $-0.5926$ & $-0.4375$ \\
    & NLO & $-0.4763$ & $-0.3357$ & $-0.3193$ & $-0.3043$ & $-0.1751$ \\
    & NNLO & $-0.4199$ & $-0.2907$ & $-0.2754$ & $-0.2614$ & $-0.1396$ \\
    & N$^3$LO & $-0.4114$ & $-0.2843$ & $-0.2691$ & $-0.2553$ & $-0.1344$ \\
 \hline
 \multirow{3}{*}{$C_2 (\mu)$} 
    & LO & $1.0596$ & $1.0382$ & $1.0360$ & $1.0340$ & $1.0192$ \\
    & NLO & $1.0159$ & $1.0067$ & $1.0058$ & $1.0050$ & $0.9993$ \\
    & NNLO & $1.0175$ & $1.0092$ & $1.0084$ & $1.0077$ & $1.0024$ \\
    & N$^3$LO & $1.0199$ & $1.0110$ & $1.0101$ & $1.0093$ & $1.0037$ \\
 \hline
\end{tabular} 
}
\caption{\label{tab::C1C2_CMM}
  Numerical results for $C_1(\mu)$ and $C_2(\mu)$ in the CMM basis
  scheme for different choices of $\mu$.  
  }
\end{table} 

\begin{table}[t]
\centering
{
   \begin{tabular}{|c|c|c|c|c|c|c|}
   \hline 
    \multicolumn{2}{|c|}{$\mu~\text{(GeV)}$} 
    & 2.5 & 4.2 & 4.5 & 4.8 & 9 \\
    \hline
    \multirow{3}{*}{$C_+ (\mu)$} 
    & LO & $0.7917$ & $0.8280$ & $0.8324$ & $0.8365$ & $0.8734$ \\
    & NLO & $0.8518$ & $0.8864$ & $0.8906$ & $0.8946$ & $0.9303$ \\
    & NNLO & $0.8558$ & $0.8911$ & $0.8955$ & $0.8995$ & $0.9358$ \\
    & N$^3$LO & $0.5253$ & $0.6853$ & $0.7010$ & $0.7148$ & $0.8191$ \\
 \hline
 \multirow{3}{*}{$C_- (\mu)$} 
    & LO & $1.5955$ & $1.4587$ & $1.4432$ & $1.4291$ & $1.3109$ \\
    & NLO & $1.3896$ & $1.2774$ & $1.2646$ & $1.2529$ & $1.1541$ \\
    & NNLO & $1.3406$ & $1.2424$ & $1.2308$ & $1.2203$ & $1.1297$ \\
    & N$^3$LO & $1.3252$ & $1.2334$ & $1.2224$ & $1.2123$ & $1.1246$ \\
 \hline
\end{tabular} 
}
\caption{\label{tab::C1C2_diag}
  Numerical results for $C_+(\mu)$ and $C_-(\mu)$ in the diagonal basis
  scheme for different choices of $\mu$. 
  }
\end{table} 

For the traditional basis as well as the CMM basis, we observe small N$^3$LO corrections that typically alter the NNLO result by about 1\%. This also applies to $C_{-}$ in the diagonal basis. In the case of $C_{+}$, however, the N$^3$LO corrections are significantly larger, amounting to as much as approximately 40\% of the NNLO result at $\mu=2.5$~GeV. This might indicate a poorer convergence of the perturbation series for this operator basis, in which case the larger N$^3$LO corrections will tend to cancel with similarly large 
N$^3$LO corrections in physical observables.

\section{\label{sec::concl}Conclusions}

In this work, we perform a calculation that determines the
current-current Hamiltonian up to N$^3$LO. This corresponds to
calculating the three-loop corrections to the Wilson coefficients
$C_1(\mu_W)$ and $C_2(\mu_W)$ of the associated four-quark operators. The
calculation can be reduced to vacuum integrals that depend on the
masses of the top quark and the $W$ boson. It is advantageous to employ
an expansion in terms of the mass difference, which exhibits rapid
convergence at the physical point. In fact, by using nine terms in the
expansion, we estimate our approximation of the exact result for the N$^3$LO correction to be at the level of one $10^{-3}\%$ or better.

We perform the calculation of $C_1(\mu_W)$ and $C_2(\mu_W)$ in the traditional and
the CMM operator bases and obtain the results in the diagonal basis by means of a basis transformation. For the renormalisation group
evolution down to the low scale, which is of the order of the
bottom-quark mass, we employ the recently calculated four-loop
anomalous dimension, determine the evolution matrix $\mathcal{U}(\mu,\mu_W)$ to N$^3$LO,
and perform transformations into the other two operator
bases considered in this work. All relevant formulas are provided in a
machine-readable format within the supplementary files accompanying
this paper. We present exemplary results for $C_1$ and $C_2$ at the
low scale for various choices of $\mu$. In this work, we restrict our
analysis to the $\Delta B=1$ case. Application to $D$ and $K$ mesons
is straightforward, but the calculation of the Wilson coefficients for 
$n_l \leq 4$ involves matching corrections not provided in this paper.

\section*{Acknowledgements}  

This research was supported by the Deutsche Forschungsgemeinschaft (DFG,
German Research Foundation) under grant 396021762 --- TRR 257 ``Particle
Physics Phenomenology after the Higgs Discovery''. 
We thank Manuel Egner and Matteo Fael for useful discussions.

\begin{appendix} 

\section{\label{app::C1_C2_CMM}Three-loop results for $C_1$ and $C_2$ in the CMM basis}

The analytic results for the
$\delta$-correction terms (see Eq.~(\ref{eq::C_delta})) to the 
Wilson coefficients in the CMM basis are given by:
\begin{align}
C_1^{(3),1} ={}&
  n_t^2 \Bigl( \frac{11056}{27} - 6288\,S_2 + 1024\,\zeta_3 \Bigr) \nonumber\\[2pt]
& + n_t n_l \Bigl( -\frac{9568}{9} - \frac{272}{9}\,\pi^2 + 192\,S_2 + \frac{128}{3}\,T_1^\epsilon -
   \frac{256}{9}\,\zeta_3 \Bigr) \nonumber\\[2pt]
& + n_t \Bigl( -\frac{128}{3}\,B_4 - 96\,D_4 + \frac{64}{3}\,D_5 + \frac{1184}{9}\,S_2^\epsilon +
   \frac{333714}{35}\,S_2 \nonumber\\[2pt]
& \qquad - \frac{1624}{3}\,T_1^\epsilon + \frac{5800}{3}\,\zeta_3 - \frac{1711}{135}\,\pi^4 -
   \frac{174383}{945}\,\pi^2 + \frac{873461}{315} \Bigr) \nonumber\\[2pt]
& + n_t\,\bigl( 344 - \frac{128}{3}\,n_l \bigr)\,E_3 \nonumber\\[2pt]
& + \lM \Bigl[ n_t n_l\Bigl( \frac{1312}{9} - 576\,S_2 \Bigr) + n_t\Bigl( 13248\,S_2 -
   \frac{10208}{3} \Bigr) \Bigr]\,,
\end{align}
\begin{align}
C_1^{(3),2} ={}&
  n_t^2 \Bigl( \frac{34520}{27} - 19880\,S_2 + \frac{9728}{3}\,\zeta_3 \Bigr) \nonumber\\[2pt]
& + n_t n_l \Bigl( -\frac{52688}{27} - \frac{488}{9}\,\pi^2 + 352\,S_2 + \frac{704}{9}\,T_1^\epsilon
   - \frac{1408}{27}\,\zeta_3 \Bigr) \nonumber\\[2pt]
& + n_t \Bigl( -\frac{320}{3}\,B_4 - 144\,D_4 + \frac{160}{3}\,D_5 + \frac{688}{3}\,S_2^\epsilon +
   \frac{339513}{35}\,S_2 \nonumber\\[2pt]
& \qquad - \frac{3068}{3}\,T_1^\epsilon + 4060\,\zeta_3 - \frac{1633}{90}\,\pi^4 -
   \frac{497227}{1890}\,\pi^2 + \frac{4744849}{630} \Bigr) \nonumber\\[2pt]
& + n_t\,\bigl( \frac{2036}{3} - \frac{704}{9}\,n_l \bigr)\,E_3 \nonumber\\[2pt]
& + \lM \Bigl[ n_t n_l\Bigl( \frac{2480}{9} - 1056\,S_2 \Bigr) + n_t\Bigl( 25056\,S_2 -
   \frac{19600}{3} \Bigr) \Bigr]\,,
\end{align}
\begin{align}
C_1^{(3),3} ={}&
  n_t^2 \Bigl( \frac{257392}{81} - 49488\,S_2 + \frac{72704}{9}\,\zeta_3 \Bigr) \nonumber\\[2pt]
& + n_t n_l \Bigl( -\frac{9568}{3} - \frac{2416}{27}\,\pi^2 + 576\,S_2 + 128\,T_1^\epsilon -
   \frac{256}{3}\,\zeta_3 \Bigr) \nonumber\\[2pt]
& + n_t \Bigl( -\frac{640}{3}\,B_4 - 192\,D_4 + \frac{320}{3}\,D_5 + \frac{29216}{81}\,S_2^\epsilon
   + \frac{71434}{21}\,S_2 \nonumber\\[2pt]
& \qquad - \frac{45112}{27}\,T_1^\epsilon + \frac{1802744}{243}\,\zeta_3 - \frac{5543}{243}\,\pi^4 -
   \frac{208577}{567}\,\pi^2 + \frac{8511565}{567} \Bigr) \nonumber\\[2pt]
& + n_t\,\bigl( \frac{10168}{9} - 128\,n_l \bigr)\,E_3 \nonumber\\[2pt]
& + \lM \Bigl[ n_t n_l\Bigl( \frac{12160}{27} - 1728\,S_2 \Bigr) + n_t\Bigl( 41024\,S_2 - 10688
   \Bigr) \Bigr]\,,
\end{align}
\begin{align}
C_1^{(3),4} ={}&
  n_t^2 \Bigl( \frac{550964}{81} - \frac{954652}{9}\,S_2 + \frac{51968}{3}\,\zeta_3 \Bigr) \nonumber\\[2pt]
& + n_t n_l \Bigl( -\frac{1146904}{243} - \frac{10684}{81}\,\pi^2 + \frac{7664}{9}\,S_2 +
   \frac{15328}{81}\,T_1^\epsilon - \frac{30656}{243}\,\zeta_3 \Bigr) \nonumber\\[2pt]
& + n_t \Bigl( -\frac{1120}{3}\,B_4 - 240\,D_4 + \frac{560}{3}\,D_5 +
   \frac{124040}{243}\,S_2^\epsilon - \frac{500377}{42}\,S_2 \nonumber\\[2pt]
& \qquad - \frac{199822}{81}\,T_1^\epsilon + \frac{8870990}{729}\,\zeta_3 -
   \frac{74471}{2916}\,\pi^4 - \frac{3034961}{6804}\,\pi^2 + \frac{175442893}{6804} \Bigr) \nonumber\\[2pt]
& + n_t\,\bigl( \frac{45934}{27} - \frac{15328}{81}\,n_l \bigr)\,E_3 \nonumber\\[2pt]
& + \lM \Bigl[ n_t n_l\Bigl( \frac{17968}{27} - \frac{7664}{3}\,S_2 \Bigr) + n_t\Bigl(
   \frac{182992}{3}\,S_2 - \frac{428960}{27} \Bigr) \Bigr]\,,
\end{align}
\begin{align}
C_1^{(3),5} ={}&
  n_t^2 \Bigl( \frac{15951664}{1215} - \frac{27648848}{135}\,S_2 + \frac{100352}{3}\,\zeta_3 \Bigr) \nonumber\\[2pt]
& + n_t n_l \Bigl( -\frac{23934608}{3645} - \frac{223376}{1215}\,\pi^2 + \frac{32000}{27}\,S_2 +
   \frac{64000}{243}\,T_1^\epsilon - \frac{128000}{729}\,\zeta_3 \Bigr) \nonumber\\[2pt]
& + n_t \Bigl( -\frac{1792}{3}\,B_4 - 288\,D_4 + \frac{896}{3}\,D_5 +
   \frac{825824}{1215}\,S_2^\epsilon - \frac{1740998}{45}\,S_2 \nonumber\\[2pt]
& \qquad - \frac{460664}{135}\,T_1^\epsilon + \frac{67748248}{3645}\,\zeta_3 -
   \frac{470893}{18225}\,\pi^4 - \frac{122017}{243}\,\pi^2 + \frac{5419301}{135} \Bigr) \nonumber\\[2pt]
& + n_t\,\bigl( \frac{193816}{81} - \frac{64000}{243}\,n_l \bigr)\,E_3 \nonumber\\[2pt]
& + \lM \Bigl[ n_t n_l\Bigl( \frac{375056}{405} - \frac{32000}{9}\,S_2 \Bigr) + n_t\Bigl(
   \frac{254720}{3}\,S_2 - \frac{2985296}{135} \Bigr) \Bigr]\,,
\end{align}
\begin{align}
C_1^{(3),6} ={}&
  n_t^2 \Bigl( \frac{85424744}{3645} - \frac{148105768}{405}\,S_2 + \frac{179200}{3}\,\zeta_3 \Bigr) \nonumber\\[2pt]
& + n_t n_l \Bigl( -\frac{95280856}{10935} - \frac{888328}{3645}\,\pi^2 + \frac{127360}{81}\,S_2 +
   \frac{254720}{729}\,T_1^\epsilon - \frac{509440}{2187}\,\zeta_3 \Bigr) \nonumber\\[2pt]
& + n_t \Bigl( -896\,B_4 - 336\,D_4 + 448\,D_5 + \frac{9408592}{10935}\,S_2^\epsilon \nonumber\\[2pt]
& \qquad - \frac{31911421}{405}\,S_2 - \frac{16384172}{3645}\,T_1^\epsilon +
   \frac{880765268}{32805}\,\zeta_3 \nonumber\\[2pt]
& \qquad - \frac{7498543}{328050}\,\pi^4 - \frac{11169359}{21870}\,\pi^2 + \frac{255484667}{4374}
   \Bigr) \nonumber\\[2pt]
& + n_t\,\bigl( \frac{144196}{45} - \frac{254720}{729}\,n_l \bigr)\,E_3 \nonumber\\[2pt]
& + \lM \Bigl[ n_t n_l\Bigl( \frac{1492648}{1215} - \frac{127360}{27}\,S_2 \Bigr) + n_t\Bigl(
   \frac{1015936}{9}\,S_2 - \frac{2381288}{81} \Bigr) \Bigr]\,,
\end{align}
\begin{align}
C_1^{(3),7} ={}&
  n_t^2 \Bigl( \frac{1004477536}{25515} - \frac{1741673744}{2835}\,S_2 + 100352\,\zeta_3 \Bigr) \nonumber\\[2pt]
& + n_t n_l \Bigl( -\frac{855210368}{76545} - \frac{7978256}{25515}\,\pi^2 + \frac{163328}{81}\,S_2
   + \frac{326656}{729}\,T_1^\epsilon - \frac{653312}{2187}\,\zeta_3 \Bigr) \nonumber\\[2pt]
& + n_t \Bigl( -1280\,B_4 - 384\,D_4 + 640\,D_5 + \frac{48270176}{45927}\,S_2^\epsilon \nonumber\\[2pt]
& \qquad - \frac{1144966498}{8505}\,S_2 - \frac{437272184}{76545}\,T_1^\epsilon +
   \frac{25619727176}{688905}\,\zeta_3 \nonumber\\[2pt]
& \qquad - \frac{11024449}{688905}\,\pi^4 - \frac{21429797}{45927}\,\pi^2 +
   \frac{18581685329}{229635} \Bigr) \nonumber\\[2pt]
& + n_t\,\bigl( \frac{35177416}{8505} - \frac{326656}{729}\,n_l \bigr)\,E_3 \nonumber\\[2pt]
& + \lM \Bigl[ n_t n_l\Bigl( \frac{13399088}{8505} - \frac{163328}{27}\,S_2 \Bigr) + n_t\Bigl(
   \frac{3908608}{27}\,S_2 - \frac{320651152}{8505} \Bigr) \Bigr]\,,
\end{align}
\begin{align}
C_1^{(3),8} ={}&
  n_t^2 \Bigl( \frac{963895088}{15309} - \frac{8357163722}{8505}\,S_2 + 160512\,\zeta_3 \Bigr) \nonumber\\[2pt]
& + n_t n_l \Bigl( -\frac{3199935092}{229635} - \frac{29840474}{76545}\,\pi^2 \nonumber\\[2pt]
& \qquad + \frac{611072}{243}\,S_2 + \frac{1222144}{2187}\,T_1^\epsilon -
   \frac{2444288}{6561}\,\zeta_3 \Bigr) \nonumber\\[2pt]
& + n_t \Bigl( -1760\,B_4 - 432\,D_4 + 880\,D_5 + \frac{57184052}{45927}\,S_2^\epsilon \nonumber\\[2pt]
& \qquad - \frac{471114005}{2268}\,S_2 - \frac{540062177}{76545}\,T_1^\epsilon +
   \frac{34297996463}{688905}\,\zeta_3 \nonumber\\[2pt]
& \qquad - \frac{4944139}{1102248}\,\pi^4 - \frac{642649463}{1837080}\,\pi^2 +
   \frac{198196308703}{1837080} \Bigr) \nonumber\\[2pt]
& + n_t\,\bigl( \frac{132367349}{25515} - \frac{1222144}{2187}\,n_l \bigr)\,E_3 \nonumber\\[2pt]
& + \lM \Bigl[ n_t n_l\Bigl( \frac{1432306}{729} - \frac{611072}{81}\,S_2 \Bigr) + n_t\Bigl(
   \frac{4879552}{27}\,S_2 - \frac{400303606}{8505} \Bigr) \Bigr]\,,
\end{align}
\begin{align}
C_2^{(3),1} ={}& n_t \Bigl[ \frac{256}{9}\,S_2^\epsilon + \frac{38928}{35}\,S_2
    - \frac{128}{3}\,T_1^\epsilon + \frac{448}{3}\,\zeta_3 \nonumber\\[2pt]
&\enspace  - \frac{152}{135}\,\pi^4 - \frac{84856}{945}\,\pi^2 - \frac{695624}{945}
    + \lM \bigl( 576\,S_2 - \tfrac{1312}{9} \bigr) \Bigr]\,,
\end{align}
\begin{align}
C_2^{(3),2} ={}& n_t \Bigl[ \frac{1408}{27}\,S_2^\epsilon + \frac{80488}{35}\,S_2
    - \frac{704}{9}\,T_1^\epsilon + \frac{2464}{9}\,\zeta_3 \nonumber\\[2pt]
&\enspace  - \frac{836}{405}\,\pi^4 - \frac{155516}{945}\,\pi^2 - \frac{443468}{315}
    + \lM \bigl( 1056\,S_2 - \tfrac{2480}{9} \bigr) \Bigr]\,,
\end{align}
\begin{align}
C_2^{(3),3} ={}& n_t \Bigl[ \frac{256}{3}\,S_2^\epsilon + \frac{403504}{105}\,S_2
    - 128\,T_1^\epsilon + 448\,\zeta_3 \nonumber\\[2pt]
&\enspace  - \frac{152}{45}\,\pi^4 - \frac{254536}{945}\,\pi^2 - \frac{6579752}{2835}
    + \lM \bigl( 1728\,S_2 - \tfrac{12160}{27} \bigr) \Bigr]\,,
\end{align}
\begin{align}
C_2^{(3),4} ={}& n_t \Bigl[ \frac{30656}{243}\,S_2^\epsilon + \frac{603604}{105}\,S_2
    - \frac{15328}{81}\,T_1^\epsilon + \frac{53648}{81}\,\zeta_3 \nonumber\\[2pt]
&\enspace  - \frac{18202}{3645}\,\pi^4 - \frac{3386494}{8505}\,\pi^2 - \frac{29329906}{8505}
    + \lM \bigl( \tfrac{7664}{3}\,S_2 - \tfrac{17968}{27} \bigr) \Bigr]\,,
\end{align}
\begin{align}
C_2^{(3),5} ={}& n_t \Bigl[ \frac{128000}{729}\,S_2^\epsilon + \frac{362656}{45}\,S_2
    - \frac{64000}{243}\,T_1^\epsilon + \frac{224000}{243}\,\zeta_3 \nonumber\\[2pt]
&\enspace  - \frac{15200}{2187}\,\pi^4 - \frac{404000}{729}\,\pi^2 - \frac{17549872}{3645}
    + \lM \bigl( \tfrac{32000}{9}\,S_2 - \tfrac{375056}{405} \bigr) \Bigr]\,,
\end{align}
\begin{align}
C_2^{(3),6} ={}& n_t \Bigl[ \frac{509440}{2187}\,S_2^\epsilon + \frac{4347184}{405}\,S_2
    - \frac{254720}{729}\,T_1^\epsilon + \frac{891520}{729}\,\zeta_3 \nonumber\\[2pt]
&\enspace  - \frac{60496}{6561}\,\pi^4 - \frac{1607920}{2187}\,\pi^2 - \frac{69969656}{10935}
    + \lM \bigl( \tfrac{127360}{27}\,S_2 - \tfrac{1492648}{1215} \bigr) \Bigr]\,,
\end{align}
\begin{align}
C_2^{(3),7} ={}& n_t \Bigl[ \frac{653312}{2187}\,S_2^\epsilon + \frac{117440224}{8505}\,S_2
    - \frac{326656}{729}\,T_1^\epsilon + \frac{1143296}{729}\,\zeta_3 \nonumber\\[2pt]
&\enspace  - \frac{387904}{32805}\,\pi^4 - \frac{2062016}{2187}\,\pi^2 - \frac{209659312}{25515}
    + \lM \bigl( \tfrac{163328}{27}\,S_2 - \tfrac{13399088}{8505} \bigr) \Bigr]\,,
\end{align}
\begin{align}
C_2^{(3),8} ={}& n_t \Bigl[ \frac{2444288}{6561}\,S_2^\epsilon + \frac{440182444}{25515}\,S_2
    - \frac{1222144}{2187}\,T_1^\epsilon + \frac{4277504}{2187}\,\zeta_3 \nonumber\\[2pt]
&\enspace  - \frac{1451296}{98415}\,\pi^4 - \frac{7714784}{6561}\,\pi^2 - \frac{785039974}{76545}
    + \lM \bigl( \tfrac{611072}{81}\,S_2 - \tfrac{1432306}{729} \bigr) \Bigr]\,,
\end{align}

\section{\label{app::C1_C2_trad}Three-loop results for $C_1$ and $C_2$ in the traditional basis}

The analytic results for the
$\delta$-correction terms (see Eq.~(\ref{eq::C_delta})) to the 
Wilson coefficients in the traditional basis are given by:
\begin{align}
C_1^{\prime(3),1} ={}&
  n_t^2 \Bigl( \frac{5528}{27} - 3144\,S_2 + 512\,\zeta_3 \Bigr) \nonumber\\[2pt]
& + n_t n_l \Bigl( -\frac{4784}{9} - \frac{136}{9}\,\pi^2 + 96\,S_2 + \frac{64}{3}\,T_1^\epsilon -
   \frac{128}{9}\,\zeta_3 \Bigr) \nonumber\\[2pt]
& + n_t \Bigl( -\frac{64}{3}\,B_4 - 48\,D_4 + \frac{32}{3}\,D_5 + \frac{592}{9}\,S_2^\epsilon +
   \frac{154257}{35}\,S_2 \nonumber\\[2pt]
& \qquad - \frac{812}{3}\,T_1^\epsilon + \frac{2900}{3}\,\zeta_3 - \frac{1711}{270}\,\pi^4 -
   \frac{174383}{1890}\,\pi^2 + \frac{103429}{70} \Bigr) \nonumber\\[2pt]
& + n_t\,\bigl( 172 - \frac{64}{3}\,n_l \bigr)\,E_3 \nonumber\\[2pt]
& + \lM \Bigl[ n_t n_l\Bigl( \frac{656}{9} - 288\,S_2 \Bigr) + n_t\Bigl( 6624\,S_2 - \frac{5104}{3}
   \Bigr) \Bigr]\,,
\end{align}
\begin{align}
C_1^{\prime(3),2} ={}&
  n_t^2 \Bigl( \frac{17260}{27} - 9940\,S_2 + \frac{4864}{3}\,\zeta_3 \Bigr) \nonumber\\[2pt]
& + n_t n_l \Bigl( -\frac{26344}{27} - \frac{244}{9}\,\pi^2 + 176\,S_2 + \frac{352}{9}\,T_1^\epsilon
   - \frac{704}{27}\,\zeta_3 \Bigr) \nonumber\\[2pt]
& + n_t \Bigl( -\frac{160}{3}\,B_4 - 72\,D_4 + \frac{80}{3}\,D_5 + \frac{344}{3}\,S_2^\epsilon +
   \frac{293313}{70}\,S_2 \nonumber\\[2pt]
& \qquad - \frac{1534}{3}\,T_1^\epsilon + 2030\,\zeta_3 - \frac{1633}{180}\,\pi^4 -
   \frac{497227}{3780}\,\pi^2 + \frac{4961849}{1260} \Bigr) \nonumber\\[2pt]
& + n_t\,\bigl( \frac{1018}{3} - \frac{352}{9}\,n_l \bigr)\,E_3 \nonumber\\[2pt]
& + \lM \Bigl[ n_t n_l\Bigl( \frac{1240}{9} - 528\,S_2 \Bigr) + n_t\Bigl( 12528\,S_2 -
   \frac{9800}{3} \Bigr) \Bigr]\,,
\end{align}
\begin{align}
C_1^{\prime(3),3} ={}&
  n_t^2 \Bigl( \frac{128696}{81} - 24744\,S_2 + \frac{36352}{9}\,\zeta_3 \Bigr) \nonumber\\[2pt]
& + n_t n_l \Bigl( -\frac{4784}{3} - \frac{1208}{27}\,\pi^2 + 288\,S_2 + 64\,T_1^\epsilon -
   \frac{128}{3}\,\zeta_3 \Bigr) \nonumber\\[2pt]
& + n_t \Bigl( -\frac{320}{3}\,B_4 - 96\,D_4 + \frac{160}{3}\,D_5 + \frac{14608}{81}\,S_2^\epsilon +
   \frac{13037}{21}\,S_2 \nonumber\\[2pt]
& \qquad - \frac{22556}{27}\,T_1^\epsilon + \frac{901372}{243}\,\zeta_3 - \frac{5543}{486}\,\pi^4 -
   \frac{208577}{1134}\,\pi^2 + \frac{8830765}{1134} \Bigr) \nonumber\\[2pt]
& + n_t\,\bigl( \frac{5084}{9} - 64\,n_l \bigr)\,E_3 \nonumber\\[2pt]
& + \lM \Bigl[ n_t n_l\Bigl( \frac{6080}{27} - 864\,S_2 \Bigr) + n_t\Bigl( 20512\,S_2 - 5344 \Bigr)
   \Bigr]\,,
\end{align}
\begin{align}
C_1^{\prime(3),4} ={}&
  n_t^2 \Bigl( \frac{275482}{81} - \frac{477326}{9}\,S_2 + \frac{25984}{3}\,\zeta_3 \Bigr) \nonumber\\[2pt]
& + n_t n_l \Bigl( -\frac{573452}{243} - \frac{5342}{81}\,\pi^2 + \frac{3832}{9}\,S_2 +
   \frac{7664}{81}\,T_1^\epsilon - \frac{15328}{243}\,\zeta_3 \Bigr) \nonumber\\[2pt]
& + n_t \Bigl( -\frac{560}{3}\,B_4 - 120\,D_4 + \frac{280}{3}\,D_5 + \frac{62020}{243}\,S_2^\epsilon
   - \frac{211499}{28}\,S_2 \nonumber\\[2pt]
& \qquad - \frac{99911}{81}\,T_1^\epsilon + \frac{4435495}{729}\,\zeta_3 - \frac{74471}{5832}\,\pi^4
   - \frac{3034961}{13608}\,\pi^2 + \frac{181102813}{13608} \Bigr) \nonumber\\[2pt]
& + n_t\,\bigl( \frac{22967}{27} - \frac{7664}{81}\,n_l \bigr)\,E_3 \nonumber\\[2pt]
& + \lM \Bigl[ n_t n_l\Bigl( \frac{8984}{27} - \frac{3832}{3}\,S_2 \Bigr) + n_t\Bigl(
   \frac{91496}{3}\,S_2 - \frac{214480}{27} \Bigr) \Bigr]\,,
\end{align}
\begin{align}
C_1^{\prime(3),5} ={}&
  n_t^2 \Bigl( \frac{7975832}{1215} - \frac{13824424}{135}\,S_2 + \frac{50176}{3}\,\zeta_3 \Bigr) \nonumber\\[2pt]
& + n_t n_l \Bigl( -\frac{11967304}{3645} - \frac{111688}{1215}\,\pi^2 + \frac{16000}{27}\,S_2 +
   \frac{32000}{243}\,T_1^\epsilon - \frac{64000}{729}\,\zeta_3 \Bigr) \nonumber\\[2pt]
& + n_t \Bigl( -\frac{896}{3}\,B_4 - 144\,D_4 + \frac{448}{3}\,D_5 +
   \frac{412912}{1215}\,S_2^\epsilon - \frac{970499}{45}\,S_2 \nonumber\\[2pt]
& \qquad - \frac{230332}{135}\,T_1^\epsilon + \frac{33874124}{3645}\,\zeta_3 -
   \frac{470893}{36450}\,\pi^4 - \frac{122017}{486}\,\pi^2 + \frac{16726723}{810} \Bigr) \nonumber\\[2pt]
& + n_t\,\bigl( \frac{96908}{81} - \frac{32000}{243}\,n_l \bigr)\,E_3 \nonumber\\[2pt]
& + \lM \Bigl[ n_t n_l\Bigl( \frac{187528}{405} - \frac{16000}{9}\,S_2 \Bigr) + n_t\Bigl(
   \frac{127360}{3}\,S_2 - \frac{1492648}{135} \Bigr) \Bigr]\,,
\end{align}
\begin{align}
C_1^{\prime(3),6} ={}&
  n_t^2 \Bigl( \frac{42712372}{3645} - \frac{74052884}{405}\,S_2 + \frac{89600}{3}\,\zeta_3 \Bigr) \nonumber\\[2pt]
& + n_t n_l \Bigl( -\frac{47640428}{10935} - \frac{444164}{3645}\,\pi^2 + \frac{63680}{81}\,S_2 +
   \frac{127360}{729}\,T_1^\epsilon - \frac{254720}{2187}\,\zeta_3 \Bigr) \nonumber\\[2pt]
& + n_t \Bigl( -448\,B_4 - 168\,D_4 + 224\,D_5 + \frac{4704296}{10935}\,S_2^\epsilon \nonumber\\[2pt]
& \qquad - \frac{34299421}{810}\,S_2 - \frac{8192086}{3645}\,T_1^\epsilon +
   \frac{440382634}{32805}\,\zeta_3 \nonumber\\[2pt]
& \qquad - \frac{7498543}{656100}\,\pi^4 - \frac{11169359}{43740}\,\pi^2 + \frac{262201583}{8748}
   \Bigr) \nonumber\\[2pt]
& + n_t\,\bigl( \frac{72098}{45} - \frac{127360}{729}\,n_l \bigr)\,E_3 \nonumber\\[2pt]
& + \lM \Bigl[ n_t n_l\Bigl( \frac{746324}{1215} - \frac{63680}{27}\,S_2 \Bigr) + n_t\Bigl(
   \frac{507968}{9}\,S_2 - \frac{1190644}{81} \Bigr) \Bigr]\,,
\end{align}
\begin{align}
C_1^{\prime(3),7} ={}&
  n_t^2 \Bigl( \frac{502238768}{25515} - \frac{870836872}{2835}\,S_2 + 50176\,\zeta_3 \Bigr) \nonumber\\[2pt]
& + n_t n_l \Bigl( -\frac{427605184}{76545} - \frac{3989128}{25515}\,\pi^2 + \frac{81664}{81}\,S_2 +
   \frac{163328}{729}\,T_1^\epsilon - \frac{326656}{2187}\,\zeta_3 \Bigr) \nonumber\\[2pt]
& + n_t \Bigl( -640\,B_4 - 192\,D_4 + 320\,D_5 + \frac{24135088}{45927}\,S_2^\epsilon \nonumber\\[2pt]
& \qquad - \frac{604638449}{8505}\,S_2 - \frac{218636092}{76545}\,T_1^\epsilon +
   \frac{12809863588}{688905}\,\zeta_3 \nonumber\\[2pt]
& \qquad - \frac{11024449}{1377810}\,\pi^4 - \frac{21429797}{91854}\,\pi^2 +
   \frac{19033904549}{459270} \Bigr) \nonumber\\[2pt]
& + n_t\,\bigl( \frac{17588708}{8505} - \frac{163328}{729}\,n_l \bigr)\,E_3 \nonumber\\[2pt]
& + \lM \Bigl[ n_t n_l\Bigl( \frac{6699544}{8505} - \frac{81664}{27}\,S_2 \Bigr) + n_t\Bigl(
   \frac{1954304}{27}\,S_2 - \frac{160325576}{8505} \Bigr) \Bigr]\,,
\end{align}
\begin{align}
C_1^{\prime(3),8} ={}&
  n_t^2 \Bigl( \frac{481947544}{15309} - \frac{4178581861}{8505}\,S_2 + 80256\,\zeta_3 \Bigr) \nonumber\\[2pt]
& + n_t n_l \Bigl( -\frac{1599967546}{229635} - \frac{14920237}{76545}\,\pi^2 \nonumber\\[2pt]
& \qquad + \frac{305536}{243}\,S_2 + \frac{611072}{2187}\,T_1^\epsilon -
   \frac{1222144}{6561}\,\zeta_3 \Bigr) \nonumber\\[2pt]
& + n_t \Bigl( -880\,B_4 - 216\,D_4 + 440\,D_5 + \frac{28592026}{45927}\,S_2^\epsilon \nonumber\\[2pt]
& \qquad - \frac{164167175}{1512}\,S_2 - \frac{540062177}{153090}\,T_1^\epsilon +
   \frac{34297996463}{1377810}\,\zeta_3 \nonumber\\[2pt]
& \qquad - \frac{4944139}{2204496}\,\pi^4 - \frac{642649463}{3674160}\,\pi^2 +
   \frac{202708072603}{3674160} \Bigr) \nonumber\\[2pt]
& + n_t\,\bigl( \frac{132367349}{51030} - \frac{611072}{2187}\,n_l \bigr)\,E_3 \nonumber\\[2pt]
& + \lM \Bigl[ n_t n_l\Bigl( \frac{716153}{729} - \frac{305536}{81}\,S_2 \Bigr) + n_t\Bigl(
   \frac{2439776}{27}\,S_2 - \frac{200151803}{8505} \Bigr) \Bigr]\,,
\end{align}
\begin{align}
C_2^{\prime(3),1} ={}&
  n_t^2 \Bigl( -\frac{5528}{81} + 1048\,S_2 - \frac{512}{3}\,\zeta_3 \Bigr) \nonumber\\[2pt]
& + n_t n_l \Bigl( \frac{4784}{27} + \frac{136}{27}\,\pi^2 - 32\,S_2 - \frac{64}{9}\,T_1^\epsilon +
   \frac{128}{27}\,\zeta_3 \Bigr) \nonumber\\[2pt]
& + n_t \Bigl( \frac{64}{9}\,B_4 + 16\,D_4 - \frac{32}{9}\,D_5 + \frac{176}{27}\,S_2^\epsilon -
   \frac{25931}{35}\,S_2 \nonumber\\[2pt]
& \qquad + \frac{428}{9}\,T_1^\epsilon - \frac{1556}{9}\,\zeta_3 + \frac{799}{810}\,\pi^4 -
   \frac{334753}{5670}\,\pi^2 - \frac{2138429}{1890} \Bigr) \nonumber\\[2pt]
& + n_t\,\bigl( -\frac{172}{3} + \frac{64}{9}\,n_l \bigr)\,E_3 \nonumber\\[2pt]
& + \lM \Bigl[ n_t n_l\Bigl( -\frac{656}{27} + 96\,S_2 \Bigr) + n_t\Bigl( -1632\,S_2 +
   \frac{1264}{3} \Bigr) \Bigr]\,,
\end{align}
\begin{align}
C_2^{\prime(3),2} ={}&
  n_t^2 \Bigl( -\frac{17260}{81} + \frac{9940}{3}\,S_2 - \frac{4864}{9}\,\zeta_3 \Bigr) \nonumber\\[2pt]
& + n_t n_l \Bigl( \frac{26344}{81} + \frac{244}{27}\,\pi^2 - \frac{176}{3}\,S_2 -
   \frac{352}{27}\,T_1^\epsilon + \frac{704}{81}\,\zeta_3 \Bigr) \nonumber\\[2pt]
& + n_t \Bigl( \frac{160}{9}\,B_4 + 24\,D_4 - \frac{80}{9}\,D_5 + \frac{376}{27}\,S_2^\epsilon +
   \frac{2785}{14}\,S_2 \nonumber\\[2pt]
& \qquad + \frac{830}{9}\,T_1^\epsilon - \frac{3626}{9}\,\zeta_3 + \frac{311}{324}\,\pi^4 -
   \frac{273793}{2268}\,\pi^2 - \frac{639271}{252} \Bigr) \nonumber\\[2pt]
& + n_t\,\bigl( -\frac{1018}{9} + \frac{352}{27}\,n_l \bigr)\,E_3 \nonumber\\[2pt]
& + \lM \Bigl[ n_t n_l\Bigl( -\frac{1240}{27} + 176\,S_2 \Bigr) + n_t\Bigl( -3120\,S_2 +
   \frac{2440}{3} \Bigr) \Bigr]\,,
\end{align}
\begin{align}
C_2^{\prime(3),3} ={}&
  n_t^2 \Bigl( -\frac{128696}{243} + 8248\,S_2 - \frac{36352}{27}\,\zeta_3 \Bigr) \nonumber\\[2pt]
& + n_t n_l \Bigl( \frac{4784}{9} + \frac{1208}{81}\,\pi^2 - 96\,S_2 - \frac{64}{3}\,T_1^\epsilon +
   \frac{128}{9}\,\zeta_3 \Bigr) \nonumber\\[2pt]
& + n_t \Bigl( \frac{320}{9}\,B_4 + 32\,D_4 - \frac{160}{9}\,D_5 + \frac{6128}{243}\,S_2^\epsilon +
   \frac{782447}{315}\,S_2 + \frac{12188}{81}\,T_1^\epsilon \nonumber\\[2pt]
& \qquad - \frac{574780}{729}\,\zeta_3 + \frac{3091}{7290}\,\pi^4 - \frac{3538763}{17010}\,\pi^2 -
   \frac{78525137}{17010} \Bigr) \nonumber\\[2pt]
& + n_t\,\bigl( -\frac{5084}{27} + \frac{64}{3}\,n_l \bigr)\,E_3 \nonumber\\[2pt]
& + \lM \Bigl[ n_t n_l\Bigl( -\frac{6080}{81} + 288\,S_2 \Bigr) + n_t\Bigl( -\frac{15328}{3}\,S_2 +
   \frac{35936}{27} \Bigr) \Bigr]\,,
\end{align}
\begin{align}
C_2^{\prime(3),4} ={}&
  n_t^2 \Bigl( -\frac{275482}{243} + \frac{477326}{27}\,S_2 - \frac{25984}{9}\,\zeta_3 \Bigr) \nonumber\\[2pt]
& + n_t n_l \Bigl( \frac{573452}{729} + \frac{5342}{243}\,\pi^2 - \frac{3832}{27}\,S_2 -
   \frac{7664}{243}\,T_1^\epsilon + \frac{15328}{729}\,\zeta_3 \Bigr) \nonumber\\[2pt]
& + n_t \Bigl( \frac{560}{9}\,B_4 + 40\,D_4 - \frac{280}{9}\,D_5 + \frac{29948}{729}\,S_2^\epsilon +
   \frac{8269813}{1260}\,S_2 + \frac{53927}{243}\,T_1^\epsilon \nonumber\\[2pt]
& \qquad - \frac{2986999}{2187}\,\zeta_3 - \frac{64493}{87480}\,\pi^4 -
   \frac{66101051}{204120}\,\pi^2 - \frac{1518873089}{204120} \Bigr) \nonumber\\[2pt]
& + n_t\,\bigl( -\frac{22967}{81} + \frac{7664}{243}\,n_l \bigr)\,E_3 \nonumber\\[2pt]
& + \lM \Bigl[ n_t n_l\Bigl( -\frac{8984}{81} + \frac{3832}{9}\,S_2 \Bigr) + n_t\Bigl(
   -\frac{68504}{9}\,S_2 + \frac{160576}{81} \Bigr) \Bigr]\,,
\end{align}
\begin{align}
C_2^{\prime(3),5} ={}&
  n_t^2 \Bigl( -\frac{7975832}{3645} + \frac{13824424}{405}\,S_2 - \frac{50176}{9}\,\zeta_3 \Bigr) \nonumber\\[2pt]
& + n_t n_l \Bigl( \frac{11967304}{10935} + \frac{111688}{3645}\,\pi^2 - \frac{16000}{81}\,S_2 -
   \frac{32000}{729}\,T_1^\epsilon + \frac{64000}{2187}\,\zeta_3 \Bigr) \nonumber\\[2pt]
& + n_t \Bigl( \frac{896}{9}\,B_4 + 48\,D_4 - \frac{448}{9}\,D_5 + \frac{25232}{405}\,S_2^\epsilon +
   \frac{193163}{15}\,S_2 + \frac{370996}{1215}\,T_1^\epsilon \nonumber\\[2pt]
& \qquad - \frac{23794124}{10935}\,\zeta_3 - \frac{32123}{12150}\,\pi^4 - \frac{228661}{486}\,\pi^2
   - \frac{80779241}{7290} \Bigr) \nonumber\\[2pt]
& + n_t\,\bigl( -\frac{96908}{243} + \frac{32000}{729}\,n_l \bigr)\,E_3 \nonumber\\[2pt]
& + \lM \Bigl[ n_t n_l\Bigl( -\frac{187528}{1215} + \frac{16000}{27}\,S_2 \Bigr) + n_t\Bigl(
   -\frac{95360}{9}\,S_2 + \frac{1117592}{405} \Bigr) \Bigr]\,,
\end{align}
\begin{align}
C_2^{\prime(3),6} ={}&
  n_t^2 \Bigl( -\frac{42712372}{10935} + \frac{74052884}{1215}\,S_2 - \frac{89600}{9}\,\zeta_3
   \Bigr) \nonumber\\[2pt]
& + n_t n_l \Bigl( \frac{47640428}{32805} + \frac{444164}{10935}\,\pi^2 - \frac{63680}{243}\,S_2 -
   \frac{127360}{2187}\,T_1^\epsilon + \frac{254720}{6561}\,\zeta_3 \Bigr) \nonumber\\[2pt]
& + n_t \Bigl( \frac{448}{3}\,B_4 + 56\,D_4 - \frac{224}{3}\,D_5 +
   \frac{2937304}{32805}\,S_2^\epsilon + \frac{10548185}{486}\,S_2 +
   \frac{4371286}{10935}\,T_1^\epsilon \nonumber\\[2pt]
& \qquad - \frac{320027434}{98415}\,\zeta_3 - \frac{10650257}{1968300}\,\pi^4 -
   \frac{85305841}{131220}\,\pi^2 - \frac{2043173131}{131220} \Bigr) \nonumber\\[2pt]
& + n_t\,\bigl( -\frac{72098}{135} + \frac{127360}{2187}\,n_l \bigr)\,E_3 \nonumber\\[2pt]
& + \lM \Bigl[ n_t n_l\Bigl( -\frac{746324}{3645} + \frac{63680}{81}\,S_2 \Bigr) + n_t\Bigl(
   -\frac{380608}{27}\,S_2 + \frac{4460572}{1215} \Bigr) \Bigr]\,,
\end{align}
\begin{align}
C_2^{\prime(3),7} ={}&
  n_t^2 \Bigl( -\frac{502238768}{76545} + \frac{870836872}{8505}\,S_2 - \frac{50176}{3}\,\zeta_3
   \Bigr) \nonumber\\[2pt]
& + n_t n_l \Bigl( \frac{427605184}{229635} + \frac{3989128}{76545}\,\pi^2 - \frac{81664}{243}\,S_2
   - \frac{163328}{2187}\,T_1^\epsilon + \frac{326656}{6561}\,\zeta_3 \Bigr) \nonumber\\[2pt]
& + n_t \Bigl( \frac{640}{3}\,B_4 + 64\,D_4 - \frac{320}{3}\,D_5 +
   \frac{17023568}{137781}\,S_2^\epsilon \nonumber\\[2pt]
& \qquad + \frac{854062481}{25515}\,S_2 + \frac{115739452}{229635}\,T_1^\epsilon -
   \frac{9568619428}{2066715}\,\zeta_3 \nonumber\\[2pt]
& \qquad - \frac{7570291}{826686}\,\pi^4 - \frac{238384219}{275562}\,\pi^2 -
   \frac{28908405893}{1377810} \Bigr) \nonumber\\[2pt]
& + n_t\,\bigl( -\frac{17588708}{25515} + \frac{163328}{2187}\,n_l \bigr)\,E_3 \nonumber\\[2pt]
& + \lM \Bigl[ n_t n_l\Bigl( -\frac{6699544}{25515} + \frac{81664}{81}\,S_2 \Bigr) + n_t\Bigl(
   -\frac{1464320}{81}\,S_2 + \frac{120128312}{25515} \Bigr) \Bigr]\,,
\end{align}
\begin{align}
C_2^{\prime(3),8} ={}&
  n_t^2 \Bigl( -\frac{481947544}{45927} + \frac{4178581861}{25515}\,S_2 - 26752\,\zeta_3 \Bigr) \nonumber\\[2pt]
& + n_t n_l \Bigl( \frac{1599967546}{688905} + \frac{14920237}{229635}\,\pi^2 \nonumber\\[2pt]
& \qquad - \frac{305536}{729}\,S_2 - \frac{611072}{6561}\,T_1^\epsilon +
   \frac{1222144}{19683}\,\zeta_3 \Bigr) \nonumber\\[2pt]
& + n_t \Bigl( \frac{880}{3}\,B_4 + 72\,D_4 - \frac{440}{3}\,D_5 +
   \frac{22738022}{137781}\,S_2^\epsilon \nonumber\\[2pt]
& \qquad + \frac{1411768781}{29160}\,S_2 + \frac{283411937}{459270}\,T_1^\epsilon -
   \frac{26213513903}{4133430}\,\zeta_3 \nonumber\\[2pt]
& \qquad - \frac{462914761}{33067440}\,\pi^4 - \frac{12318187657}{11022480}\,\pi^2 -
   \frac{43045169197}{1574640} \Bigr) \nonumber\\[2pt]
& + n_t\,\bigl( -\frac{132367349}{153090} + \frac{611072}{6561}\,n_l \bigr)\,E_3 \nonumber\\[2pt]
& + \lM \Bigl[ n_t n_l\Bigl( -\frac{716153}{2187} + \frac{305536}{243}\,S_2 \Bigr) + n_t\Bigl(
   -\frac{609568}{27}\,S_2 + \frac{50007031}{8505} \Bigr) \Bigr] .
\end{align}

\section{\label{app::C1_C2_diag}Three-loop results for $C_+$ and $C_-$ in the diagonal basis}

The analytic results for the
$\delta$-correction terms (see Eq.~(\ref{eq::C_delta})) to the 
Wilson coefficients in the diagonal basis are given by:
%
\begin{align}
C_+^{(3),1} ={}&
  n_t^2 \Bigl( \frac{11056}{81} - 2096\,S_2 + \frac{1024}{3}\,\zeta_3 \Bigr) + n_t n_l \Bigl( - \frac{9568}{27} -
   \frac{272}{27}\,\pi^2 \nonumber\\[2pt]
& \qquad + 64\,S_2 + \frac{128}{9}\,T_1^\epsilon - \frac{256}{27}\,\zeta_3 \Bigr) + n_t \Bigl( -
   \frac{128}{9}\,B_4 - 32\,D_4 \nonumber\\[2pt]
& \qquad + \frac{64}{9}\,D_5 + \frac{1952}{27}\,S_2^\epsilon + \frac{128326}{35}\,S_2 -
   \frac{2008}{9}\,T_1^\epsilon + \frac{7144}{9}\,\zeta_3 \nonumber\\[2pt]
& \qquad - \frac{2167}{405}\,\pi^4 - \frac{428951}{2835}\,\pi^2 + \frac{327077}{945} \Bigr) + n_t\,\bigl(
   \frac{344}{3} - \frac{128}{9}\,n_l \bigr)\,E_3 \nonumber\\[2pt]
& + \lM \Bigl[ n_t n_l \Bigl( \frac{1312}{27} - 192\,S_2 \Bigr) + n_t \Bigl( 4992\,S_2 - 1280 \Bigr) \Bigr]\,, 
\end{align}
\begin{align}
C_+^{(3),2} ={}&
  n_t^2 \Bigl( \frac{34520}{81} - \frac{19880}{3}\,S_2 + \frac{9728}{9}\,\zeta_3 \Bigr) + n_t n_l \Bigl( -
   \frac{52688}{81} - \frac{488}{27}\,\pi^2 \nonumber\\[2pt]
& \qquad + \frac{352}{3}\,S_2 + \frac{704}{27}\,T_1^\epsilon - \frac{1408}{81}\,\zeta_3 \Bigr) + n_t \Bigl( -
   \frac{320}{9}\,B_4 - 48\,D_4 \nonumber\\[2pt]
& \qquad + \frac{160}{9}\,D_5 + \frac{3472}{27}\,S_2^\epsilon + \frac{153619}{35}\,S_2 -
   \frac{3772}{9}\,T_1^\epsilon + \frac{14644}{9}\,\zeta_3 \nonumber\\[2pt]
& \qquad - \frac{6571}{810}\,\pi^4 - \frac{1430323}{5670}\,\pi^2 + \frac{98083}{70} \Bigr) + n_t\,\bigl(
   \frac{2036}{9} - \frac{704}{27}\,n_l \bigr)\,E_3 \nonumber\\[2pt]
& + \lM \Bigl[ n_t n_l \Bigl( \frac{2480}{27} - 352\,S_2 \Bigr) + n_t \Bigl( 9408\,S_2 - \frac{7360}{3} \Bigr)
   \Bigr]\,, 
\end{align}
\begin{align}
C_+^{(3),3} ={}&
  n_t^2 \Bigl( \frac{257392}{243} - 16496\,S_2 + \frac{72704}{27}\,\zeta_3 \Bigr) + n_t n_l \Bigl( -
   \frac{9568}{9} - \frac{2416}{81}\,\pi^2 \nonumber\\[2pt]
& \qquad + 192\,S_2 + \frac{128}{3}\,T_1^\epsilon - \frac{256}{9}\,\zeta_3 \Bigr) + n_t \Bigl( -
   \frac{640}{9}\,B_4 - 64\,D_4 + \frac{320}{9}\,D_5 \nonumber\\[2pt]
& \qquad + \frac{49952}{243}\,S_2^\epsilon + \frac{978002}{315}\,S_2 - \frac{55480}{81}\,T_1^\epsilon +
   \frac{2129336}{729}\,\zeta_3 - \frac{40027}{3645}\,\pi^4 \nonumber\\[2pt]
& \qquad - \frac{3333709}{8505}\,\pi^2 + \frac{26968169}{8505} \Bigr) + n_t\,\bigl( \frac{10168}{27} -
   \frac{128}{3}\,n_l \bigr)\,E_3 \nonumber\\[2pt]
& + \lM \Bigl[ n_t n_l \Bigl( \frac{12160}{81} - 576\,S_2 \Bigr) + n_t \Bigl( \frac{46208}{3}\,S_2 -
   \frac{108352}{27} \Bigr) \Bigr]\,,
\end{align}
\begin{align}
C_+^{(3),4} ={}&
  n_t^2 \Bigl( \frac{550964}{243} - \frac{954652}{27}\,S_2 + \frac{51968}{9}\,\zeta_3 \Bigr) + n_t n_l \Bigl( -
   \frac{1146904}{729} \nonumber\\[2pt]
& \qquad - \frac{10684}{243}\,\pi^2 + \frac{7664}{27}\,S_2 + \frac{15328}{243}\,T_1^\epsilon -
   \frac{30656}{729}\,\zeta_3 \Bigr) \nonumber\\[2pt]
& + n_t \Bigl( - \frac{1120}{9}\,B_4 - 80\,D_4 + \frac{560}{9}\,D_5 + \frac{216008}{729}\,S_2^\epsilon -
   \frac{623821}{630}\,S_2 \nonumber\\[2pt]
& \qquad - \frac{245806}{243}\,T_1^\epsilon + \frac{10319486}{2187}\,\zeta_3 - \frac{590779}{43740}\,\pi^4 -
   \frac{55812733}{102060}\,\pi^2 \nonumber\\[2pt]
& \qquad + \frac{598834553}{102060} \Bigr) + n_t\,\bigl( \frac{45934}{81} - \frac{15328}{243}\,n_l \bigr)\,E_3 \nonumber\\[2pt]
& + \lM \Bigl[ n_t n_l \Bigl( \frac{17968}{81} - \frac{7664}{9}\,S_2 \Bigr) + n_t \Bigl( \frac{205984}{9}\,S_2 -
   \frac{482864}{81} \Bigr) \Bigr]\,, 
\end{align}
\begin{align}
C_+^{(3),5} ={}&
  n_t^2 \Bigl( \frac{15951664}{3645} - \frac{27648848}{405}\,S_2 + \frac{100352}{9}\,\zeta_3 \Bigr) + n_t n_l
   \Bigl( - \frac{23934608}{10935} \nonumber\\[2pt]
& \qquad - \frac{223376}{3645}\,\pi^2 + \frac{32000}{81}\,S_2 + \frac{64000}{729}\,T_1^\epsilon -
   \frac{128000}{2187}\,\zeta_3 \Bigr) \nonumber\\[2pt]
& + n_t \Bigl( - \frac{1792}{9}\,B_4 - 96\,D_4 + \frac{896}{9}\,D_5 + \frac{488608}{1215}\,S_2^\epsilon -
   \frac{78202}{9}\,S_2 \nonumber\\[2pt]
& \qquad - \frac{1701992}{1215}\,T_1^\epsilon + \frac{77828248}{10935}\,\zeta_3 - \frac{283631}{18225}\,\pi^4 -
   \frac{175339}{243}\,\pi^2 \nonumber\\[2pt]
& \qquad + \frac{34880633}{3645} \Bigr) + n_t\,\bigl( \frac{193816}{243} - \frac{64000}{729}\,n_l \bigr)\,E_3 \nonumber\\[2pt]
& + \lM \Bigl[ n_t n_l \Bigl( \frac{375056}{1215} - \frac{32000}{27}\,S_2 \Bigr) + n_t \Bigl(
   \frac{286720}{9}\,S_2 - \frac{3360352}{405} \Bigr) \Bigr]\,, 
\end{align}
\begin{align}
C_+^{(3),6} ={}&
  n_t^2 \Bigl( \frac{85424744}{10935} - \frac{148105768}{1215}\,S_2 + \frac{179200}{9}\,\zeta_3 \Bigr) + n_t n_l
   \Bigl( - \frac{95280856}{32805} \nonumber\\[2pt]
& \qquad - \frac{888328}{10935}\,\pi^2 + \frac{127360}{243}\,S_2 + \frac{254720}{2187}\,T_1^\epsilon -
   \frac{509440}{6561}\,\zeta_3 \Bigr) \nonumber\\[2pt]
& + n_t \Bigl( - \frac{896}{3}\,B_4 - 112\,D_4 + \frac{448}{3}\,D_5 + \frac{17050192}{32805}\,S_2^\epsilon -
   \frac{25078669}{1215}\,S_2 \nonumber\\[2pt]
& \qquad - \frac{20204972}{10935}\,T_1^\epsilon + \frac{1001120468}{98415}\,\zeta_3 -
   \frac{16572943}{984150}\,\pi^4 \nonumber\\[2pt]
& \qquad - \frac{59406959}{65610}\,\pi^2 + \frac{944925307}{65610} \Bigr) + n_t\,\bigl( \frac{144196}{135} -
   \frac{254720}{2187}\,n_l \bigr)\,E_3 \nonumber\\[2pt]
& + \lM \Bigl[ n_t n_l \Bigl( \frac{1492648}{3645} - \frac{127360}{81}\,S_2 \Bigr) + n_t \Bigl(
   \frac{1143296}{27}\,S_2 - \frac{13399088}{1215} \Bigr) \Bigr]\,, 
\end{align}
\begin{align}
C_+^{(3),7} ={}&
  n_t^2 \Bigl( \frac{1004477536}{76545} - \frac{1741673744}{8505}\,S_2 + \frac{100352}{3}\,\zeta_3 \Bigr) + n_t
   n_l \Bigl( - \frac{855210368}{229635} \nonumber\\[2pt]
& \qquad - \frac{7978256}{76545}\,\pi^2 + \frac{163328}{243}\,S_2 + \frac{326656}{2187}\,T_1^\epsilon -
   \frac{653312}{6561}\,\zeta_3 \Bigr) \nonumber\\[2pt]
& + n_t \Bigl( - \frac{1280}{3}\,B_4 - 128\,D_4 + \frac{640}{3}\,D_5 + \frac{89428832}{137781}\,S_2^\epsilon \nonumber\\[2pt]
& \qquad - \frac{137121838}{3645}\,S_2 - \frac{540168824}{229635}\,T_1^\epsilon +
   \frac{28860971336}{2066715}\,\zeta_3 \nonumber\\[2pt]
& \qquad - \frac{35462401}{2066715}\,\pi^4 - \frac{151336805}{137781}\,\pi^2 + \frac{14096653877}{688905} \Bigr) \nonumber\\[2pt]
& + n_t\,\bigl( \frac{35177416}{25515} - \frac{326656}{2187}\,n_l \bigr)\,E_3 + \lM \Bigl[ n_t n_l \Bigl(
   \frac{13399088}{25515} - \frac{163328}{81}\,S_2 \Bigr) \nonumber\\[2pt]
& \qquad + n_t \Bigl( \frac{4398592}{81}\,S_2 - \frac{360848416}{25515} \Bigr) \Bigr]\,, 
\end{align}
\begin{align}
C_+^{(3),8} ={}&
  n_t^2 \Bigl( \frac{963895088}{45927} - \frac{8357163722}{25515}\,S_2 + 53504\,\zeta_3 \Bigr) \nonumber\\[2pt]
& + n_t n_l \Bigl( - \frac{3199935092}{688905} - \frac{29840474}{229635}\,\pi^2 + \frac{611072}{729}\,S_2 +
   \frac{1222144}{6561}\,T_1^\epsilon \nonumber\\[2pt]
& \qquad - \frac{2444288}{19683}\,\zeta_3 \Bigr) + n_t \Bigl( - \frac{1760}{3}\,B_4 - 144\,D_4 +
   \frac{880}{3}\,D_5 \nonumber\\[2pt]
& \qquad + \frac{108514100}{137781}\,S_2^\epsilon - \frac{6140093579}{102060}\,S_2 -
   \frac{668387297}{229635}\,T_1^\epsilon \nonumber\\[2pt]
& \qquad + \frac{38340237743}{2066715}\,\zeta_3 - \frac{268538423}{16533720}\,\pi^4 -
   \frac{7123068023}{5511240}\,\pi^2 \nonumber\\[2pt]
& \qquad + \frac{30680803343}{1102248} \Bigr) + n_t\,\bigl( \frac{132367349}{76545} - \frac{1222144}{6561}\,n_l
   \bigr)\,E_3 \nonumber\\[2pt]
& + \lM \Bigl[ n_t n_l \Bigl( \frac{1432306}{2187} - \frac{611072}{243}\,S_2 \Bigr) \nonumber\\[2pt]
& \qquad + n_t \Bigl( \frac{1830208}{27}\,S_2 - \frac{150144772}{8505} \Bigr) \Bigr]\,, 
\end{align}
\begin{align}
C_-^{(3),1} ={}&
  n_t^2 \Bigl( - \frac{22112}{81} + 4192\,S_2 - \frac{2048}{3}\,\zeta_3 \Bigr) + n_t n_l \Bigl( \frac{19136}{27} +
   \frac{544}{27}\,\pi^2 \nonumber\\[2pt]
& \qquad - 128\,S_2 - \frac{256}{9}\,T_1^\epsilon + \frac{512}{27}\,\zeta_3 \Bigr) + n_t \Bigl( \frac{256}{9}\,B_4
   + 64\,D_4 \nonumber\\[2pt]
& \qquad - \frac{128}{9}\,D_5 - \frac{1600}{27}\,S_2^\epsilon - \frac{180188}{35}\,S_2 +
   \frac{2864}{9}\,T_1^\epsilon - \frac{10256}{9}\,\zeta_3 \nonumber\\[2pt]
& \qquad + \frac{2966}{405}\,\pi^4 + \frac{94198}{2835}\,\pi^2 - \frac{2465506}{945} \Bigr) + n_t\,\bigl( -
   \frac{688}{3} + \frac{256}{9}\,n_l \bigr)\,E_3 \nonumber\\[2pt]
& + \lM \Bigl[ n_t n_l \Bigl( - \frac{2624}{27} + 384\,S_2 \Bigr) + n_t \Bigl( - 8256\,S_2 + \frac{6368}{3} \Bigr)
   \Bigr]\,, 
\end{align}
\begin{align}
C_-^{(3),2} ={}&
  n_t^2 \Bigl( - \frac{69040}{81} + \frac{39760}{3}\,S_2 - \frac{19456}{9}\,\zeta_3 \Bigr) + n_t n_l \Bigl(
   \frac{105376}{81} + \frac{976}{27}\,\pi^2 \nonumber\\[2pt]
& \qquad - \frac{704}{3}\,S_2 - \frac{1408}{27}\,T_1^\epsilon + \frac{2816}{81}\,\zeta_3 \Bigr) + n_t \Bigl(
   \frac{640}{9}\,B_4 + 96\,D_4 \nonumber\\[2pt]
& \qquad - \frac{320}{9}\,D_5 - \frac{2720}{27}\,S_2^\epsilon - \frac{139694}{35}\,S_2 +
   \frac{5432}{9}\,T_1^\epsilon - \frac{21896}{9}\,\zeta_3 \nonumber\\[2pt]
& \qquad + \frac{4063}{405}\,\pi^4 + \frac{30679}{2835}\,\pi^2 - \frac{2039551}{315} \Bigr) + n_t\,\bigl( -
   \frac{4072}{9} + \frac{1408}{27}\,n_l \bigr)\,E_3 \nonumber\\[2pt]
& + \lM \Bigl[ n_t n_l \Bigl( - \frac{4960}{27} + 704\,S_2 \Bigr) + n_t \Bigl( - 15648\,S_2 + 4080 \Bigr)
   \Bigr]\,, 
\end{align}
\begin{align}
C_-^{(3),3} ={}&
  n_t^2 \Bigl( - \frac{514784}{243} + 32992\,S_2 - \frac{145408}{27}\,\zeta_3 \Bigr) + n_t n_l \Bigl(
   \frac{19136}{9} + \frac{4832}{81}\,\pi^2 \nonumber\\[2pt]
& \qquad - 384\,S_2 - \frac{256}{3}\,T_1^\epsilon + \frac{512}{9}\,\zeta_3 \Bigr) + n_t \Bigl( \frac{1280}{9}\,B_4
   + 128\,D_4 - \frac{640}{9}\,D_5 \nonumber\\[2pt]
& \qquad - \frac{37696}{243}\,S_2^\epsilon + \frac{586892}{315}\,S_2 + \frac{79856}{81}\,T_1^\epsilon -
   \frac{3278896}{729}\,\zeta_3 + \frac{43118}{3645}\,\pi^4 \nonumber\\[2pt]
& \qquad - \frac{205054}{8505}\,\pi^2 - \frac{105493306}{8505} \Bigr) + n_t\,\bigl( - \frac{20336}{27} +
   \frac{256}{3}\,n_l \bigr)\,E_3 \nonumber\\[2pt]
& + \lM \Bigl[ n_t n_l \Bigl( - \frac{24320}{81} + 1152\,S_2 \Bigr) + n_t \Bigl( - \frac{76864}{3}\,S_2 +
   \frac{180224}{27} \Bigr) \Bigr]\,, 
\end{align}
\begin{align}
C_-^{(3),4} ={}&
  n_t^2 \Bigl( - \frac{1101928}{243} + \frac{1909304}{27}\,S_2 - \frac{103936}{9}\,\zeta_3 \Bigr) + n_t n_l \Bigl(
   \frac{2293808}{729} \nonumber\\[2pt]
& \qquad + \frac{21368}{243}\,\pi^2 - \frac{15328}{27}\,S_2 - \frac{30656}{243}\,T_1^\epsilon +
   \frac{61312}{729}\,\zeta_3 \Bigr) \nonumber\\[2pt]
& + n_t \Bigl( \frac{2240}{9}\,B_4 + 160\,D_4 - \frac{1120}{9}\,D_5 - \frac{156112}{729}\,S_2^\epsilon +
   \frac{4446817}{315}\,S_2 \nonumber\\[2pt]
& \qquad + \frac{353660}{243}\,T_1^\epsilon - \frac{16293484}{2187}\,\zeta_3 + \frac{263143}{21870}\,\pi^4 -
   \frac{5144159}{51030}\,\pi^2 \nonumber\\[2pt]
& \qquad - \frac{1058853821}{51030} \Bigr) + n_t\,\bigl( - \frac{91868}{81} + \frac{30656}{243}\,n_l \bigr)\,E_3 \nonumber\\[2pt]
& + \lM \Bigl[ n_t n_l \Bigl( - \frac{35936}{81} + \frac{15328}{9}\,S_2 \Bigr) + n_t \Bigl( -
   \frac{342992}{9}\,S_2 + \frac{804016}{81} \Bigr) \Bigr]\,, 
\end{align}
\begin{align}
C_-^{(3),5} ={}&
  n_t^2 \Bigl( - \frac{31903328}{3645} + \frac{55297696}{405}\,S_2 - \frac{200704}{9}\,\zeta_3 \Bigr) + n_t n_l
   \Bigl( \frac{47869216}{10935} \nonumber\\[2pt]
& \qquad + \frac{446752}{3645}\,\pi^2 - \frac{64000}{81}\,S_2 - \frac{128000}{729}\,T_1^\epsilon +
   \frac{256000}{2187}\,\zeta_3 \Bigr) \nonumber\\[2pt]
& + n_t \Bigl( \frac{3584}{9}\,B_4 + 192\,D_4 - \frac{1792}{9}\,D_5 - \frac{337216}{1215}\,S_2^\epsilon +
   \frac{1549988}{45}\,S_2 \nonumber\\[2pt]
& \qquad + \frac{2443984}{1215}\,T_1^\epsilon - \frac{125416496}{10935}\,\zeta_3 + \frac{187262}{18225}\,\pi^4 -
   \frac{17774}{81}\,\pi^2 \nonumber\\[2pt]
& \qquad - \frac{115659874}{3645} \Bigr) + n_t\,\bigl( - \frac{387632}{243} + \frac{128000}{729}\,n_l \bigr)\,E_3 \nonumber\\[2pt]
& + \lM \Bigl[ n_t n_l \Bigl( - \frac{750112}{1215} + \frac{64000}{27}\,S_2 \Bigr) + n_t \Bigl( -
   \frac{477440}{9}\,S_2 + \frac{5595536}{405} \Bigr) \Bigr]\,, 
\end{align}
\begin{align}
C_-^{(3),6} ={}&
  n_t^2 \Bigl( - \frac{170849488}{10935} + \frac{296211536}{1215}\,S_2 - \frac{358400}{9}\,\zeta_3 \Bigr) + n_t
   n_l \Bigl( \frac{190561712}{32805} \nonumber\\[2pt]
& \qquad + \frac{1776656}{10935}\,\pi^2 - \frac{254720}{243}\,S_2 - \frac{509440}{2187}\,T_1^\epsilon +
   \frac{1018880}{6561}\,\zeta_3 \Bigr) \nonumber\\[2pt]
& + n_t \Bigl( \frac{1792}{3}\,B_4 + 224\,D_4 - \frac{896}{3}\,D_5 - \frac{11175584}{32805}\,S_2^\epsilon \nonumber\\[2pt]
& \qquad + \frac{77819594}{1215}\,S_2 + \frac{28947544}{10935}\,T_1^\epsilon - \frac{1641175336}{98415}\,\zeta_3 \nonumber\\[2pt]
& \qquad + \frac{2961343}{492075}\,\pi^4 - \frac{12949441}{32805}\,\pi^2 - \frac{1494049219}{32805} \Bigr) \nonumber\\[2pt]
& + n_t\,\bigl( - \frac{288392}{135} + \frac{509440}{2187}\,n_l \bigr)\,E_3 + \lM \Bigl[ n_t n_l \Bigl( -
   \frac{2985296}{3645} + \frac{254720}{81}\,S_2 \Bigr) \nonumber\\[2pt]
& \qquad + n_t \Bigl( - \frac{1904512}{27}\,S_2 + \frac{22320232}{1215} \Bigr) \Bigr]\,, 
\end{align}
\begin{align}
C_-^{(3),7} ={}&
  n_t^2 \Bigl( - \frac{2008955072}{76545} + \frac{3483347488}{8505}\,S_2 - \frac{200704}{3}\,\zeta_3 \Bigr) \nonumber\\[2pt]
& + n_t n_l \Bigl( \frac{1710420736}{229635} + \frac{15956512}{76545}\,\pi^2 - \frac{326656}{243}\,S_2 -
   \frac{653312}{2187}\,T_1^\epsilon \nonumber\\[2pt]
& \qquad + \frac{1306624}{6561}\,\zeta_3 \Bigr) + n_t \Bigl( \frac{2560}{3}\,B_4 + 256\,D_4 - \frac{1280}{3}\,D_5 \nonumber\\[2pt]
& \qquad - \frac{55381696}{137781}\,S_2^\epsilon + \frac{2667977828}{25515}\,S_2 +
   \frac{771647728}{229635}\,T_1^\epsilon \nonumber\\[2pt]
& \qquad - \frac{47998210192}{2066715}\,\zeta_3 - \frac{2389054}{2066715}\,\pi^4 - \frac{87047414}{137781}\,\pi^2 \nonumber\\[2pt]
& \qquad - \frac{8601011954}{137781} \Bigr) + n_t\,\bigl( - \frac{70354832}{25515} + \frac{653312}{2187}\,n_l
   \bigr)\,E_3 \nonumber\\[2pt]
& + \lM \Bigl[ n_t n_l \Bigl( - \frac{26798176}{25515} + \frac{326656}{81}\,S_2 \Bigr) \nonumber\\[2pt]
& \qquad + n_t \Bigl( - \frac{7327232}{81}\,S_2 + \frac{120221008}{5103} \Bigr) \Bigr]\,, 
\end{align}
\begin{align}
C_-^{(3),8} ={}&
  n_t^2 \Bigl( - \frac{1927790176}{45927} + \frac{16714327444}{25515}\,S_2 - 107008\,\zeta_3 \Bigr) \nonumber\\[2pt]
& + n_t n_l \Bigl( \frac{6399870184}{688905} + \frac{59680948}{229635}\,\pi^2 - \frac{1222144}{729}\,S_2 -
   \frac{2444288}{6561}\,T_1^\epsilon \nonumber\\[2pt]
& \qquad + \frac{4888576}{19683}\,\zeta_3 \Bigr) + n_t \Bigl( \frac{3520}{3}\,B_4 + 288\,D_4 - \frac{1760}{3}\,D_5 \nonumber\\[2pt]
& \qquad - \frac{63038056}{137781}\,S_2^\epsilon + \frac{8011237523}{51030}\,S_2 +
   \frac{951799234}{229635}\,T_1^\epsilon \nonumber\\[2pt]
& \qquad - \frac{64553751646}{2066715}\,\zeta_3 - \frac{97188169}{8266860}\,\pi^4 -
   \frac{2597559817}{2755620}\,\pi^2 \nonumber\\[2pt]
& \qquad - \frac{227360100547}{2755620} \Bigr) + n_t\,\bigl( - \frac{264734698}{76545} + \frac{2444288}{6561}\,n_l
   \bigr)\,E_3 \nonumber\\[2pt]
& + \lM \Bigl[ n_t n_l \Bigl( - \frac{2864612}{2187} + \frac{1222144}{243}\,S_2 \Bigr) \nonumber\\[2pt]
& \qquad + n_t \Bigl( - \frac{338816}{3}\,S_2 + \frac{9265142}{315} \Bigr) \Bigr]\,.
\end{align}

\section{\label{app::gamma}Anomalous dimension matrix in the diagonal and CMM basis}

For the convenience of the reader, we provide in this appendix the anomalous dimension matrices up to four-loop order, in both the diagonal basis and the CMM basis. The results were calculated in Ref.~\cite{Brod:2026yxw}.

In the CMM basis, we have
\begin{equation}
\gamma^{(0)}
=
\left(
\begin{array}{cc}
-4 & \qquad\frac{8}{3} \\[6pt]
12 & \qquad0
\end{array}
\right).
\end{equation}

\begin{equation}
\gamma^{(1)}
=
\left(
\begin{array}{cc}
-\dfrac{145}{3}+\dfrac{16}{9}n_l
&\qquad
-26+\dfrac{40}{27}n_l
\\[6pt]
-45+\dfrac{20}{3}n_l
&\qquad-\frac{28}{3}
\end{array}
\right).
\end{equation}
\begin{align}
\gamma^{(2)}_{11}
&= -\frac{1927}{2}
   +\frac{257}{9}n_l
   +\frac{40}{9}n_l^2
   +\left(224+\frac{160}{3}n_l\right)\zeta_3,
\nonumber\\
\gamma^{(2)}_{12}
&= \frac{475}{9}
   +\frac{362}{27}n_l
   -\frac{40}{27}n_l^2
   -\left(\frac{896}{3}+\frac{320}{9}n_l\right)\zeta_3,
\nonumber\\
\gamma^{(2)}_{21}
&= \frac{307}{2}
   +\frac{361}{3}n_l
   -\frac{20}{3}n_l^2
   -\left(1344+160n_l\right)\zeta_3,
\nonumber\\
\gamma^{(2)}_{22}
&= \frac{1298}{3}
   -\frac{76}{3}n_l
   -224\zeta_3.
\end{align}

\begin{align}
\gamma^{(3)}_{11}
&= -\frac{11408471}{1296}
   +\frac{23695}{18}n_l
   +\frac{15239}{243}n_l^2
   +\frac{104}{81}n_l^3
\nonumber\\[6pt]
&\quad
   +\left(
      \frac{1116299}{81}
      +\frac{66008}{27}n_l
      -\frac{2240}{27}n_l^2
      -\frac{64}{27}n_l^3
    \right)\zeta_3
\nonumber\\[6pt]
&\quad
   -\left(
      \frac{616}{15}
      +\frac{328}{45}n_l
      -\frac{16}{27}n_l^2
    \right)\pi^4
   +\left(
      \frac{660220}{81}
      -\frac{71920}{27}n_l
    \right)\zeta_5,\nonumber
\\[6pt]
\gamma^{(3)}_{12}
&= \frac{14154631}{1944}
   -\frac{159862}{243}n_l
   +\frac{15272}{729}n_l^2
   -\frac{568}{243}n_l^3
\nonumber\\[6pt]
&\quad
   -\left(
      \frac{190262}{27}
      +\frac{39920}{81}n_l
      +\frac{128}{81}n_l^2
      -\frac{128}{81}n_l^3
    \right)\zeta_3
\nonumber\\[6pt]
&\quad
   +\left(
      \frac{2464}{45}
      +\frac{16}{5}n_l
      -\frac{32}{81}n_l^2
    \right)\pi^4
   -\left(
      \frac{741160}{81}
      -\frac{179680}{81}n_l
    \right)\zeta_5,\nonumber
\\[6pt]
\gamma^{(3)}_{21}
&= -\frac{36723737}{432}
   +\frac{224059}{27}n_l
   -\frac{12632}{81}n_l^2
   -\frac{284}{27}n_l^3
\nonumber\\[6pt]
&\quad
   +\left(
      \frac{173789}{3}
      -\frac{116872}{9}n_l
      +\frac{1664}{9}n_l^2
      +\frac{64}{9}n_l^3
    \right)\zeta_3
\nonumber\\[6pt]
&\quad
   +\left(
      \frac{1232}{5}
      +\frac{72}{5}n_l
      -\frac{16}{9}n_l^2
    \right)\pi^4
   -\left(
      \frac{370580}{9}
      -\frac{89840}{9}n_l
    \right)\zeta_5,\nonumber
\\[6pt]
\gamma^{(3)}_{22}
&= -\frac{4310269}{324}
   +\frac{67852}{81}n_l
   -\frac{1624}{81}n_l^2
\nonumber\\[6pt]
&\quad
   +\left(
      \frac{773336}{81}
      -\frac{4352}{27}n_l
    \right)\zeta_3
   +\left(
      \frac{616}{15}
      -\frac{112}{45}n_l
    \right)\pi^4
\nonumber\\[6pt]
&\quad
   -\left(
      \frac{451520}{81}
      -\frac{17920}{27}n_l
    \right)\zeta_5.
\end{align}
In the diagonal basis, the anomalous dimension takes the form\footnote{We noticed a typo in Eq.~(23) of Ref.~\cite{Brod:2026yxw}, where the term proportional to $\zeta_3$ should read ``$672+320 N_f/3$''.}
\begin{equation}
\gamma_{\pm}^{(0)}
=
\left(
\begin{array}{cc}
4 & \quad0 \\[6pt]
0 & \quad-8
\end{array}
\right). \label{eq:gaplo}
\end{equation}

\begin{equation}
\gamma_{\pm}^{(1)}
=
\left(
\begin{array}{cc}
-7+\dfrac{4}{9}n_l & 0 \\[6pt]
0 & -14-\dfrac{8}{9}n_l
\end{array}
\right).
\end{equation}

\begin{align}
\gamma^{(2)}_+
&= \frac{275267}{150}
   -\frac{52891}{675}n_l
   -\frac{260}{81}n_l^2
   -\left(672+\frac{160}{3}n_l\right)\zeta_3,\nonumber
\\
\gamma^{(2)}_-
&= \frac{12297}{25}
   -\frac{62686}{675}n_l
   +\frac{520}{81}n_l^2
   +\left(672+\frac{320}{3}n_l\right)\zeta_3.
\end{align}

\begin{align}
\gamma^{(3)}_+
&= \frac{250492828261063}{101768400}
   -\frac{1023760733731}{19081575}n_l
   -\frac{37339436464}{6360525}n_l^2
   -\frac{68}{27}n_l^3
\nonumber\\[6pt]
&\quad
   -\left(
      \frac{1428841}{243}
      +\frac{3671912}{729}n_l
      -\frac{57952}{243}n_l^2
      -\frac{64}{27}n_l^3
    \right)\zeta_3
\nonumber\\[6pt]
&\quad
   +\left(
      \frac{616}{5}
      +\frac{104}{45}n_l
      -\frac{16}{27}n_l^2
    \right)\pi^4
   -\left(
      \frac{1563260}{81}
      -\frac{35920}{9}n_l
    \right)\zeta_5, \label{eq:gap}
\\[6pt]
\gamma^{(3)}_-
&= \frac{2677463242787}{50884200}
   -\frac{75148351018}{19081575}n_l
   +\frac{491735576}{6360525}n_l^2
   +\frac{136}{27}n_l^3
\nonumber\\[6pt]
&\quad
   +\left(
      \frac{2807306}{243}
      +\frac{4756048}{729}n_l
      -\frac{50624}{243}n_l^2
      -\frac{128}{27}n_l^3
    \right)\zeta_3
\nonumber\\[6pt]
&\quad
   -\left(
      \frac{616}{5}
      +\frac{544}{45}n_l
      -\frac{32}{27}n_l^2
    \right)\pi^4
   +\left(
      \frac{1771960}{81}
      -\frac{53920}{9}n_l
    \right)\zeta_5. \label{eq:gam}
\end{align}
\end{appendix}

\bibliographystyle{jhep}

\bibliography{inspire.bib,extra.bib}

\end{document}